\pdfoutput=1
\documentclass[twocolumn,10pt]{extarticle}

\usepackage[T1]{fontenc}
\usepackage[utf8]{inputenc}
\usepackage{lmodern}
\usepackage[super,comma,sort&compress]{natbib}

\usepackage{authblk}
\usepackage[table]{xcolor}
\usepackage{multirow} 
\usepackage{amsmath}
\usepackage{amssymb}
\usepackage{siunitx}
\usepackage{nicefrac}
\usepackage{caption}
\usepackage{graphicx}
\usepackage[margin=1.5cm]{geometry}
\usepackage[colorlinks=true,urlcolor=black,linkcolor=black,citecolor=black]{hyperref}
\usepackage{float}
\usepackage{enumitem}
\usepackage{csquotes}
\usepackage{tabularx}
\usepackage{ragged2e}
\usepackage{lipsum}
\DeclareSIUnit\angstrom{\text {Å}}

\usepackage{array}

\newcolumntype{Y}{>{\centering\arraybackslash}X}

\title{\textbf{Rethinking the amplified spontaneous emission threshold in semiconductor thin films}}

\author[1,*]{Georg Merklin}
\author[1]{Enzo Jean-Woldemar}
\author[1,$\dagger$]{Isabelle Hantonne}
\author[2]{Fabrice Mathevet}
\author[2,3]{Chihaya Adachi}
\author[1]{Arnaud Jollivet}
\author[1]{Sébastien Forget}
\author[1,*]{Sébastien Chénais}
\affil[1]{Université Sorbonne Paris Nord, Laboratoire de Physique des Lasers, CNRS, UMR 7538, F-93430, Villetaneuse, France}
\affil[2]{Organic Photonics and Electronics International Laboratory (OPHELIA), IRL 2043, CNRS-Kyushu University, France-Japan}
\affil[3]{Center for Organic Photonics and Electronics Research (OPERA), Kyushu University, 744 Motooka, Nishi, Fukuoka, 819-0395 Japan}
\affil[$\dagger$]{\textit{Present address: Center for Organic Photonics and Electronics Research (OPERA), Kyushu University, 744 Motooka, Nishi, Fukuoka, 819-0395 Japan}}
\affil[*]{\textit{Corresponding authors: georg.merklin@univ-paris13.fr ; sebastien.chenais@univ-paris13.fr}}

\date{}

\begin{document}

\twocolumn[
\begin{@twocolumnfalse}
\maketitle

\begin{center}
\begin{minipage}{0.9\textwidth}
In the race towards electrically driven lasers based on organic semiconductors, hybrid perovskites, or colloidal quantum dots, the Amplified Spontaneous Emission (ASE) threshold is widely used to evaluate the lasing potential and guide material development. However, the lack of a rigorous physical definition limits its reliability as a quantitative figure of merit and may lead to erroneous measurements. Here we combine experiments on organic semiconductors with predictive numerical modeling to establish a framework for defining and determining ASE thresholds in optically pumped thin films excited by a narrow stripe. We show that the experimental ASE onset is a measurement-dependent pseudo-threshold rather than an intrinsic material property and can exceed the true value by more than one order of magnitude. While we identify waveguide transparency as the natural ASE threshold, pseudo-thresholds are governed by the product of stripe length and passive waveguide loss coefficient, while the stripe width only has a minor influence. The pump pulse duration affects transparency in a predictable manner. Finally, we show that measured thresholds can be converted into an intrinsic transparency threshold by simple analytical expressions, enabling ASE thresholds to become a robust metric for benchmarking emerging lasing materials.

\end{minipage}
\end{center}
\vspace{1.5\baselineskip}
\end{@twocolumnfalse}
]
\begin{figure*}[t!]
\centering
  \includegraphics[width=\linewidth]{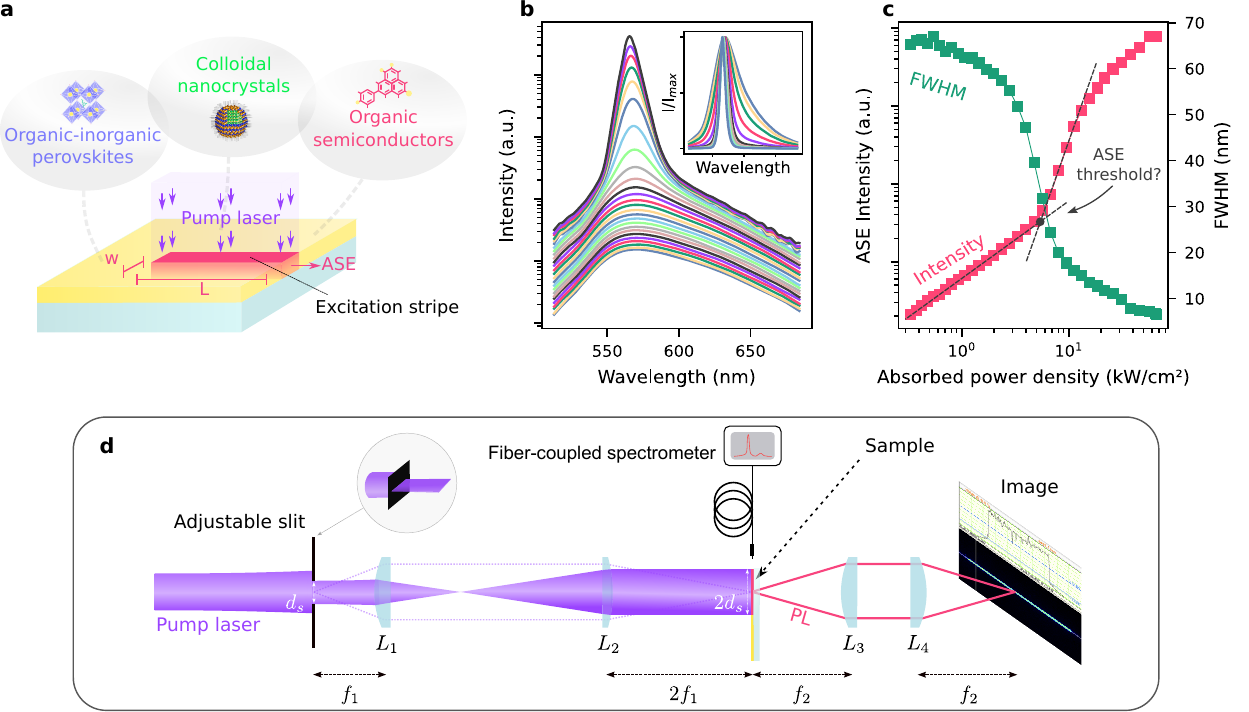}
\caption{\textbf{The Variable Pump Intensity (VPI) method for measurement of the ASE threshold.} a) Schematic of an ASE experiment in a semiconducting thin film. The sample is excited by a stripe of length $L$ and width $w$. b) Experimental ASE spectra measured in a \SI{350}{nm}-thick F8$_{0.9}$BT$_{0.1}$ conjugated-polymer film for increasing pump power densities (bottom to top). Inset: normalized spectra showing spectral narrowing. c) Variable Pump Intensity (VPI) curve measured on F8$_{0.9}$BT$_{0.1}$ using a $9.9 \times 0.2\,$mm excitation stripe, exhibiting the characteristic break point commonly assigned to the ASE threshold. d) Experimental setup. The excitation stripe is generated by relay-imaging an adjustable slit (in both length and width) onto the sample to ensure homogeneous irradiance. ASE emission is collected from the cleaved sample edge using an optical fiber coupled to a spectrometer. Further detailed in the Methods.}
\label{fig:first}
\end{figure*}
\section{Introduction}
Non-epitaxial thin-film semiconductor materials, including organic semiconductors \cite{forget_organic_2013,karl_flexible_2018,yoshida_electrically_2023}, hybrid perovskites \cite{yakunin_low-threshold_2015,jia_continuous-wave_2017,brenner_continuous_2019,shi_ten_2025}, and colloidal quantum dots (QDs) \cite{lim_optical_2018,geiregat_bright_2019,kozlov_subsingle-exciton_2019,zhang_new_2025}, have recently shown first encouraging 
prospects towards electrically pumped laser action \cite{gunnarsson_toward_2023, Sandanayaka_indication2019,yoshida_electrically_2023, Cho2021,PerovskiteElectrical_Zou2025, lim_optical_2018,ahn_electrically_2023}. These solution-processable materials can form high-index thin films with broadly tunable emission and large optical gain. While their photophysical properties can be precisely tailored during synthesis, the relationship between material structure and lasing performance however remains poorly understood. This has motivated extensive benchmarking efforts \cite{Kuehne2016,Jiang2020}, including recent artificial-intelligence-driven approaches for material discovery in organic semiconductors \cite{strieth-kalthoff_delocalized_2024,Park2026}. In this context, minimizing the lasing threshold under optical pumping remains a critical step toward electrically driven lasing.

Since the late 2010s \cite{kim_extremely_2017, mamada_low_2018, yakunin_low-threshold_2015, ahn_electrically_2023, brenner_continuous_2019, elkhouly_electrically_2024}, the Amplified Spontaneous Emission (ASE) threshold has become the pivotal figure of merit for evaluating and comparing thin-film gain materials, leading to increasing claims of ``low'' \cite{Xu2025, Wang2021bis,Goushi2025}, ``very low'' \cite{Mochizuki_2019, aimono_100_2005}, ``ultra-low'' \cite{Yuan_ultralow_2017}, and even ``extremely low'' \cite{kim_extremely_2017} thresholds.

An ASE threshold measurement involves optical excitation of a thin-film waveguide with a narrow stripe (see Fig. \ref{fig:first}a). In broadband materials, amplification of luminescence preferentially along the length of the stripe leads to spectral narrowing as the pump power increases (Fig. \ref{fig:first}b and c), together with a superlinear intensity increase (Fig. \ref{fig:first}c). The input-output curves, as for lasers, show a break point that is commonly interpreted as a threshold (Fig. \ref{fig:first}c). This approach is referred to as the Variable Pump Intensity (VPI) method \cite{cerdan_simultaneous_2020}, as the stripe length is fixed, in contrast to the well-established and discussed Variable Stripe Length (VSL) technique \cite{shaklee_direct_1971, DalNegro2004, Lange2007, cerdan_variable_2017, Wilke2019, Alvarado-leanos2021} used for gain measurements.

Although what constitutes a “low” threshold remains somewhat arbitrary, a few µJ/cm$^2$ (or kW/cm$^2$) or below are usual target values. Neglecting additional losses, this corresponds to exciton densities that would be achievable under current densities $\sim$ kA/cm$^2$ in both perovskites \cite{Cho2021} and organic semiconductors \cite{Theleap2020}.

The notion of a threshold associated with ASE is however not standard in laser theory \cite{Siegman1986} and happens to be used almost exclusively in this specific context of thin-film semiconductor lasers, without being clearly theoretically grounded. At the same time, reported experimental conditions vary considerably from one report to another. Excitation geometries range from large aspect-ratio stripes ($L/w \gg 10$, e.g. \SI{10}{mm}/\SI{200}{\micro m} \cite{Qaid2021}) to lower values such as \SI{6}{mm}/\SI{1}{mm} \cite{Goushi2025}, and even circular excitation spots are sometimes used \cite{Aixia2023}. Some studies only report the excitation spot area \cite{Welscher2025}; others declare neither stripe geometry nor dimensions.
Moreover, threshold extraction itself is inconsistent across studies. This has been thoroughly documented by Milanese \textit{et al.} \cite{milanese_determination_2020,milanese_quantitative_2022,milanese_amplified_2022} who examined more than 300 publications on organics and perovskites: thresholds turn out to be inferred either from a break point in the intensity curve (in $\sim$70\% of cases), or from different criteria derived from the spectral narrowing curve. This diversity of extraction procedures can result in discrepancies approaching an order of magnitude. Clarifying the physical significance of the ASE threshold and therefore establishing a robust measurement protocol are essential. The central question is whether VPI-derived thresholds are truly \textit{intrinsic material properties} or whether they depend on experimentally chosen parameters, such as the excitation stripe geometry.

\begin{figure*}[h]
\centering  \includegraphics[width=\linewidth]{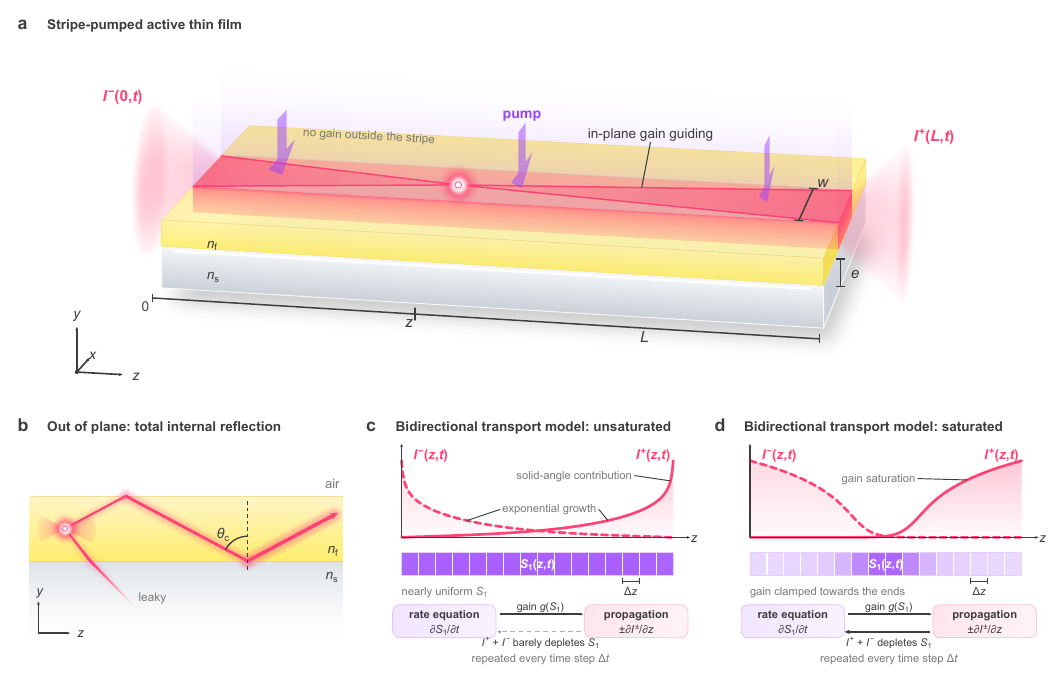}
\caption{\textbf{Sketch of our bidirectional model.} The hybrid nature of waveguiding, taken into account by the solid angle in the spontaneous emission term in Eq. \eqref{eq:ASE_gain_sat}: \textbf{a)} gain guiding of ASE in the plane of the thin film and \textbf{b)} modal confinement out-of-plane, which to a good approximation is given by the angle of total internal reflection. \textbf{c)} and \textbf{d)} Sketch of the simulation procedure with calculated ASE intensities and corresponding gain profiles in the unsaturated (c) and in the saturated regime (d).}
\label{fig:Model_sketch}
\end{figure*}

Here, we address this issue by developing a predictive numerical model based on a traveling-wave approach and subsequently validating its predictions against experimental measurements on two representative organic semiconductors: a polyfluorene conjugated polymer (Poly[(9,9-dioctylfluorenyl-2,7-diyl)-co-(1,4-benzo-{2,1',3}-thiadiazole)] 10\% benzothiadiazole, referred to as  F8$_{0.9}$BT$_{0.1}$)\cite{Amarasinghe2009} and a small-molecular organic semiconductor 4,4'-\allowbreak bis[(\textit{N}-\allowbreak carbazole)\allowbreak styryl]\allowbreak biphenyl (BSBCz) \cite{aimono_100_2005}, both selected for their excellent lasing performance. Although several models of ASE have been developed even before the emergence of semiconducting thin films \cite{ganiel_amplified_1975,efthimiopoulos_amplification_1981,slaymaker_comparison_nodate,ghani_moghadam_general_2016, cerdan_simultaneous_2020}, many of them relied on restrictive approximations that limit quantitative comparisons with experiments, and none of them specifically addressed the concept of an ASE threshold.

Here, we study the influence of the excitation stripe length $L$ and width $w$, as well as the pump pulse duration $T$ on the ASE break point, which we will later refer to as ``pseudo-threshold'', since it can largely differ from the physically relevant transparency threshold. Building on the model's ability to accurately capture the dependence of the ASE pseudo-threshold on $L$, $w$, and $T$, we employ it as a predictive tool to determine the absolute ASE threshold. This approach also provides valuable insights into the photophysical mechanisms governing optical gain. In particular, it reveals a significant discrepancy between experimental observations and the predictions of a conventional four-level system, which systematically underestimates the measured ASE threshold. Quantitative agreement is achieved by accounting for excited-state absorption from the first excited singlet state, whose absorption cross section can thus be quantitatively determined.

The film thickness $e$ also plays a role, in connection with the confinement factor, but this influence is well known \cite{Calzado2012,Anni2013} and not discussed here. In order to minimize the influence of the thickness, all thresholds in this paper relate to the absorbed pump power or energy density.

Finally, we establish practical guidelines aimed at transforming the ASE threshold from a loosely defined indicator into a reliable and reproducible figure of merit.

\section{ASE modeling}
\label{sec:model}

A theoretical framework for ASE was developed in the early 1970s by Allen and Peters \cite{allen_amplified_1971, allen_spectral_1972,allen_amplified_1973} and refined later for modeling optical amplification in \textit{e.g.} liquid dyes \cite{penzkofer_theoretical_1978,slaymaker_comparison_nodate,nair_amplified_1985}, rare-earth-doped fibers \cite{gorjan_model_2012} or semiconductors \cite{baveja_self-phase_2010}, in which ASE is mostly viewed as a source of noise and a parasitic process for pulse amplification. 

In excitonic thin-film lasers, ASE exhibits several distinct features that must be explicitly accounted for. First, unlike conventional optical amplification, ASE is unseeded, so its spectral distribution is governed by the gain spectrum rather than by an external input signal. Second, ASE experiments are typically performed under nanosecond or shorter pump pulses, such that steady-state conditions are rarely reached. Third, optical confinement is hybrid, combining refractive-index guiding in the out-of-plane direction with weaker gain guiding in-plane (sketched in Fig. \ref{fig:Model_sketch}a and \ref{fig:Model_sketch}b).

Previous attempts to model ASE in thin-film systems have largely relied on analytical treatments or simplified numerical approaches \cite{DalNegro2004,Costela2010,cerdan_simultaneous_2020,Vogelbacher2019}, typically based on one-dimensional, steady-state, single-pass amplifier models, which limit their predictive ability. A more comprehensive description must account for the temporal dynamics of optical gain, its  spectral and spatial variations along the stripe, and, crucially, take into account the inherently bidirectional nature of ASE and the resulting cross-gain saturation.

Our model builds on seminal theoretical studies of ASE in dye-doped amplifiers by Ganiel \textit{et al.} \cite{ganiel_amplified_1975} and Efthimiopoulos and Garside \cite{efthimiopoulos_amplification_1981}, translated to excitonic thin films (see Methods and Supplementary Note 2). The propagation of the scalar ASE intensity through the stripe is described by a one-dimensional advection equation in a single direction, either forward or backward (Methods, Eq. \eqref{eq:ASE_gain_sat}), while populations are described by rate equations that can be condensed into a single equation for the upper-laser level (Methods, Eq. \eqref{eq:rate}). 

We solve the propagation equation with a traveling-wave (TW) approach that naturally accounts for bidirectional propagation and mutual gain saturation (see Methods and Supplementary Note 3), inspired by similar approaches in Semiconductor Optical Amplifiers \cite{durhuus_detailed_1992,toptchiyski_time-domain_1999}. The procedure is illustrated in Fig. \ref{fig:Model_sketch}c and \ref{fig:Model_sketch}d based on calculated gain and intensity profiles. Not untypically for TW models, our simulation comes at a significant computational cost, which we alleviate with a Fast-Transit (FT) approximation, which consists of decoupling spatial and temporal integration grids. The FT approximation enables the computation time to be reduced by two to three orders of magnitude while practically yielding identical results to the full TW model.

A key distinction between ASE in active thin films and other ASE configurations \cite{ganiel_amplified_1975, efthimiopoulos_amplification_1981} lies in the hybrid nature of waveguiding, which must be accounted for in the spontaneous-emission source term (Eq. \eqref{eq:s_lambda}) of the propagation equation (Eq. \eqref{eq:ASE_gain_sat}). In a single-mode waveguide, the fraction of spontaneous emission coupled into the guided mode is governed by the local density of optical states (LDOS) and the spatial and polarization overlap with the emitting dipoles. Here, we instead adopt a simpler ray-optics approximation \cite{Brutting2013}, assuming isotropic emission from randomly oriented dipoles and estimating the guided fraction from the waveguide numerical aperture. The solid angle $\Omega(z)$ must therefore account for out-of-plane waveguiding (see Eq. (\ref{eq:solid}) in Methods; derivation in Supplementary Note 2.8) and is substantially larger than the commonly used approximation $\Omega = we/L^2$ (where $e$ is the film thickness), which neglects waveguiding, even when its $z$-dependence is included \cite{DalNegro2004,cerdan_simultaneous_2020}. Even at the stripe ends, where amplification begins, and where the commonly used expression is most valid, their discrepancy can reach up to four orders of magnitude, primarily because the correct expression scales as $1/L$, rather than $1/L^2$. In Section \ref{width} we show that the correct expression of the solid angle leads to ASE curves having a smooth, S-shaped onset, similar to that observed in nanolasers, rather than a sharp transition with a well-defined threshold, and incidentally why the definition of the ASE threshold remains controversial.

\section{What is the ASE threshold?} \label{sec:whatis}

The first definition of an ``ASE threshold'' appears in an early work of Peters and Allen \cite{peters_amplified_1971} in the context of a He-Ne gas column: \textit{``The threshold condition for ASE is realized when a spontaneously emitted photon at one end of the column just induces another one at the other end''}. Recently, Cerdan \cite{cerdan_simultaneous_2020} proposed a conceptually similar definition of the ASE threshold being \textit{``when the stimulated and the spontaneously emitted photon fluxes are, after losses, equal at the edge of the excitation region''}. However, these definitions introduce an explicit dependence on the active region size, undermining the notion of the threshold as an intrinsic characteristic of the film.
Going back to the master equation for ASE \cite{shaklee_direct_1971}:
\begin{equation}\label{eq:base}
\frac{d I(z,\lambda)}{dz} = \Big[ g(\lambda) - \alpha_\mathrm{tot}(\lambda) \Big] I(z,\lambda) + F(\lambda),
\end{equation}
where $g$ and $ \alpha_\mathrm{tot} $ are the linear active waveguide gain and total loss coefficients, $\lambda$ the wavelength and $F$ the photoluminescence (PL) emitted per unit volume in the stripe direction. The ASE intensity at the stripe exit ($z=L$) under strong approximations (no gain saturation, unidirectional propagation with no counter-propagating ASE) writes:
\begin{equation}
I_\mathrm{ASE}(\lambda,L) = F(\lambda)\, \frac{e^{\big[ g(\lambda)-\alpha_\mathrm{tot}(\lambda) \big] L}-1}{g(\lambda)-\alpha_\mathrm{tot}(\lambda)}.
\label{eq:ase} 
\end{equation}
\begin{figure*}[t!]
\centering  \includegraphics[width=\linewidth]{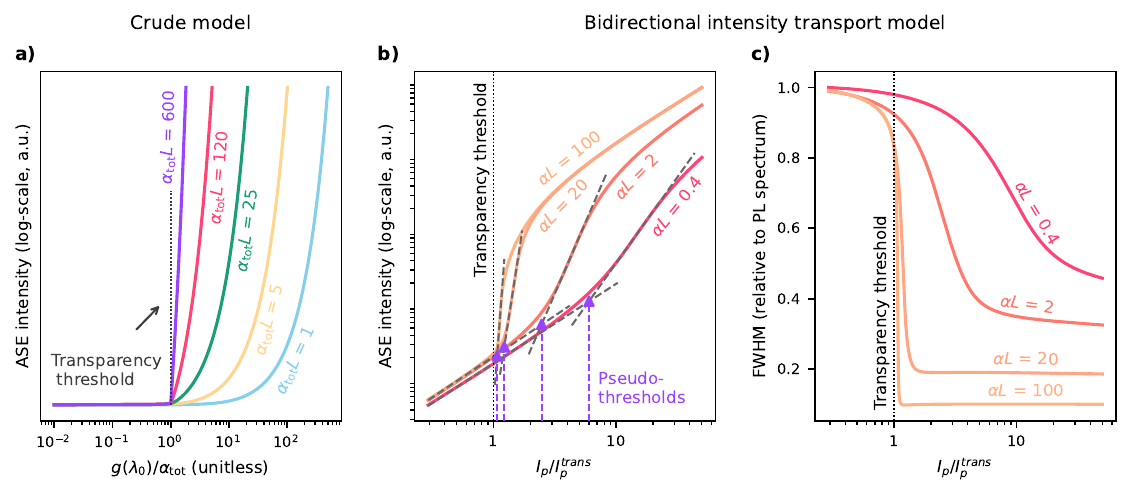}
\caption{\textbf{a)} ASE intensity as a function of gain normalized to the loss coefficient, simulated using the simplified analytical expression given by Eq. \eqref{eq:ase}. The basic ASE model fails to predict a threshold in low-loss materials. The PL spectrum $F(\lambda)$ and spectral gain $g(\lambda)$ are assumed to be Gaussian (parameters given in Supplementary Note 1). Except for very large values of $\alpha_\mathrm{tot} L$, the intensity follows a purely exponential dependence without any clear slope break. \textbf{b)} and \textbf{c)}: ASE intensity and FWHM vs. pump intensity normalized to the transparency threshold, for different values of the product of stripe length and modal passive loss coefficient $\alpha L$, simulated with our bidirectional model. The intersection of linear fits on the log-log plots in b) gives ``pseudo-thresholds'' (triangles) that all lie above the transparency threshold. The simulation parameters are shown in Supplementary Table 9.}
\label{fig:result_simple}
\end{figure*}
This makes clear the boundary between attenuation and amplification regime, going from a sub-linear evolution of ASE intensity \textit{vs.} $L$ (when $g < \alpha_\mathrm{tot}$) to a superlinear increase when $g > \alpha_\mathrm{tot}$, separated by the transparency threshold $g = \alpha_\mathrm{tot}$.

It is instructive to note that Eq. (\ref {eq:base}) and the semiclassical intracavity intensity rate equation describing the photon flux in a laser resonator \cite{Siegman1986} are the same, with cavity outcoupling treated as an effective loss and included in $\alpha_\mathrm{tot}$. The key difference between laser and ASE input-output intensity curves does not reside in the presence or not of a resonator, but in the relative weight of the PL term compared to the amplification term: this is due to the usually much larger optical étendue of ASE compared to a laser beam (both wider stripes $w\gg \lambda$ and larger collection solid angles are used in a standard VPI experiment). Interestingly, this unusual balance between spontaneous and stimulated emission is also found in high-$\beta$ microlasers, where similar S-shaped input--output curves, akin to those shown in Fig. \ref{fig:first}c for ASE, are also observed \cite{Yokoyama1989}.
Therefore, ASE and laser thresholds have to be conceptually identical, and the natural definition for the ASE threshold is the transparency threshold, \textit{i.e.} the absorbed pump power density $I_\mathrm{th}$ (or fluence $J_\mathrm{th}$) for which the gain exactly balances the losses at the wavelength of maximum gain. The threshold condition is local and is first met at a single time and position along the stripe: it is reached when the global maximum of the net gain function $g_\mathrm{net}(z,t,\lambda) = g(z,t,\lambda) - \alpha_\mathrm{tot}(\lambda)$ becomes positive for the first time. 
The total optical losses can be expressed as $\alpha_{\mathrm{tot}}(\lambda) = \alpha_{\mathrm{mat}}(\lambda) + \alpha_\mathrm{w}(\lambda) + \alpha_{\mathrm{active}}(\lambda)$, comprising both passive (pump-power-independent) and active (pump-power-dependent) contributions. Passive losses, $\alpha(\lambda) = \alpha_{\mathrm{mat}}(\lambda) + \alpha_\mathrm{w}(\lambda)$, include material reabsorption, $\alpha_{\mathrm{mat}}(\lambda)$, and waveguide losses, $\alpha_\mathrm{w}(\lambda)$, the latter encompassing scattering from microcrystalline domains, aggregates, surface roughness, and other structural imperfections. Active losses, $\alpha_{\mathrm{active}}(\lambda)$, arise from excited-state absorption and other pump-induced processes.

Since the transparency threshold is a local property of a given thin film and is hence independent of the stripe dimensions, it can serve as a true figure of merit. It should be noted, however, that the ASE threshold is not an intrinsic property of the material itself, but of the thin-film waveguide fabricated from it under a given process. 

\paragraph{Pseudo-thresholds.} As shown in Fig. \ref{fig:result_simple}, Eq. (\ref{eq:ase}) does not reproduce the experimental characteristic S-shaped behavior, as gain saturation is neglected. For small values of the parameter $\alpha_\mathrm{tot} L$ (the total waveguide attenuation over the length $L$), this ``crude'' model does not predict any threshold but an ASE signal increasing exponentially with pump intensity. However, a distinct break point emerges at the transparency threshold when $\alpha_\mathrm{tot} L \gg 1$, $i.e.$ far from realistic conditions (typical $\alpha_\mathrm{tot} \sim 0.1$--\SI{100}{cm^{-1}} and typical $L \sim 0.1$--\SI{1}{cm}, so that $\alpha_\mathrm{tot} L$ is usually below unity and rarely exceeds 10). Spectral narrowing curves shown in Supplementary Fig. 1 confirm this trend. This clear discrepancy between the crude model, which predicts a threshold only under extreme conditions, and the experimental observation of well-defined thresholds in all practical cases highlights the need for a more sophisticated description. 

Figure \ref{fig:result_simple}b shows ASE intensity curves simulated with our bidirectional intensity transport model which, for this section, is kept deliberately simple: the emitter is modeled as a four-level system (no excited-state absorption) and the pump is modeled as a \SI{15}{ns}-square pulse. Here, $\alpha$ is the passive loss coefficient. In contrast to the ``crude'' model, the simulation predicts an intensity break point for all values of $\alpha L$. For higher pump intensities, gain saturation makes ASE linear with pump intensity again, giving rise to an S-shaped curve similar to lasers. The resulting smooth break point originates from the transition from exponential growth, already predicted by the basic model, to a weaker power-law dependence caused by early gain saturation.

In all cases, the break point lies above the transparency threshold, and only in the limit $\alpha L \gg 1$ do both quantities coincide. The break point hence is a ``pseudo-threshold'' that drastically \textit{overestimates} transparency depending on the stripe length.

The spectral width (Full-Width at Half-Maximum, FWHM) curves also depend on $\alpha L$. They exhibit a smooth upper shoulder with no sharp threshold-like feature. The bottom turnaround point evolves towards a sharp transition but also always overestimates the transparency threshold, unless $\alpha L \gg 1$.

\section{Influence of stripe length on ASE threshold}
\label{length}

\begin{figure*}[!t]
\centering
  \includegraphics[width=\linewidth]{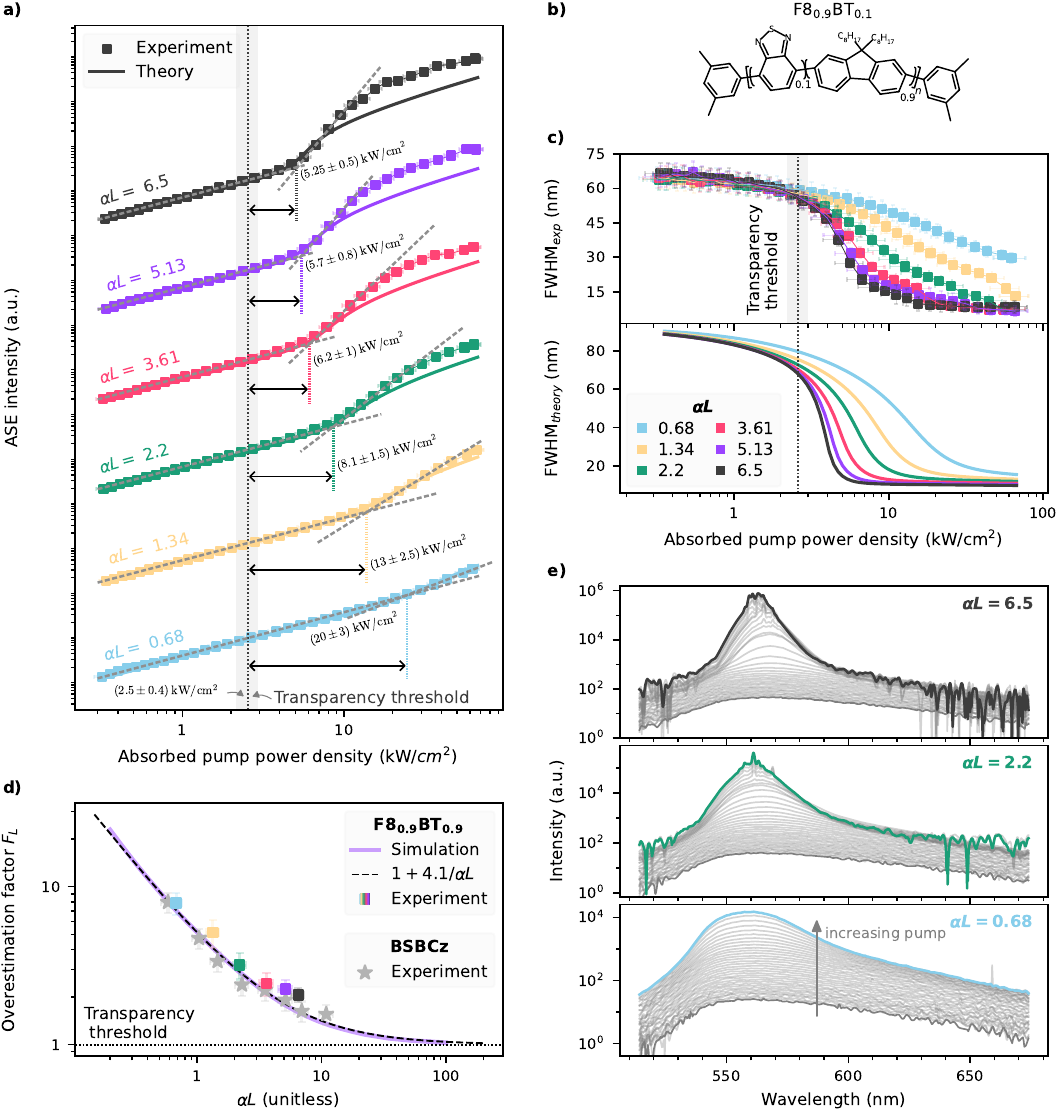}
\caption{\textbf{Influence of stripe length on ASE intensity and FWHM curves. a)} Spectrally integrated ASE intensity in a F8$_{0.9}$BT$_{0.1}$ polymer film, plotted against the absorbed pump power density for different values of the product of waveguide loss coefficient and stripe length $\alpha L$. The vertical line marks the transparency threshold, independently measured with the VSL technique. Each simulated curve is shifted so that its starting point matches that of its experimental counterpart. Thresholds are extracted from the intersection of extrapolated linear fits to measured curves in log-log scale around the break point. \textbf{b)} Chemical structure of F8$_{0.9}$BT$_{0.1}$. \textbf{c)} Influence of stripe length on ASE spectral width. Experimentally recorded (top) and simulated (bottom) FWHM of ASE spectra versus power density for different values of $\alpha L$. \textbf{d)} Overestimation factor $F_\mathrm{L}$ (= pseudo-threshold divided by transparency threshold) as a function of $\alpha L$; quantitative simulation, empirical law and experiment on the F8$_{0.9}$BT$_{0.1}$ film, experimental points on the BSBCz film. \textbf{e)} Raw experimentally recorded ASE spectra of three exemplary curves shown in Fig. \ref{fig:lengths_experimental}a.} 
\label{fig:lengths_experimental}
\end{figure*}

We compared quantitative simulations with experiments on the F8$_{0.9}$BT$_{0.1}$ and BSBCz films. Simulation parameters were chosen to match the experimental ones, which were either measured, or taken from the literature (Supplementary Tables 8--16). Sample fabrication, photophysical characterization and the ASE measurement experimental setup are detailed in the Methods. 

\subsection{Intensity curve}

\paragraph{F8$_\mathbf{0.9}$BT$_\mathbf{0.1}$}

Figure \ref{fig:lengths_experimental}a shows experimentally recorded intensity curves corresponding to different values of $\alpha L$, at a fixed stripe width of \SI{50}{\micro m}. Figure \ref{fig:lengths_experimental}e shows three exemplary sets of unprocessed ASE spectra from which the curves in Fig. \ref{fig:lengths_experimental}a were determined. The parameters used for their calculation are shown in Supplementary Tables 10 and 11.

From here on, we refer to $\alpha$ as the passive loss coefficient, as introduced in Section \ref{sec:whatis}. It was measured with the Shifting Excitation Stripe (SES) method (Supplementary Note 8) \cite{Valenta2002} and was found to be $\alpha=$ \SI{730(50)}{m^{-1}}.

The experimentally measured intensity curves confirm the existence of pseudo-thresholds predicted by our bidirectional model, as well as their $\alpha L$-dependent behavior. In order to directly compare those data with our model, we need a measurement of the transparency threshold that correctly accounts for real losses experienced by waveguided ASE, which excludes most pump-probe techniques.

Here, we inferred the transparency threshold of the F8$_{0.9}$BT$_{0.1}$ film with an adapted Variable Stripe Length (VSL) method performed at multiple pump intensities (Supplementary Note 9). The main benefit of this technique is to offer direct evidence of transparency crossing, but due to its numerous pitfalls \cite{Alvarado-leanos2021, DalNegro2004} and high complexity it remains ill-suited as a standard benchmarking method. Moreover, the crude model (Eq. \eqref{eq:ase}) is commonly employed to infer a gain coefficient \cite{LATTANTE2017765,tian_electrically_2025} which, for broadband emitters under pulsed excitation, leads to a gain underestimation (Supplementary Note 9.1). We fitted our bidirectional transport model to the VSL data, extending the photophysical description beyond a simple four-level system to include singlet excited-state absorption (ESA), with its cross section as the sole adjustable parameter. ESA photon losses have been shown to be crucial to quantitatively match simulated and measured gain in a dye solution \cite{efthimiopoulos_amplification_1981}. While in the absence of ESA the predicted threshold is only \SI{0.25}{kW/cm^2}, a cross section of \SI{1.28E-20}{m^2} yields the optimal fit and a transparency threshold of \SI{2.5(0.4)}{kW/cm^2} or \SI{7.6(1.3)}{\micro J/cm^2} in terms of an absorbed power/energy density (Supplementary Fig. 18).

Experimental and simulated data are superimposed in Fig. \ref{fig:lengths_experimental}a and show very good agreement: both show $\alpha L$-dependent pseudo-thresholds that approach the transparency threshold when $\alpha L$ increases. The agreement is not perfect regarding the contrast in intensity between the gain-saturation region and the PL regime below threshold. This most likely arises due to a change in beam divergence across threshold: above threshold, ASE is confined to a narrow in-plane beam and fully collected by the detector, here an optical fiber set close to the sample edge. Below threshold, emission is Lambertian and only partially collected. The improved collection efficiency at high intensities is not captured by the simulation and may explain a higher contrast in the experiment compared to the modeling. 

We simulated the relative overestimation factor $F_\mathrm{L}$ (= Pseudo-threshold/Transparency threshold) shown in Fig. \ref{fig:lengths_experimental}d (see Supplementary Fig. 9 for details about the method to extract the pseudo-threshold from a simulated curve). The \textit{measured} $\alpha L$-dependent pseudo-thresholds are also plotted on the same graph and align well with the modeling. Given the simple shape of the simulated overestimation curve, we sought an empirical analytical approximation that could be useful in practice. Among the one-parameter functions we tried, the function
\begin{equation}
    F_\mathrm{L}(\alpha L) = 1 + \frac{A}{\alpha L},
    \label{eq:fit}
\end{equation}
is a good fit to the simulated curve, with $A = 4.1$ (maximum deviation of 5.1\%). 
The parameter $A$ slightly depends on the ESA cross section value. When no ESA is included in the model, its value drops to 3.1 (Supplementary Fig. 10). 

\begin{figure*}[!t]
\centering
  \includegraphics[width=\linewidth]{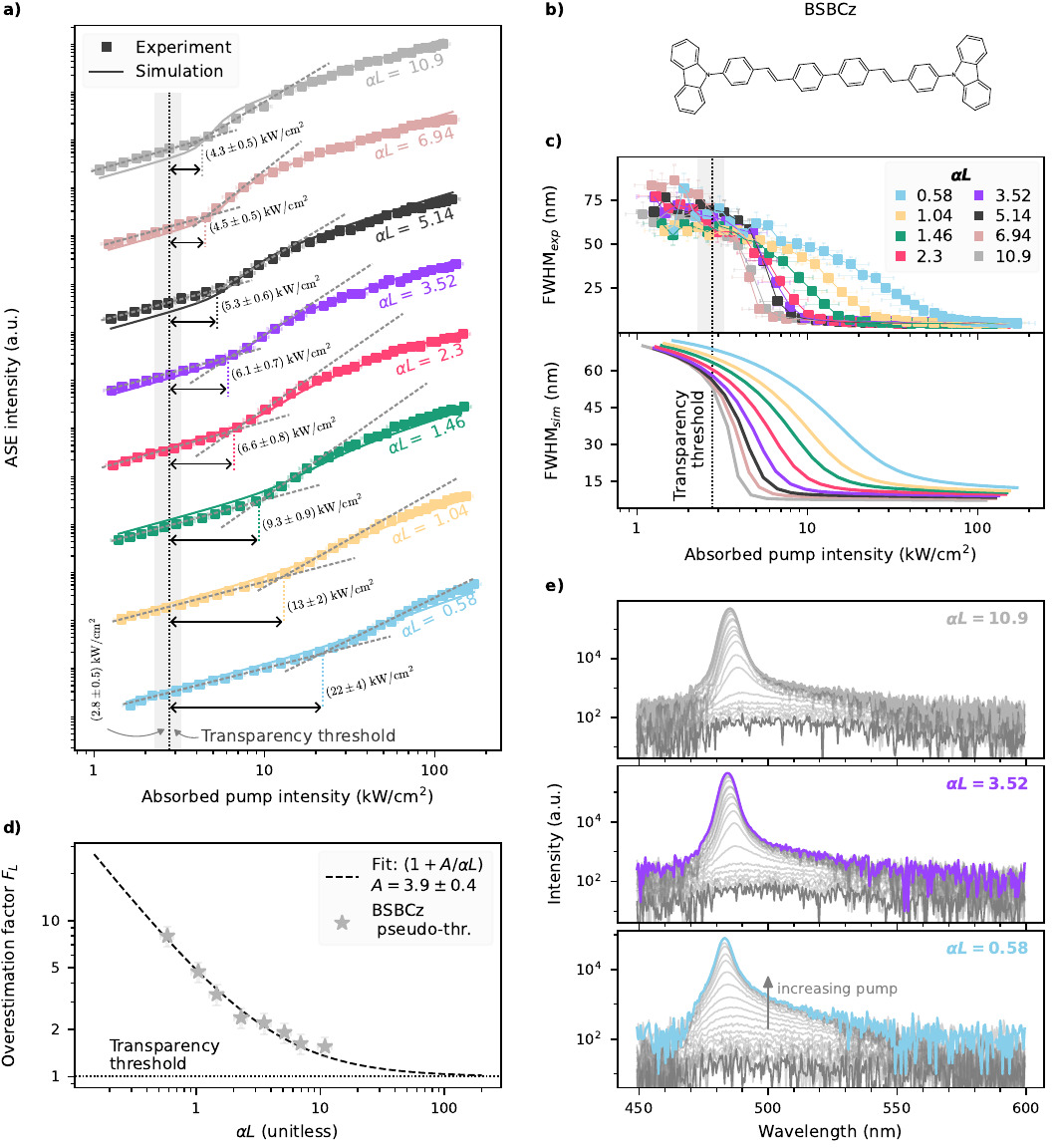}
\caption{\textbf{Influence of stripe length on ASE intensity and FWHM curves of the BSBCz film. a)} Spectrally integrated ASE intensity in a BSBCz film, plotted against the absorbed pump power density for different values of the product of waveguide loss coefficient and stripe length $\alpha L$. The vertical line marks the transparency threshold, inferred by fitting our bidirectional model. Each simulated curve is shifted so that its root-mean-square deviation from the logarithm of the experimental curve is minimized. \textbf{b)} Chemical structure of BSBCz. \textbf{c)} Experimentally recorded and simulated influence of stripe length on ASE spectral width. \textbf{d)} Empirical law (Eq. \eqref{eq:fit}) fitted to the experimentally observed overestimation ($\alpha L$-dependent pseudo-thresholds divided by transparency threshold), with optimal $A=3.9$. \textbf{e)} Raw experimentally recorded ASE spectra of three curves shown in Fig. \ref{fig:lengths_experimental_BSBCz}a.} 
\label{fig:lengths_experimental_BSBCz}
\end{figure*}

Finally, we observed that at pump intensities well above transparency and at high spectral resolution, sharp Random Lasing (RL) peaks appear within the ASE spectrum of the F8$_{0.9}$BT$_{0.1}$ film (see Fig. \ref{fig:lengths_experimental}e and Supplementary Fig. 24) \cite{ryglowski_differentiation_2022, Hoinka2020}. In order to verify that RL leaves the conclusion of our work intact, as well as to demonstrate that these results are not specific to a given system, we conducted the same experiments with a clean-room thermally evaporated thin film of the small-molecular organic semiconductor 4,4'-\allowbreak bis[(\textit{N}-\allowbreak carbazole)\allowbreak styryl]\allowbreak biphenyl (BSBCz). Results are shown in Supplementary Note 12 and reveal that BSBCz has no significant RL features but shows the exact same trends, summarized in Fig. \ref{fig:lengths_experimental_BSBCz}. The fit of Eq. \eqref{eq:fit} to the experimental points yields $A=3.9$. 

The transparency threshold in our BSBCz neat film was estimated to be \SI{2.8(0.5)}{kW/cm^2}, or \SI{2.5(0.5)}{\micro J/cm^2}, in terms of an absorbed power/energy density, with a methodology that is described in detail in Supplementary Note 12.5. This value is slightly higher than those previously reported for this material \cite{mamada_low_2018}. Stripe geometry cannot explain this discrepancy, since the transparency threshold sets a lower bound on measured thresholds. Additional losses in our unencapsulated sample may, however, account for the difference. 

\subsection{Spectral width curve}
\label{sec:stripelengthFWHM}

The experimentally measured and simulated spectral width (FWHM) of the ASE spectrum vs. pump intensity is shown in Fig. \ref{fig:lengths_experimental}c. The simulation is in good agreement with the experiment. 

An interesting outcome of the model is that the FWHM starts to decrease as soon as the pump is nonzero, since even in the linear PL regime below threshold, wavelength-dependent stimulated emission exists and competes with losses. Determining the ASE threshold as the ``onset'' of spectral narrowing is therefore very misleading and could result in an \textit{underestimation} of the real threshold. It is however true that the transparency threshold lies in the vicinity of the ``top shoulder'' of the curve. 

While monitoring the FWHM provides valuable proof of the existence of ASE, it is not suited for a quantitative threshold measurement, by virtue of the absence of one single clear break point. In some cases the FWHM is simply ill-defined, such as for materials with multiple-peak spectra, like organics with vibronic bands. In that case, ASE emerges from the peak with the highest gain \cite{kim_extremely_2017}, and the FWHM drops abruptly when ASE reaches twice the height of other peaks \cite{milanese_determination_2020}, resulting in a clear threshold overestimation. Similarly, when PL and absorption overlap significantly, the gain spectrum is red-shifted compared to the PL spectrum, causing the ASE peak to emerge away from the PL maximum \cite{milanese_amplified_2022,tian_electrically_2025}. Also in that case, the drop in FWHM appears sharper than it is and does not accurately reflect the transparency threshold. 

\section{Influence of the stripe width on the ASE threshold}
\label{width}

\begin{figure*}[t!]
\centering
  \includegraphics[width=\linewidth]{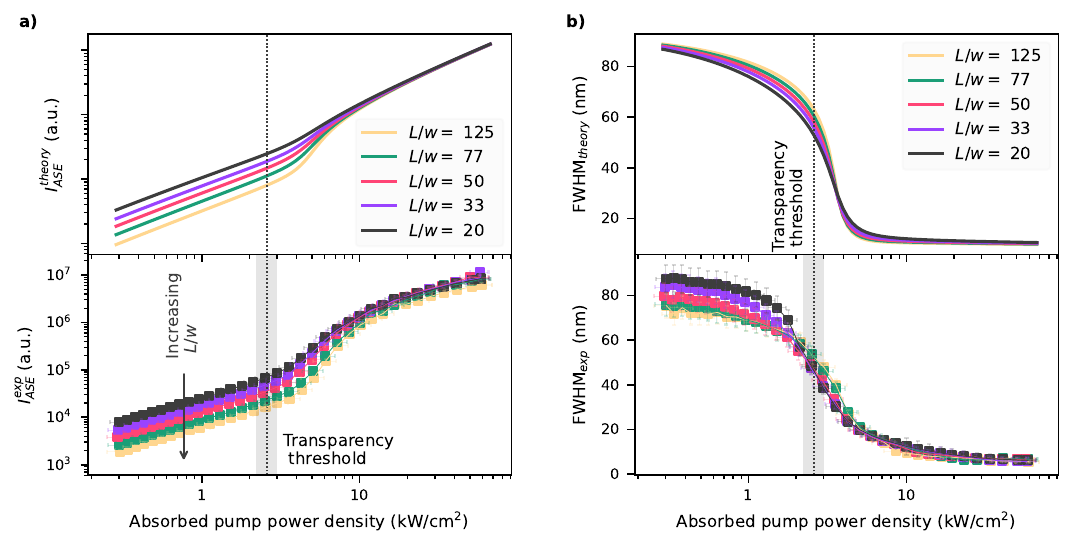}
\caption{\textbf{Influence of the stripe width on ASE intensity and FWHM curves.} \textbf{a)} Simulated (top) and experimentally recorded (bottom) ASE intensity vs. pump intensity curves for varying stripe width at fixed stripe length of $L = \SI{1}{cm}$, leading to varying aspect ratios (length/width) from 20 ($w = \SI{500}{\micro m}$) to 125 ($w = \SI{80}{\micro m}$) of our F8$_{0.9}$BT$_{0.1}$ film. The curves were simulated with the experimentally measured photophysical parameters and stripe dimensions. \textbf{b)} The corresponding spectral width curves.}
\label{fig:widths}
\end{figure*}

The stripe width is an important user-controlled parameter, but usually chosen arbitrarily. We simulated and recorded VPI curves experimentally for varying stripe aspect ratios $L/w$ (length-to-width) ranging from 20 to 125 at a constant stripe length ($L = $ \SI{1}{cm}, corresponding to $\alpha L = 7.3$, and $w = 80$--\SI{500}{\micro m}), ensuring that our 1D model remains approximately valid. Simulation and experimental results are shown in Fig. \ref{fig:widths}a and \ref{fig:widths}b for the intensity and FWHM, respectively.

The simulated intensity curves agree well with the experimental data, despite the already previously noted slight discrepancy in the absolute magnitude of the contrast. Increasing stripe width reduces the contrast between PL and gain-saturation regimes, while the pseudo-threshold position is affected weakly and slightly shifts to higher values at large aspect ratios. 

The contrast reduction is formally equivalent to the behavior of S-shaped curves in micro- and nanolasers \cite{Yokoyama1989}. Here, the ratio $w/L$ acts analogously to the $\beta$-factor, as both are linked to the stimulated-emission solid angle. In the limit of a sufficiently wide stripe, the contrast vanishes, in a formal analogy to what is observed in thresholdless lasers.

Simulated FWHM curves are also in fair agreement with experiments (see Fig. \ref{fig:widths}b), and remain mostly unaffected by the stripe width. This shows that the essence of ASE propagation -- which by nature is two-dimensional in thin films -- is rather well captured by our 1D model down to aspect ratios of 20.

We notice that for the narrowest stripes, the below-threshold FWHM is about 10--\SI{20}{nm} lower than for the largest stripe widths. This is due to the fact that the edge-emitted PL in narrow stripes is red-shifted due to reabsorption (see Supplementary Note 10), whose spectral dependence is not captured by the modeling. 

\begin{figure}[!t]
\centering
\centering
\includegraphics[width=\linewidth]{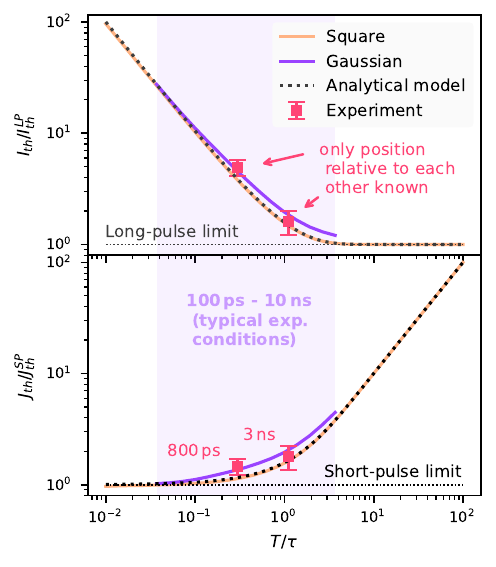}
\caption{\textbf{Influence of pump pulse duration on ASE threshold.} Calculated threshold intensity normalized to the Long-Pulse or Continuous-Wave limit (top) and calculated threshold energy density normalized to the Short-Pulse limit (bottom) plotted against the pump pulse duration normalized to the excited-state lifetime of our F8$_{0.9}$BT$_{0.1}$ polymer. Since our available pump pulse widths lie neither in the long-pulse, nor in the short-pulse limit regime, we can only compare the position of the experimental points relative to each other with the theoretical prediction.}
\label{fig:pulse_durations}
\end{figure}

In conclusion, the stripe width has an insignificant impact on the threshold determination. It should be chosen sufficiently narrow to ensure a high enough contrast, to clearly identify the threshold, but remain sufficiently wide to ensure that the signal reaching the detector is high enough.

\section{Influence of the pump pulse duration on the ASE threshold} 
\label{sec:pump_pulse_duration}

The pump pulse duration is an often overlooked experimental parameter that can lead to a surprisingly high overestimation of the threshold and dictates whether the correct unit is a power or an energy density. In the literature, reported ASE thresholds span a vast variety of pump pulse durations $T$, from a few hundred fs \cite{yakunin_low-threshold_2015, Wang2021} – far smaller than the excited state lifetime ($T \ll \tau$) – to nanosecond pulses ($T \sim \tau$) \cite{mamada_low_2018, Rahane2024, DeGiorgi2019}.

The ASE threshold is either expressed as a power density or intensity $I_\mathrm{th}$ (in W/m$^2$), relevant when the excited-state population has reached a (quasi-) steady-state regime, or as a fluence $J_\mathrm{th}$ (in J/m$^2$) when the excitation is much shorter than the exciton lifetime ($T \ll \tau$). In the frequent intermediate regime, where $T$ (defined as the FWHM) is $\sim \tau$, the threshold depends on the pulse duration.

To quantify this, we calculated the transparency threshold condition for various pulse durations $T$, with a square and, more realistically, a Gaussian temporal profile. The top of Fig. \ref{fig:pulse_durations} shows that the transparency threshold intensity $I_\mathrm{th}$ decreases with $T/\tau$ and converges towards a lower limit for $T/\tau \rightarrow \infty$, referred to as the ``Long-Pulse'' limit $I_\mathrm{th}^\mathrm{LP}$. Physically, this arises because pulses that are shorter than the lifetime must have higher intensities to reach threshold.

Similarly, the bottom plots of Fig. \ref{fig:pulse_durations} show how the threshold fluence $J_\mathrm{th}$ is affected by the pulse duration. For $T \ll \tau$ it converges towards a ``Short-Pulse'' fluence $J_\mathrm{th}^\mathrm{SP}$. For long pulses, the threshold fluence increases linearly with $T$ and ceases to be a meaningful quantity, while the threshold intensity, $I_\mathrm{th}=J_\mathrm{th}/T$, remains constant. Only $J_\mathrm{th}^\mathrm{SP}$ and $I_\mathrm{th}^\mathrm{LP}$ constitute intrinsic properties of a given active thin-film. 

The dependence of $J_\mathrm{th}$ or $I_\mathrm{th}$ on $T$ for square pulses follows a simple analytical capacitor-charging law (Supplementary Note 13). For a square pulse of duration $T$, the transparency threshold intensity (resp. fluence) is related to the physically-relevant Long-Pulse intensity (resp. Short-Pulse fluence) by:
\begin{equation}
    F_\mathrm{I}(T) = \frac{I_\mathrm{th}(T)}{I_\mathrm{th}^\mathrm{LP}} =\frac{1}{1- e^{-T/ \tau}},
    \label{eq:correct_power}
\end{equation}
\begin{equation}
    F_\mathrm{J}(T) = \frac{J_\mathrm{th}(T)}{J_\mathrm{th}^\mathrm{SP}} = \frac{T}{\tau} \frac{1}{1 - e^{-T/\tau}},
    \label{eq:correct_energy}
\end{equation}
with the conversion between Long- and Short-Pulse limit thresholds being $J_\mathrm{th}^\mathrm{SP} = I_\mathrm{th}^\mathrm{LP} \tau$. As shown in Fig. \ref{fig:pulse_durations}, both coincide remarkably well with our complete model.

Experimental validation is challenging because no single laser source offers tunable pulse durations spanning the crucial nanosecond timescale. In order to validate this theoretical work, we measured the ASE threshold of our F8$_{0.9}$BT$_{0.1}$ film with two different N$_2$-lasers at \SI{337}{nm}, with pulse durations of \SI{0.8}{ns} and \SI{3}{ns}, respectively (see Methods). The value of $I_\mathrm{th}^\mathrm{LP}$ is not accessible, since in organic semiconductors the long-pulse or continuous-wave (CW) regime is fundamentally hindered by Triplet Absorption and Singlet-Triplet Annihilation \cite{forget_organic_2013}. Therefore, only the ratio between thresholds can provide information about the validity of the simulated curves. As shown in Fig. \ref{fig:pulse_durations}, the agreement with theoretical predictions is fair. The measured threshold intensity at \SI{0.8}{ns} is 3.1 times higher than the one at \SI{3}{ns}, compared to 2.6 times, as predicted by Eq. (\ref{eq:correct_power}). The full threshold conversions are shown in Fig. \ref{tab:summary} for our F8$_{0.9}$BT$_{0.1}$ and in Supplementary Fig. 29 for our BSBCz film.

\begin{figure*}[!t]
\centering
\centering
\includegraphics[width=\linewidth]{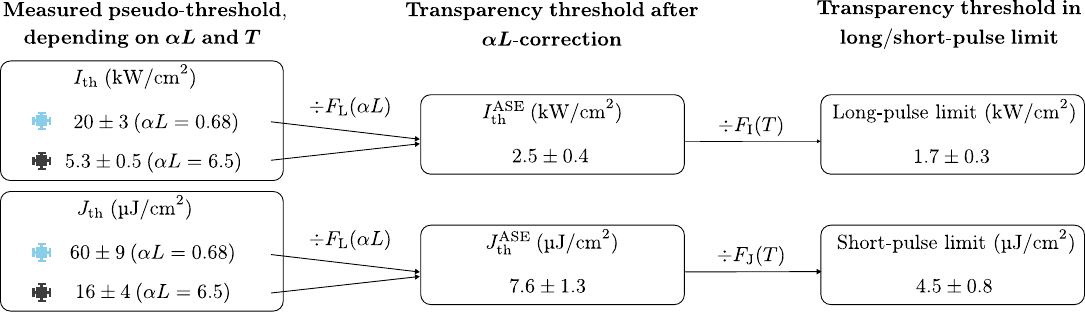}
\caption{\textbf{Corrections of ASE thresholds measured in F8$_{0.9}$BT$_{0.1}$}. Exemplary pseudo-thresholds extracted from Fig. \ref{fig:lengths_experimental}a are first converted into the transparency threshold (corresponding to a division by $F_\mathrm{L} (\alpha L)$, Eq. (\ref{eq:fit})), accounting for the overestimation due to finite stripe length relative to the waveguide attenuation length $L_{\mathrm{att}} = 1/\alpha$. Next, they are converted into the Long- and Short-Pulse intensity ($I$) and fluence ($J$) limits by division with $F_\mathrm{I(J)}$ (Eq. (\ref{eq:correct_power}) and (\ref{eq:correct_energy})), in which the threshold is independent of the pump pulse duration $T$, since the medium reaches either a steady state or undergoes a single excitation-emission cycle. Only after both corrections is the threshold a truly local property of the active thin film.} 
\label{tab:summary}
\end{figure*}

\section{Discussion -- experimental guidelines}
\label{sec:conclusion}

ASE thresholds obtained from VPI measurements do not generally constitute an intrinsic property of an active waveguide. Viewing ASE as a resonator-less laser calls for a consistent threshold definition: the ASE threshold corresponds to transparency at the wavelength of maximum gain. Only in this way is the threshold a truly \textit{local} property of the thin film that does not depend on experimental conditions, especially the stripe length. 

The passive loss coefficient $\alpha$ is a critical parameter that should be measured or estimated with every report of an ASE threshold. 

For $\alpha L \ll 1$, the onset of stimulated emission is clearly governed by the stripe length. In contrast, for $\alpha L \gg 1$, the relevant scale becomes the attenuation length $L_{\mathrm{att}} = 1/\alpha$. Below transparency, PL originating from regions $L > L_{\mathrm{att}}$ is fully attenuated before reaching the detector. When overcoming transparency, ASE from the back of the stripe reaches the stripe exit, resulting in a sharp intensity break point corresponding to the true transparency threshold. The relative overestimation of the pseudo-threshold is therefore ruled by the ratio $L/L_{\text{att}} = \alpha L$. To confirm this, multiple simulations were conducted (shown in Supplementary Fig. 11) for different values of $\alpha$ and $L$ leading to the same value of their product $\alpha L$, which yield an identical relative overestimation. The overestimation factor $F_\mathrm{L}$ is thus indeed a function of $\alpha L$.
We can then reconcile the different threshold definitions given in Section \ref{sec:whatis}: while those by Peters \cite{peters_amplified_1971} and Cerdan \cite{cerdan_simultaneous_2020} indeed describe a pseudo-threshold that scales as $1/L$, the transparency threshold is just its limit for long stripes.

For the organic semiconductors considered in this work, all stripe lengths resulted in pseudo-thresholds, since the value of $\alpha L$ never significantly exceeded 10. 

The overestimation due to the stripe length shown in Equation (\ref{eq:fit}) can be rewritten as $F_\mathrm{L}(\alpha L) = 1 + L_c/L$, with the simple message that the threshold will be overestimated by more than a factor of 2 when the stripe length is chosen smaller than the \textit{critical length} $L = L_c = A  L_\mathrm{att}$. As a simple rule of thumb, $L_c \approx 3 L_\mathrm{att}$ in the absence of ESA, in an otherwise perfect 4-level system. For the thin films studied in this work, the critical length is \SI{5.6}{mm} for F8$_{0.9}$BT$_{0.1}$ and \SI{3.7}{mm} for BSBCz. It is reasonable to conclude that many thresholds reported in the literature for low-loss materials with mm-sized stripes are overestimated pseudo-thresholds. Paradoxically, the VPI method yields pseudo-thresholds in low-loss materials, while in materials with high losses (where correspondingly high gains can still lead to low thresholds) the transparency threshold should be revealed naturally.

Regardless of the waveguide losses, the stripe length $L$ should be as long as experimental constraints permit, primarily limited by the ability to maintain a sufficiently uniform pump irradiance profile. Ideally, the loss coefficient $\alpha$ should be measured independently. For rapid ASE-threshold screening, where such additional characterization may be impractical, we suggest as a first step measuring at least two VPI curves with different stripe lengths, such as $L$ and $L/2$: a measured threshold decreasing with $L$ is a clear signature of a pseudo-threshold, whereas an $L$-independent value corresponds to transparency.

Our model explains why ASE thresholds are often difficult to identify from the gradual slope change around the break point. This smooth transition reflects the large fraction of spontaneous emission coupled into the ASE mode by waveguiding. A large stripe width-to-length ratio $w/L$ further increases the optical étendue of the ASE beam. Stripe width thus provides another experimentally adjustable parameter that affects the contrast of the VPI curve without shifting the threshold. Formally, $w/L$ plays a role analogous to the $\beta$ factor in small lasers and should be chosen small enough to keep a sharp transition.

Finally, any report of ASE threshold should carefully specify the pulse characteristics of the pump source, as the transparency threshold depends on the ratio of pump pulse duration and excited state lifetime. This dependence disappears only in the Long- and Short-Pulse limits, where the threshold is naturally expressed in terms of intensity and fluence, respectively. Unfortunately, most lasers used for ASE measurements have pulse durations between 100 ps and 10 ns and, for $\tau \sim \SI{1}{ns}$, fall right into the intermediate regime where $0.1 \lesssim T/\tau \lesssim 10$. Simple approximate analytical overestimation factors $F_\mathrm{I}(T)$ and $F_\mathrm{J}(T)$ are given by Eq. (\ref{eq:correct_power}) and (\ref{eq:correct_energy}). As a simplified rule of thumb, choosing a fluence if $\frac{T}{\tau}<1$ and an intensity otherwise ensures that the overestimation stays below 100\%.

\bigskip

In conclusion, the intrinsic ASE (or transparency) threshold intensity $I_\mathrm{TT}$ can be estimated from a limited set of available data: the measured pseudo-threshold $I_\mathrm{PS}$, the passive loss coefficient $\alpha$, the stripe length $L$, the pump pulse duration $T$ and the excited-state lifetime $\tau$. It is given by:
\begin{equation}
    I_\mathrm{TT} \approx I_\mathrm{PS} \times \frac{(1 - e^{-T/\tau})}{(1 + \frac{A}{\alpha L})}
    \label{eq:correction_formula}
\end{equation}

where for short pulses $I_\mathrm{TT}$ and $I_\mathrm{PS}$ are replaced by $J_\mathrm{TT}$ and $J_\mathrm{PS}$ and the expression multiplied by $\tau/T$.
The value for the dimensionless parameter $A$ is slightly material-dependent and depends on the amount of pump-induced (active) extra-losses in the material that are not accounted for by the waveguide passive loss coefficient $\alpha$. It is $\approx 3$ in an ideal 4-level system. In a more realistic system where Singlet Excited-state absorption is considered, the parameter $A$ was found to be around 4 for the two different materials investigated. In Fig. \ref{tab:summary} and Supplementary Fig. 29 these corrections are applied to pseudo-thresholds obtained on the two organic semiconductors used in this work. 

We hope this work will encourage new practices, contribute to the building of a more consistent framework for lasing material benchmarking, and help to improve the robustness and comparability of the ASE threshold, potentially inspiring new synthetic approaches toward non-epitaxial laser diodes.

\section{Methods}

\subsection{ASE simulation - framework}
\label{sec:appendix_model}

Here, the propagation and rate equations used in the simulation are detailed. In Supplementary Note 2, we discuss and justify in detail all underlying assumptions and approximations made. We use notations that are standard for organic semiconductors, with the ground state denoted as $S_0$ and the upper laser level (the first singlet state) referred to as $S_1$. Excited vibrational levels of $S_1$ and $S_0$, which decay rapidly in the order of picoseconds to hundreds of femtoseconds \cite{forget_organic_2013}, represent the upper level for pump transition and the lower level for lasing transition, respectively. Since ASE is broadband and incoherent, and because of the absence of feedback or other effects that would introduce a sensitivity to the phase, calculating the propagation of a scalar ASE intensity instead of a field is sufficient.

The propagation of the spectral irradiance $I^{\pm}(z, t, \lambda)$ (with units \SI{}{W.m^{-2}.nm^{-1}} and commonly referred to as the intensity in laser theory) is described at position $z$, time $t$ and wavelength $\lambda$ for both propagation directions of the stripe ($+$) and ($-$) by the advection equation \cite{ganiel_amplified_1975}
\begin{multline}
    \frac{1}{v_{\mathrm{g}}} \frac{\partial I^{\pm}(z, t, \lambda)}{\partial t} \pm \frac{\partial I^{\pm}(z, t, \lambda)}{\partial z} = \bigg\{ \underbrace{\Gamma \sigma_{\mathrm{em}}(\lambda)S_1(z, t)}_{\text{gain coefficient}}  -  \\ \underbrace{\alpha_{\mathrm{w}}(\lambda)}_{\text{waveguide loss coefficient}} - \underbrace{\Gamma \sigma_{\mathrm{abs}}(\lambda) S_0(z,t)}_{\text{reabsorption $S_0 \rightarrow S_1$}} \\ - \underbrace{\Gamma \sigma_{\mathrm{ESA}}(\lambda) S_1(z,t)}_{\text{ESA $S_1 \rightarrow S_n$}} \bigg\} I^{\pm}(z, t, \lambda)  + \underbrace{p(z, \lambda) S_1(z, t)}_{\text{Spont. Emission}},
    \label{eq:ASE_gain_sat}
\end{multline}
where $v_\mathrm{g}$ is the group velocity, $\Gamma$ is the modal confinement factor (supposed to be independent of pump absorption, see Supplementary Note 2), assuming the waveguide to allow a single TE$_0$ mode, $\sigma_\mathrm{em}(\lambda)$ is the stimulated emission cross section, put in relation to the PL spectrum by the Strickler-Berg formula \cite{strickler_relationship_1962}, $S_0(z,t)$ and $S_1(z,t)$ are the ground and excited state population densities (in m$^{-3}$), $\alpha_\mathrm{w}(\lambda)$ the passive waveguide loss coefficient due to all sources of scattering or substrate absorption, $\sigma_\mathrm{abs}(\lambda)$ the $S_0 \rightarrow S_1$ absorption cross section, $\sigma_\mathrm{ESA}(\lambda)$ the Excited (singlet) State Absorption (ESA) cross section. The spontaneous emission or PL source term is proportional to $S_1(z,t)$ via the factor $p(z, \lambda)$, which describes the PL power per unit wavelength emitted into the solid angle $\Omega(z)$. This solid angle relates to the fraction of light emitted at position $z$ that reaches the edge facet at $z=L$. In the plane perpendicular to the film, $\Omega(z)$ is set by total internal reflection, while in the in-plane direction it is defined by the stripe exit opening as seen from position $z$:
\begin{equation}
    p(z, \lambda) = \frac{\Omega(z)}{4 \pi} hc \frac{  E(\lambda)}{\overline{\lambda}_{\mathrm{F}}} \frac{\Phi_{\mathrm{PL}}}{\tau},
    \label{eq:s_lambda}
\end{equation}
with
\begin{align}
    \Omega(z) = 4 \sqrt{1 - \frac{n_{\mathrm{s}}^2}{n_{\mathrm{f}}^2}} \arctan \bigg( \frac{w}{2(L-z)} \bigg).
    \label{eq:solid}
\end{align}
where $E(\lambda$) is the normalized PL spectrum, $\Phi_\mathrm{PL}$ the Photoluminescence Quantum Yield (PLQY), $\overline{\lambda}_\mathrm{F}$ the mean fluorescence wavelength, $\tau$ the lifetime of $S_1$, $h$ the Planck constant, $c$ the speed of light in vacuum, $n_\mathrm{s}$ and $n_\mathrm{f}$ the refractive indices of substrate and film respectively, $w$ the stripe width and $L$ the stripe length.

The dynamics is governed by the rate equation for $S_1$:
\begin{multline}
    \frac{\partial S_1(z,t)}{\partial t} = \underbrace{\sigma_{\mathrm{abs}} (\lambda_{\mathrm{p}}) \lambda_{\mathrm{p}} \frac{I_{\mathrm{p}}(t)}{hc} S_0(z,t)}_{\text{absorption $S_0 \rightarrow S_1$}} - 
    \underbrace{[k_{\mathrm{F}} + k_{\mathrm{ISC}}] S_1(z,t)}_{\substack{\text{spontaneous emission} \\ \text{and} \\ \text{Intersystem Crossing}}} \\ + \bigg[ \underbrace{\int \sigma_{\mathrm{em}}(\lambda) \frac{\lambda \big[I^{+}(z, t, \lambda) + I^{-}(z, t, \lambda)\big]}{hc} d\lambda}_{\text{stimulated emission}} \bigg] S_1(z,t) \\ + \bigg[
    \underbrace{\int \sigma_{\mathrm{abs}}(\lambda) \frac{\lambda \big[I^{+}(z, t, \lambda) + I^{-}(z, t, \lambda)\big]}{hc} d\lambda}_{\text{reabsorption $S_0 \rightarrow S_1$}} \bigg] S_0(z,t),
    \label{eq:rate}
\end{multline}
where $I_\mathrm{p}(t)$ is the pump intensity in \SI{}{W.m^{-2}}, assumed monochromatic at $\lambda_\mathrm{p}$ and $k_\mathrm{F}$ and $k_\mathrm{ISC}$ the spontaneous emission and Intersystem Crossing rates. Equation (\ref{eq:rate}) can be extended to include bimolecular processes (Singlet-Singlet, Singlet-Triplet, Singlet-Polaron, Triplet-Triplet annihilation etc.), which we neglected here, since they are second-order processes and do not affect our results. Similarly, we consider nanosecond pulses and the theoretically expected long-pulse behavior in the \textit{absence} of triplet absorption. Thus we neglected Intersystem Crossing (ISC), which leads to a triplet buildup with a rate of typically \SI{E7}{s^{-1}} \cite{forget_organic_2013}. In our system we need the addition of ESA as described in Supplementary Note 9. This introduces additional photon losses, but has a negligible impact on the population of $S_1$, due to the very short lifetime of higher-lying singlet states. While ESA is needed for quantitative agreement with experiments, it does not affect the qualitative shape of the VPI curves \cite{efthimiopoulos_amplification_1981}.

Last, we do not have any information about the absorption cross section in the spectral range of ASE. There, the absorption usually is many orders of magnitude smaller than on the blue side of the PL spectrum and as a result, in a standard absorption measurement, noise and measurement artifacts have a high relative weight on the signal, which our simulation is very sensitive to. Hence, the spectral shape is difficult to assess. Because the waveguide loss coefficient measured with the SES method already contains reabsorption losses at the ASE wavelength, we do not model their spectral shape and regard them as flat (further discussed in Supplementary Note 2.3), which does not drastically impact the threshold in our simulations.

\subsection{Traveling-wave (TW) simulation}

Here, we outline the numerical procedure. For the full details we refer to Supplementary Note 3.3 and 3.4. The main challenge arises from the fact that Eq. (\ref{eq:ASE_gain_sat}) describes ASE propagation only in a single direction, either forward ($+$), or backward ($-$). However, ASE propagates in both directions along the stripe simultaneously. When the pump is strong enough for the gain to saturate, gain saturation induced by ASE traveling forward impacts ASE traveling backward and vice versa. 

With the TW approach, we account for this bidirectionality on the level of a single spatial discretization increment. We discretize space, time and wavelength into sets of equidistant values $\{ z_n \}$, $\{t_m \}$ and $\{ \lambda_q \}$. We choose a forward finite difference approximation for the spatial derivative in Eq. (\ref{eq:ASE_gain_sat}) and the temporal derivative in Eq. (\ref{eq:rate}), corresponding to the explicit Euler method. We tie spatial and temporal computational grids together, so that a single time step $\Delta t$ corresponds to the time light takes to propagate across the length $\Delta z$ of one spatial cell 
\begin{equation}
    \Delta t = \frac{n_\text{eff}}{c} \Delta z,
    \label{eq_Delta_t}
\end{equation}
where $n_\mathrm{eff}$ is the effective refractive index of the guided TE$_0$ mode and the medium is considered to be non-dispersive.

The step sizes $\Delta z$ and $\Delta t$ are chosen small enough so that the Euler-discretization error has no impact on the final result. $\Delta z$ is chosen much smaller than the inverse of the largest gain or extinction coefficient, and much smaller than the stripe width, which is the characteristic length scale on which the solid angle in Eq. (\ref{eq:solid}) rises steeply. $\Delta t$ is chosen much smaller than the fastest timescale occurring during the simulation, which is usually that of stimulated emission. This ensures that Eq. (\ref{eq:rate}) is in a quasi-steady state over a time step. Since the photodynamics is solely given by the rate equation of $S_1$, and since $S_1$ dictates the time dependence in Eq. (\ref{eq:ASE_gain_sat}), the time derivative in Eq. (\ref{eq:ASE_gain_sat}) can be dropped and Eq. (\ref{eq:ASE_gain_sat}) can be solved in a quasi-steady state in \textit{both} directions over each cell. Because the choice of $\Delta t$ linearizes Eq. (\ref{eq:rate}), the infinitesimal changes in $S_1$ at position $z_n$ due to stimulated emission from both directions can simply be added up, and mutually induced gain saturation is taken into account correctly at the single-cell level. Over the simulation time, all infinitesimal contributions to $S_1$ add up to the correct macroscopic gain profile.

However, as discussed in Supplementary Note 3.4, choosing $\Delta z$ reasonably dictates a wastefully small time step $\Delta t$ via Eq. (\ref{eq_Delta_t}). This results in a largely wasted computational effort, which we alleviate with the Fast-Transit approximation.

\subsection{Fast-Transit approximation}
In the FT approximation, fully discussed in Supplementary Note 3.5, time and spatial increments are decoupled and only the integration stability binds their choice. Since the time increment does not enter the discretized version of Eq. (\ref{eq:ASE_gain_sat}), ASE can be propagated over the \textit{entire stripe length} instead of a single cell, as long as $S_1$ changes insignificantly over the transit time. As in the full TW model, the timescale of stimulated emission at high pump intensities limits the choice of $\Delta t$. However, gain clamping at the stripe ends drastically reduces the net-rate of stimulated emission, which expands the stability bound and allows us to decouple the ASE intensity over stripe lengths of more than a few centimeters.

Analogous to the full TW model, the time derivative in Eq. (\ref{eq:ASE_gain_sat}) is dropped, and at each time step $I^+$ and $I^-$ are propagated across the full stripe length independently. Equation (\ref{eq:rate}) remains discretized over the now much larger choice of $\Delta t$, and analogously to the full TW model, the change in $S_1$ due to stimulated emission from both directions is incremental, and $I^+$ and $I^-$ can be simply added up.

Supplementary Note 3.5 examines the validity of the approximation by comparing saturated gain profiles obtained from the full traveling-wave simulation and from the FT approximation for identical parameters. Both methods yield identical results (Supplementary Fig. 7) in a situation that is close to our experimental conditions (a pulse with \SI{0.8}{ns} risetime). All simulations reported here therefore use the FT approximation. For shorter pulses or steeper rise times, a richer dynamics, including relaxation oscillations, could appear and compromise the validity of the FT approximation. 

\subsection{Sample preparation}
\label{sec:sample_fabrication}

The Poly[(9,9-dioctylfluorenyl-2,7-diyl)-co-(1,4-benzo-{2,1',3}-thiadiazole)] 10\% benzothiadiazole (F8$_{0.9}$BT$_{0.1}$) polymer was purchased from Montreal Optoelectronics (formerly American Dye Source) under the label OMI233YE (formerly ADS233YE) and used without further purification. The material was first dissolved in toluene (Sigma Aldrich, HPLC Plus) with a concentration of \SI{32.5}{mg/ml}. The film was then realized by spin coating on a microscope glass plate at \SI{1000}{rpm}, leading to a layer thickness of \SI{350(5)}{nm}, measured with a Dektak profilometer. 

A 4,4'-\allowbreak bis[(\textit{N}-\allowbreak carbazole)\allowbreak styryl]\allowbreak biphenyl (BSBCz) neat film was prepared by thermal evaporation onto a microscope glass substrate, with a deposition rate of \SI{0.6}{\angstrom/s}. BSBCz was synthesized according to \cite{aimono_100_2005}. The layer thickness was determined to be \SI{160(7)}{nm} with a Dektak profilometer. 

Both film thicknesses lie below the cutoff thickness for TE$_{n>0}$ or TM modes, allowing only a single confined TE$_0$-mode. This was verified using the 1-D mode solver for dielectric multilayer slab waveguides by Manfred Hammer \cite{waveguide}.

\subsection{Photophysical characterizations}
\label{sec:photophysics}

We required the knowledge of the main linear photophysical properties of F8$_{0.9}$BT$_{0.1}$ for our simulations, detailed in Supplementary Table 3.

The Photoluminescence Quantum Yield (PLQY) of F8$_{0.9}$BT$_{0.1}$ was measured with a Hamamatsu Photonics Quantaurus-QY absolute quantum yield spectrometer, with excitation at \SI{320}{nm}. The excited state lifetime was extracted from a transient PL decay measurement using a Hamamatsu Photonics Quantaurus-Tau fluorescence lifetime measurement system. The optical indices were measured by Variable Angle Spectroscopic Ellipsometry (VASE), using a Semilab rotating compensator ellipsometer (RCE), at three different incident angles ($65^\circ$, $70^\circ$ and $75^\circ$). All details about the ellipsometric measurements are given in Supplementary Note 11.
The absorption spectra of the films were measured with a SHIMADZU UV-3600i Plus spectrometer, and the emission spectra with a JASCO FP-8600 PL spectrometer. 

\subsection{ASE Measurement system}
\label{sec:setup}
The experimental setup for the ASE VPI measurement on F8$_{0.9}$BT$_{0.1}$ is shown in Fig. \ref{fig:first}d. We used a Nitrogen laser as the pump source (Stanford Research Systems NL100, randomly polarized, \SI{337}{nm}, \SI{3}{ns}), and a similar laser with shorter pulses for the study related to the pump pulse duration in Section \ref{sec:pump_pulse_duration} (USHO KEN-C6020, \SI{0.8}{ns}). In order to illuminate the sample with a stripe of variable length and width while keeping a homogeneous rectangular top-hat irradiance across the stripe (see Supplementary Fig. 13), we used a rectangular slit with adjustable aperture in two dimensions (Owis SP40). The laser beam is first enlarged to homogeneously cover the whole slit, which is then relay-imaged onto the sample in order to obtain sharp edges on the sample without Fresnel diffraction \cite{Rabbani-Haghighi2009}. Relay-imaging also allows obtaining long stripes: here the combination of \SI{100}{mm}/\SI{200}{mm}-focal-length lenses enables stripe lengths onto the sample up to \SI{12}{mm}. The sideways emitted ASE signal is collected with an optical fiber (\SI{400}{\micro m} in diameter, Numerical Aperture NA = 0.5) set near the sample edge without any additional collecting optics, and connected to a Horiba IHR-550 spectrometer (150 grooves/mm grating) equipped with a Synapse BIUV CCD camera. The stripe dimensions were measured, after proper calibration, by imaging the PL emitted perpendicularly to the film with an imaging system consisting of lenses $L_3$ and $L_4$ with a combination of focal lengths of \SI{150}{mm}/\SI{100}{mm} and a beam profiler (WinCamD, DataRay Inc.).

The ASE measurement setup used for the BSBCz film is almost identical. As an excitation source we used a USHO KEC-150 pulsed N$_2$ laser with a pulse duration of \SI{0.9}{ns}. The outcoupled ASE signal was imaged with a Nikon infinity-corrected, flat-field, reflected-light objective for opaque samples with a $10\times$ magnification and NA~=~0.3 onto a multimode fiber (\SI{15}{\micro m} diameter, NA = 0.39). For the spectra acquisition we used an Ocean Optics Maya 2000 Pro high-sensitivity spectrometer.

\section*{Data availability}
The data generated in this study, including the data underlying all plots in the main text and in the Supplementary Information, will be provided as Source Data with the published version and are available from the corresponding authors upon request.

\section*{Code availability}
The custom simulation code implementing the bidirectional ASE model and the Fast-Transit approximation used in this study, together with documentation and usage examples, is openly available on Zenodo at \url{https://doi.org/10.5281/zenodo.24471203}.

{\scriptsize\RaggedRight\hfuzz=35pt\hbadness=10000

}

\section*{Acknowledgments}
We thank Xiaoyi Zhu, Carmen Ruiz-Herrero and David Duché for performing the Variable Angle Spectroscopic Ellipsometry measurements on the F8$_{0.9}$BT$_{0.1}$ films, at the Institut Matériaux Microélectronique Nanosciences de Provence (IM2NP), Aix-Marseille Université. We also thank Robin Troiville-Cazilhac who performed fluorescence lifetime and PLQY measurements on these films. We thank Hamza Bouzid for the thin-film thickness profilometric measurements, and Valerio Longo for preliminary discussions about the simulation strategy. We thank Yusei Kaya for the automation of the measurement setup used for the acquisition of ASE curves on the BSBCz film. The authors acknowledge the use of the computing facilities of the MAGI high performance computer of Université Sorbonne Paris Nord.

\section*{Author contributions}

G.M. designed and conducted the study, developed the theoretical framework, performed the simulations and experiments, analyzed the data, drafted and wrote the manuscript. I.H. performed the initial experiment that motivated this study. E.J.W. contributed to the experimental investigations and data acquisition. A.J. contributed through scientific discussions and interpretation of the results. F.M. and C.A. provided equipment and infrastructure for the photophysical and ASE measurements and contributed to discussions of the experimental results. S.F. contributed in developing the project, performed experiments and data analysis and contributed to the manuscript. S.C. developed the original concepts, co-designed the experiments with G.M., interpreted the results, wrote and revised the manuscript, and supervised the project. All authors contributed to the manuscript.

\section*{Funding}
This work has been funded by ANR ``PULSE'' (ANR-20-CE30-0026-01) and ``MELODIE'' (ANR-23-CE06-0027-01). Part of Georg Merklin's predoctoral contract was funded by CNRS. Part of this work has been funded by IRP LUX-ERIT and by OPERA, Kyushu University.

\section*{Competing interests}
The authors declare no competing interests.

\typeout{get arXiv to do 4 passes: Label(s) may have changed. Rerun}

\begin{thebibliography}{10}
\expandafter\ifx\csname url\endcsname\relax
  \def\url#1{\texttt{#1}}\fi
\expandafter\ifx\csname urlprefix\endcsname\relax\def\urlprefix{URL }\fi
\providecommand{\bibinfo}[2]{#2}
\providecommand{\eprint}[2][]{\url{#2}}

\bibitem{forget_organic_2013}
\bibinfo{author}{Forget, S.} \& \bibinfo{author}{Chénais, S.}
\newblock \emph{\bibinfo{title}{Organic solid-state lasers}}, vol.
  \bibinfo{volume}{175} of \emph{\bibinfo{series}{Springer Series in Optical
  Sciences}} (\bibinfo{publisher}{Springer}, \bibinfo{address}{Berlin,
  Heidelberg}, \bibinfo{year}{2013}).

\bibitem{Calzado2012}
\bibinfo{author}{Calzado, E.~M.}, \bibinfo{author}{Ram{\'{i}}rez, M.~G.},
  \bibinfo{author}{Boj, P.~G.} \& \bibinfo{author}{Garc{\'{i}}a, M. A.~D.}
\newblock \bibinfo{title}{Thickness dependence of amplified spontaneous
  emission in low-absorbing organic waveguides}.
\newblock \emph{\bibinfo{journal}{Appl. Opt.}} \textbf{\bibinfo{volume}{51}},
  \bibinfo{pages}{3287--3293} (\bibinfo{year}{2012}).

\bibitem{Anni2013}
\bibinfo{author}{Anni, M.}, \bibinfo{author}{Perulli, A.} \&
  \bibinfo{author}{Monti, G.}
\newblock \bibinfo{title}{Thickness dependence of the amplified spontaneous
  emission threshold and operational stability in poly(9,9-dioctylfluorene)
  active waveguides}.
\newblock \emph{\bibinfo{journal}{J. Appl. Phys.}}
  \textbf{\bibinfo{volume}{111}}, \bibinfo{pages}{093109}
  (\bibinfo{year}{2012}).

\bibitem{JESPERSEN2005262}
\bibinfo{author}{Jespersen, K.~G.}, \bibinfo{author}{Yartsev, A.},
  \bibinfo{author}{Pascher, T.} \& \bibinfo{author}{Sundström, V.}
\newblock \bibinfo{title}{Excited state dynamics in alternating polyfluorene
  copolymers}.
\newblock \emph{\bibinfo{journal}{Synth. Met.}} \textbf{\bibinfo{volume}{155}},
  \bibinfo{pages}{262--265} (\bibinfo{year}{2005}).

\bibitem{Mulder2010}
\bibinfo{author}{Mulder, C.~L.} \emph{et~al.}
\newblock \bibinfo{title}{Dye alignment in luminescent solar concentrators:
  {I}. {V}ertical alignment for improved waveguide coupling}.
\newblock \emph{\bibinfo{journal}{Opt. Express}} \textbf{\bibinfo{volume}{18}},
  \bibinfo{pages}{A79--A90} (\bibinfo{year}{2010}).

\bibitem{DalNegro2004}
\bibinfo{author}{{Dal Negro}, L.}, \bibinfo{author}{Bettotti, P.},
  \bibinfo{author}{Cazzanelli, M.}, \bibinfo{author}{Pacifici, D.} \&
  \bibinfo{author}{Pavesi, L.}
\newblock \bibinfo{title}{Applicability conditions and experimental analysis of
  the variable stripe length method for gain measurements}.
\newblock \emph{\bibinfo{journal}{Opt. Commun.}}
  \textbf{\bibinfo{volume}{229}}, \bibinfo{pages}{337--348}
  (\bibinfo{year}{2004}).

\bibitem{Dragic2018}
\bibinfo{author}{Dragic, P.~D.}, \bibinfo{author}{Cavillon, M.} \&
  \bibinfo{author}{Ballato, J.}
\newblock \bibinfo{title}{Materials for optical fiber lasers: A review}.
\newblock \emph{\bibinfo{journal}{Appl. Phys. Rev.}}
  \textbf{\bibinfo{volume}{5}}, \bibinfo{pages}{041301} (\bibinfo{year}{2018}).

\bibitem{svelto_analysis_1998}
\bibinfo{author}{Svelto, O.}, \bibinfo{author}{Taccheo, S.} \&
  \bibinfo{author}{Svelto, C.}
\newblock \bibinfo{title}{Analysis of amplified spontaneous emission: some
  corrections to the {Linford} formula}.
\newblock \emph{\bibinfo{journal}{Opt. Commun.}}
  \textbf{\bibinfo{volume}{149}}, \bibinfo{pages}{277--282}
  (\bibinfo{year}{1998}).

\bibitem{waveguide}
\bibinfo{author}{Hammer, M.}
\newblock \bibinfo{title}{{1-D} mode solver for dielectric multilayer slab
  waveguides}.
\newblock \bibinfo{howpublished}{\url{https://www.siio.eu/oms.html}}.

\bibitem{YOKOYAMA2009127}
\bibinfo{author}{Yokoyama, D.}, \bibinfo{author}{Sakaguchi, A.},
  \bibinfo{author}{Suzuki, M.} \& \bibinfo{author}{Adachi, C.}
\newblock \bibinfo{title}{Horizontal orientation of linear-shaped organic
  molecules having bulky substituents in neat and doped vacuum-deposited
  amorphous films}.
\newblock \emph{\bibinfo{journal}{Org. Electron.}}
  \textbf{\bibinfo{volume}{10}}, \bibinfo{pages}{127--137}
  (\bibinfo{year}{2009}).

\bibitem{Oyama2020Design}
\bibinfo{author}{Oyama, Y.} \emph{et~al.}
\newblock \bibinfo{title}{Design strategy for robust organic semiconductor
  laser dyes}.
\newblock \emph{\bibinfo{journal}{ACS Mater. Lett.}}
  \textbf{\bibinfo{volume}{2}}, \bibinfo{pages}{161--167}
  (\bibinfo{year}{2020}).

\bibitem{Karunathilaka2024BSBCz}
\bibinfo{author}{Karunathilaka, B. S.~B.}
\newblock \emph{\bibinfo{title}{Advanced organic laser systems based on
  {BSB-Cz} and related materials}}.
\newblock Ph.D. thesis, \bibinfo{school}{Kyushu University},
  \bibinfo{address}{Fukuoka, Japan} (\bibinfo{year}{2024}).

\bibitem{Valenta2002}
\bibinfo{author}{Valenta, J.}, \bibinfo{author}{Pelant, I.} \&
  \bibinfo{author}{Linnros, J.}
\newblock \bibinfo{title}{Waveguiding effects in the measurement of optical
  gain in a layer of {Si} nanocrystals}.
\newblock \emph{\bibinfo{journal}{Appl. Phys. Lett.}}
  \textbf{\bibinfo{volume}{81}}, \bibinfo{pages}{1396--1398}
  (\bibinfo{year}{2002}).

\bibitem{mogensen_measurement_1997}
\bibinfo{author}{Mogensen, P.~C.}, \bibinfo{author}{Smowton, P.~M.} \&
  \bibinfo{author}{Blood, P.}
\newblock \bibinfo{title}{Measurement of optical mode loss in visible emitting
  lasers}.
\newblock \emph{\bibinfo{journal}{Appl. Phys. Lett.}}
  \textbf{\bibinfo{volume}{71}}, \bibinfo{pages}{1975--1977}
  (\bibinfo{year}{1997}).

\bibitem{alvaradoleanos_optical_2021}
\bibinfo{author}{Alvarado-Leaños, A.~L.}, \bibinfo{author}{Cortecchia, D.},
  \bibinfo{author}{Folpini, G.}, \bibinfo{author}{Srimath~Kandada, A.~R.} \&
  \bibinfo{author}{Petrozza, A.}
\newblock \bibinfo{title}{Optical gain of lead halide perovskites measured via
  the variable stripe length method: What we can learn and how to avoid
  pitfalls}.
\newblock \emph{\bibinfo{journal}{Adv. Opt. Mater.}}
  \textbf{\bibinfo{volume}{9}}, \bibinfo{pages}{2001773}
  (\bibinfo{year}{2021}).

\bibitem{Barker2015}
\bibinfo{author}{Barker, A.~J.} \& \bibinfo{author}{Hodgkiss, J.~M.}
\newblock \bibinfo{title}{Quantitative decoupling of excited-state absorption
  cross section and population via pump-probe spectroscopy with a strong
  probe}.
\newblock \emph{\bibinfo{journal}{Phys. Rev. Appl.}}
  \textbf{\bibinfo{volume}{4}}, \bibinfo{pages}{024017} (\bibinfo{year}{2015}).

\bibitem{Wang2021}
\bibinfo{author}{Wang, B.}, \bibinfo{author}{Ye, H.}, \bibinfo{author}{Riede,
  M.} \& \bibinfo{author}{Bradley, D.~D.}
\newblock \bibinfo{title}{{Chain conformation control of
  fluorene-benzothiadiazole copolymer light-emitting diode efficiency and
  lifetime}}.
\newblock \emph{\bibinfo{journal}{ACS Appl. Mater. Interfaces}}
  \textbf{\bibinfo{volume}{13}}, \bibinfo{pages}{2919--2931}
  (\bibinfo{year}{2021}).

\bibitem{efthimiopoulos_amplification_1981}
\bibinfo{author}{Efthimiopoulos, T.} \& \bibinfo{author}{Garside, B.~K.}
\newblock \bibinfo{title}{Amplification of spontaneous emission and gain
  measurement in dye amplifiers}.
\newblock \emph{\bibinfo{journal}{Can. J. Phys.}}
  \textbf{\bibinfo{volume}{59}}, \bibinfo{pages}{820--834}
  (\bibinfo{year}{1981}).

\bibitem{Frolov2000}
\bibinfo{author}{Frolov, S.~V.}, \bibinfo{author}{Shkunov, M.},
  \bibinfo{author}{Fujii, A.}, \bibinfo{author}{Yoshino, K.} \&
  \bibinfo{author}{Vardeny, Z.~V.}
\newblock \bibinfo{title}{Lasing and stimulated emission in $\pi$-conjugated
  polymers}.
\newblock \emph{\bibinfo{journal}{IEEE J. Quantum Electron.}}
  \textbf{\bibinfo{volume}{36}}, \bibinfo{pages}{2--11} (\bibinfo{year}{2000}).

\bibitem{campoy-quiles_ellipsometric_2005}
\bibinfo{author}{Campoy-Quiles, M.} \emph{et~al.}
\newblock \bibinfo{title}{Ellipsometric characterization of the optical
  constants of polyfluorene gain media}.
\newblock \emph{\bibinfo{journal}{Adv. Funct. Mater.}}
  \textbf{\bibinfo{volume}{15}}, \bibinfo{pages}{925--933}
  (\bibinfo{year}{2005}).

\end{thebibliography}


\begin{thebibliography}{10}
\expandafter\ifx\csname url\endcsname\relax
  \def\url#1{\texttt{#1}}\fi
\expandafter\ifx\csname urlprefix\endcsname\relax\def\urlprefix{URL }\fi
\providecommand{\bibinfo}[2]{#2}
\providecommand{\eprint}[2][]{\url{#2}}

\bibitem{forget_organic_2013}
\bibinfo{author}{Forget, S.} \& \bibinfo{author}{Chénais, S.}
\newblock \emph{\bibinfo{title}{Organic solid-state lasers}}, vol.
  \bibinfo{volume}{175} of \emph{\bibinfo{series}{Springer {Series} in
  {Optical} {Sciences}}} (\bibinfo{publisher}{Springer},
  \bibinfo{address}{Berlin, Heidelberg}, \bibinfo{year}{2013}).

\bibitem{karl_flexible_2018}
\bibinfo{author}{Karl, M.} \emph{et~al.}
\newblock \bibinfo{title}{Flexible and ultra-lightweight polymer membrane
  lasers}.
\newblock \emph{\bibinfo{journal}{Nat. Commun.}} \textbf{\bibinfo{volume}{9}},
  \bibinfo{pages}{1525} (\bibinfo{year}{2018}).

\bibitem{yoshida_electrically_2023}
\bibinfo{author}{Yoshida, K.} \emph{et~al.}
\newblock \bibinfo{title}{Electrically driven organic laser using integrated
  {OLED} pumping}.
\newblock \emph{\bibinfo{journal}{Nature}} \textbf{\bibinfo{volume}{621}},
  \bibinfo{pages}{746--752} (\bibinfo{year}{2023}).

\bibitem{yakunin_low-threshold_2015}
\bibinfo{author}{Yakunin, S.} \emph{et~al.}
\newblock \bibinfo{title}{Low-threshold amplified spontaneous emission and
  lasing from colloidal nanocrystals of caesium lead halide perovskites}.
\newblock \emph{\bibinfo{journal}{Nat. Commun.}} \textbf{\bibinfo{volume}{6}},
  \bibinfo{pages}{8056} (\bibinfo{year}{2015}).

\bibitem{jia_continuous-wave_2017}
\bibinfo{author}{Jia, Y.}, \bibinfo{author}{Kerner, R.~A.},
  \bibinfo{author}{Grede, A.~J.}, \bibinfo{author}{Rand, B.~P.} \&
  \bibinfo{author}{Giebink, N.~C.}
\newblock \bibinfo{title}{Continuous-wave lasing in an organic–inorganic lead
  halide perovskite semiconductor}.
\newblock \emph{\bibinfo{journal}{Nat. Photonics}}
  \textbf{\bibinfo{volume}{11}}, \bibinfo{pages}{784--788}
  (\bibinfo{year}{2017}).

\bibitem{brenner_continuous_2019}
\bibinfo{author}{Brenner, P.} \emph{et~al.}
\newblock \bibinfo{title}{Continuous wave amplified spontaneous emission in
  phase-stable lead halide perovskites}.
\newblock \emph{\bibinfo{journal}{Nat. Commun.}} \textbf{\bibinfo{volume}{10}},
  \bibinfo{pages}{988} (\bibinfo{year}{2019}).

\bibitem{shi_ten_2025}
\bibinfo{author}{Shi, Y.} \emph{et~al.}
\newblock \bibinfo{title}{Ten years of perovskite lasers}.
\newblock \emph{\bibinfo{journal}{Adv. Mater.}} \textbf{\bibinfo{volume}{37}},
  \bibinfo{pages}{2413559} (\bibinfo{year}{2025}).

\bibitem{lim_optical_2018}
\bibinfo{author}{Lim, J.}, \bibinfo{author}{Park, Y.-S.} \&
  \bibinfo{author}{Klimov, V.~I.}
\newblock \bibinfo{title}{Optical gain in colloidal quantum dots achieved with
  direct-current electrical pumping}.
\newblock \emph{\bibinfo{journal}{Nat. Mater.}} \textbf{\bibinfo{volume}{17}},
  \bibinfo{pages}{42--49} (\bibinfo{year}{2018}).

\bibitem{geiregat_bright_2019}
\bibinfo{author}{Geiregat, P.}, \bibinfo{author}{Van~Thourhout, D.} \&
  \bibinfo{author}{Hens, Z.}
\newblock \bibinfo{title}{A bright future for colloidal quantum dot lasers}.
\newblock \emph{\bibinfo{journal}{NPG Asia Mater.}}
  \textbf{\bibinfo{volume}{11}}, \bibinfo{pages}{41} (\bibinfo{year}{2019}).

\bibitem{kozlov_subsingle-exciton_2019}
\bibinfo{author}{Kozlov, O.~V.} \emph{et~al.}
\newblock \bibinfo{title}{Sub–single-exciton lasing using charged quantum
  dots coupled to a distributed feedback cavity}.
\newblock \emph{\bibinfo{journal}{Science}} \textbf{\bibinfo{volume}{365}},
  \bibinfo{pages}{672--675} (\bibinfo{year}{2019}).

\bibitem{zhang_new_2025}
\bibinfo{author}{Zhang, H.} \emph{et~al.}
\newblock \bibinfo{title}{A new generation of multimilliwatt-class colloidal
  quantum-dot lasers at full colors}.
\newblock \emph{\bibinfo{journal}{Adv. Mater.}} \textbf{\bibinfo{volume}{37}},
  \bibinfo{pages}{2413828} (\bibinfo{year}{2025}).

\bibitem{gunnarsson_toward_2023}
\bibinfo{author}{Gunnarsson, W.~B.} \emph{et~al.}
\newblock \bibinfo{title}{Toward nonepitaxial laser diodes}.
\newblock \emph{\bibinfo{journal}{Chem. Rev.}} \textbf{\bibinfo{volume}{123}},
  \bibinfo{pages}{7548--7584} (\bibinfo{year}{2023}).

\bibitem{Sandanayaka_indication2019}
\bibinfo{author}{Sandanayaka, A. S.~D.} \emph{et~al.}
\newblock \bibinfo{title}{Indication of current-injection lasing from an
  organic semiconductor}.
\newblock \emph{\bibinfo{journal}{Appl. Phys. Express}}
  \textbf{\bibinfo{volume}{12}}, \bibinfo{pages}{061010}
  (\bibinfo{year}{2019}).

\bibitem{Cho2021}
\bibinfo{author}{Cho, C.} \emph{et~al.}
\newblock \bibinfo{title}{Electrical pumping of perovskite diodes: toward
  stimulated emission}.
\newblock \emph{\bibinfo{journal}{Adv. Sci.}} \textbf{\bibinfo{volume}{8}},
  \bibinfo{pages}{2101663} (\bibinfo{year}{2021}).

\bibitem{PerovskiteElectrical_Zou2025}
\bibinfo{author}{Zou, C.} \emph{et~al.}
\newblock \bibinfo{title}{Electrically driven lasing from a dual-cavity
  perovskite device}.
\newblock \emph{\bibinfo{journal}{Nature}} \textbf{\bibinfo{volume}{645}},
  \bibinfo{pages}{369--374} (\bibinfo{year}{2025}).

\bibitem{ahn_electrically_2023}
\bibinfo{author}{Ahn, N.} \emph{et~al.}
\newblock \bibinfo{title}{Electrically driven amplified spontaneous emission
  from colloidal quantum dots}.
\newblock \emph{\bibinfo{journal}{Nature}} \textbf{\bibinfo{volume}{617}},
  \bibinfo{pages}{79--85} (\bibinfo{year}{2023}).

\bibitem{Kuehne2016}
\bibinfo{author}{Kuehne, A.~J.} \& \bibinfo{author}{Gather, M.~C.}
\newblock \bibinfo{title}{Organic lasers: recent developments on materials,
  device geometries, and fabrication techniques}.
\newblock \emph{\bibinfo{journal}{Chem. Rev.}} \textbf{\bibinfo{volume}{116}},
  \bibinfo{pages}{12823--12864} (\bibinfo{year}{2016}).

\bibitem{Jiang2020}
\bibinfo{author}{Jiang, Y.} \emph{et~al.}
\newblock \bibinfo{title}{Organic solid-state lasers: a materials view and
  future development}.
\newblock \emph{\bibinfo{journal}{Chem. Soc. Rev.}}
  \textbf{\bibinfo{volume}{49}}, \bibinfo{pages}{5885--5944}
  (\bibinfo{year}{2020}).

\bibitem{strieth-kalthoff_delocalized_2024}
\bibinfo{author}{Strieth-Kalthoff, F.} \emph{et~al.}
\newblock \bibinfo{title}{Delocalized, asynchronous, closed-loop discovery of
  organic laser emitters}.
\newblock \emph{\bibinfo{journal}{Science}} \textbf{\bibinfo{volume}{384}},
  \bibinfo{pages}{eadk9227} (\bibinfo{year}{2024}).

\bibitem{Park2026}
\bibinfo{author}{Park, H.~S.} \emph{et~al.}
\newblock \bibinfo{title}{Discovery of tunable and soluble organic emitters for
  solid-state lasers with a self-driving laboratory}.
\newblock \emph{\bibinfo{journal}{Nat. Commun.}} \textbf{\bibinfo{volume}{17}},
  \bibinfo{pages}{2920} (\bibinfo{year}{2026}).

\bibitem{kim_extremely_2017}
\bibinfo{author}{Kim, D.-H.} \emph{et~al.}
\newblock \bibinfo{title}{Extremely low amplified spontaneous emission
  threshold and blue electroluminescence from a spin-coated octafluorene neat
  film}.
\newblock \emph{\bibinfo{journal}{Appl. Phys. Lett.}}
  \textbf{\bibinfo{volume}{110}}, \bibinfo{pages}{023303}
  (\bibinfo{year}{2017}).

\bibitem{mamada_low_2018}
\bibinfo{author}{Mamada, M.}, \bibinfo{author}{Fukunaga, T.},
  \bibinfo{author}{Bencheikh, F.}, \bibinfo{author}{Sandanayaka, A. S.~D.} \&
  \bibinfo{author}{Adachi, C.}
\newblock \bibinfo{title}{Low amplified spontaneous emission threshold from
  organic dyes based on bis-stilbene}.
\newblock \emph{\bibinfo{journal}{Adv. Funct. Mater.}}
  \textbf{\bibinfo{volume}{28}}, \bibinfo{pages}{1802130}
  (\bibinfo{year}{2018}).

\bibitem{elkhouly_electrically_2024}
\bibinfo{author}{Elkhouly, K.} \emph{et~al.}
\newblock \bibinfo{title}{Electrically assisted amplified spontaneous emission
  in perovskite light-emitting diodes}.
\newblock \emph{\bibinfo{journal}{Nat. Photonics}}
  \textbf{\bibinfo{volume}{18}}, \bibinfo{pages}{132--138}
  (\bibinfo{year}{2024}).

\bibitem{Xu2025}
\bibinfo{author}{Xu, J.} \emph{et~al.}
\newblock \bibinfo{title}{Low-threshold amplified spontaneous emission from
  quasi-{2D} lead–bromide perovskites for lasing applications}.
\newblock \emph{\bibinfo{journal}{ACS Nano}} \textbf{\bibinfo{volume}{19}},
  \bibinfo{pages}{11323--11332} (\bibinfo{year}{2025}).

\bibitem{Wang2021bis}
\bibinfo{author}{Wang, S.} \emph{et~al.}
\newblock \bibinfo{title}{Low-threshold amplified spontaneous emission in blue
  quantum dots enabled by effectively suppressing {Auger} recombination}.
\newblock \emph{\bibinfo{journal}{Adv. Opt. Mater.}}
  \textbf{\bibinfo{volume}{9}}, \bibinfo{pages}{2100068}
  (\bibinfo{year}{2021}).

\bibitem{Goushi2025}
\bibinfo{author}{Goushi, K.}, \bibinfo{author}{Nagano, M.} \&
  \bibinfo{author}{Adachi, C.}
\newblock \bibinfo{title}{Low-threshold amplified spontaneous emission of
  benzobisoxazole derivatives in a doped film}.
\newblock \emph{\bibinfo{journal}{ACS Mater. Lett.}}
  \textbf{\bibinfo{volume}{7}}, \bibinfo{pages}{2360--2365}
  (\bibinfo{year}{2025}).

\bibitem{Mochizuki_2019}
\bibinfo{author}{Mochizuki, H.}
\newblock \bibinfo{title}{Very low amplified spontaneous emission thresholds of
  bis-styrylbenzene derivatives with trifluoromethyl and trifluoromethoxy
  groups in terminal positions}.
\newblock \emph{\bibinfo{journal}{Appl. Phys. Express}}
  \textbf{\bibinfo{volume}{12}}, \bibinfo{pages}{041007}
  (\bibinfo{year}{2019}).

\bibitem{aimono_100_2005}
\bibinfo{author}{Aimono, T.} \emph{et~al.}
\newblock \bibinfo{title}{100\% fluorescence efficiency of 4,4'-bis[(
  \textit{N} -carbazole)styryl]biphenyl in a solid film and the very low
  amplified spontaneous emission threshold}.
\newblock \emph{\bibinfo{journal}{Appl. Phys. Lett.}}
  \textbf{\bibinfo{volume}{86}}, \bibinfo{pages}{071110}
  (\bibinfo{year}{2005}).

\bibitem{Yuan_ultralow_2017}
\bibinfo{author}{Yuan, F.} \emph{et~al.}
\newblock \bibinfo{title}{High stability and ultralow threshold amplified
  spontaneous emission from formamidinium lead halide perovskite films}.
\newblock \emph{\bibinfo{journal}{J. Phys. Chem. C}}
  \textbf{\bibinfo{volume}{121}}, \bibinfo{pages}{15318--15325}
  (\bibinfo{year}{2017}).

\bibitem{cerdan_simultaneous_2020}
\bibinfo{author}{Cerdán, L.}
\newblock \bibinfo{title}{Simultaneous retrieval of optical gains, losses, and
  threshold in active waveguides}.
\newblock \emph{\bibinfo{journal}{Opt. Laser Technol.}}
  \textbf{\bibinfo{volume}{121}}, \bibinfo{pages}{105814}
  (\bibinfo{year}{2020}).

\bibitem{shaklee_direct_1971}
\bibinfo{author}{Shaklee, K.~L.} \& \bibinfo{author}{Leheny, R.~F.}
\newblock \bibinfo{title}{Direct determination of optical gain in semiconductor
  crystals}.
\newblock \emph{\bibinfo{journal}{Appl. Phys. Lett.}}
  \textbf{\bibinfo{volume}{18}}, \bibinfo{pages}{475--477}
  (\bibinfo{year}{1971}).

\bibitem{DalNegro2004}
\bibinfo{author}{{Dal Negro}, L.}, \bibinfo{author}{Bettotti, P.},
  \bibinfo{author}{Cazzanelli, M.}, \bibinfo{author}{Pacifici, D.} \&
  \bibinfo{author}{Pavesi, L.}
\newblock \bibinfo{title}{Applicability conditions and experimental analysis of
  the variable stripe length method for gain measurements}.
\newblock \emph{\bibinfo{journal}{Opt. Commun.}}
  \textbf{\bibinfo{volume}{229}}, \bibinfo{pages}{337--348}
  (\bibinfo{year}{2004}).

\bibitem{Lange2007}
\bibinfo{author}{Lange, C.} \emph{et~al.}
\newblock \bibinfo{title}{The variable stripe-length method revisited: improved
  analysis}.
\newblock \emph{\bibinfo{journal}{Appl. Phys. Lett.}}
  \textbf{\bibinfo{volume}{91}}, \bibinfo{pages}{191107}
  (\bibinfo{year}{2007}).

\bibitem{cerdan_variable_2017}
\bibinfo{author}{Cerdán, L.}
\newblock \bibinfo{title}{Variable stripe length method: influence of stripe
  length choice on measured optical gain}.
\newblock \emph{\bibinfo{journal}{Opt. Lett.}} \textbf{\bibinfo{volume}{42}},
  \bibinfo{pages}{5258} (\bibinfo{year}{2017}).

\bibitem{Wilke2019}
\bibinfo{author}{Wilke, H.}, \bibinfo{author}{Hoinka, N.~M.},
  \bibinfo{author}{Kusserow, T.}, \bibinfo{author}{Fuhrmann-Lieker, T.} \&
  \bibinfo{author}{Hillmer, H.}
\newblock \bibinfo{title}{Determination of the saturation length and study of
  its effects in optical gain measurements of organic semiconductors using the
  variable stripe length method}.
\newblock \emph{\bibinfo{journal}{Appl. Phys. Lett.}}
  \textbf{\bibinfo{volume}{115}}, \bibinfo{pages}{173301}
  (\bibinfo{year}{2019}).

\bibitem{Alvarado-leanos2021}
\bibinfo{author}{Alvarado-Lea{\~{n}}os, A.~L.}, \bibinfo{author}{Cortecchia,
  D.}, \bibinfo{author}{Folpini, G.}, \bibinfo{author}{Srimath~Kandada, A.~R.}
  \& \bibinfo{author}{Petrozza, A.}
\newblock \bibinfo{title}{Optical gain of lead halide perovskites measured via
  the variable stripe length method: what we can learn and how to avoid
  pitfalls}.
\newblock \emph{\bibinfo{journal}{Adv. Opt. Mater.}}
  \textbf{\bibinfo{volume}{9}}, \bibinfo{pages}{2001773}
  (\bibinfo{year}{2021}).

\bibitem{Theleap2020}
\bibinfo{author}{Adachi, C.} \& \bibinfo{author}{Sandanayaka, A.~S.}
\newblock \bibinfo{title}{The leap from organic light-emitting diodes to
  organic semiconductor laser diodes}.
\newblock \emph{\bibinfo{journal}{CCS Chem.}} \textbf{\bibinfo{volume}{2}},
  \bibinfo{pages}{1203--1216} (\bibinfo{year}{2020}).

\bibitem{Siegman1986}
\bibinfo{author}{Siegman, A.~E.}
\newblock \emph{\bibinfo{title}{Lasers}} (\bibinfo{publisher}{University
  Science Books}, \bibinfo{address}{Mill Valley, CA}, \bibinfo{year}{1986}).

\bibitem{Qaid2021}
\bibinfo{author}{Qaid, S. M.~H.}, \bibinfo{author}{Ghaithan, H.~M.},
  \bibinfo{author}{Al-asbahi, B.~A.} \& \bibinfo{author}{Aldwayyan, A.~S.}
\newblock \bibinfo{title}{Achieving optical gain of the {CsPbBr$_3$} perovskite
  quantum dots and influence of the variable stripe length method}.
\newblock \emph{\bibinfo{journal}{ACS Omega}} \textbf{\bibinfo{volume}{6}},
  \bibinfo{pages}{5297--5309} (\bibinfo{year}{2021}).

\bibitem{Aixia2023}
\bibinfo{author}{Xu, C.}, \bibinfo{author}{He, Y.}, \bibinfo{author}{Xiao, Z.}
  \& \bibinfo{author}{Xu, L.}
\newblock \bibinfo{title}{High-performance amplified spontaneous emission in
  inorganic {CsPbBr$_3$} perovskite thin films grown on engineered quartz
  substrates}.
\newblock \emph{\bibinfo{journal}{Opt. Express}} \textbf{\bibinfo{volume}{31}},
  \bibinfo{pages}{39638--39646} (\bibinfo{year}{2023}).

\bibitem{Welscher2025}
\bibinfo{author}{Welscher, P.~J.}, \bibinfo{author}{Ziener, U.} \&
  \bibinfo{author}{Kuehne, A. J.~C.}
\newblock \bibinfo{title}{Fluorene oligomers featuring a central
  2,1,3-benzothiadiazole unit with high photoluminescence quantum yield and
  amplified spontaneous emission}.
\newblock \emph{\bibinfo{journal}{Macromolecules}}
  \textbf{\bibinfo{volume}{58}}, \bibinfo{pages}{2730--2735}
  (\bibinfo{year}{2025}).

\bibitem{milanese_determination_2020}
\bibinfo{author}{Milanese, S.}, \bibinfo{author}{De~Giorgi, M.~L.} \&
  \bibinfo{author}{Anni, M.}
\newblock \bibinfo{title}{Determination of the best empiric method to quantify
  the amplified spontaneous emission threshold in polymeric active waveguides}.
\newblock \emph{\bibinfo{journal}{Molecules}} \textbf{\bibinfo{volume}{25}},
  \bibinfo{pages}{2992} (\bibinfo{year}{2020}).

\bibitem{milanese_quantitative_2022}
\bibinfo{author}{Milanese, S.} \emph{et~al.}
\newblock \bibinfo{title}{Quantitative comparison between different methods for
  the determination of the amplified spontaneous emission threshold in
  dye-polymer blends and perovskite thin films}.
\newblock \emph{\bibinfo{journal}{Mater. Today Proc.}}
  \textbf{\bibinfo{volume}{67}}, \bibinfo{pages}{959--963}
  (\bibinfo{year}{2022}).

\bibitem{milanese_amplified_2022}
\bibinfo{author}{Milanese, S.} \emph{et~al.}
\newblock \bibinfo{title}{Amplified spontaneous emission threshold dependence
  on determination method in dye-doped polymer and lead halide perovskite
  waveguides}.
\newblock \emph{\bibinfo{journal}{Molecules}} \textbf{\bibinfo{volume}{27}},
  \bibinfo{pages}{4261} (\bibinfo{year}{2022}).

\bibitem{Amarasinghe2009}
\bibinfo{author}{Amarasinghe, D.}, \bibinfo{author}{Ruseckas, A.},
  \bibinfo{author}{Vasdekis, A.}, \bibinfo{author}{Turnbull, G.} \&
  \bibinfo{author}{Samuel, I.}
\newblock \bibinfo{title}{High-gain broadband solid-state optical amplifier
  using a semiconducting copolymer}.
\newblock \emph{\bibinfo{journal}{Adv. Mater.}} \textbf{\bibinfo{volume}{21}},
  \bibinfo{pages}{107--110} (\bibinfo{year}{2009}).

\bibitem{ganiel_amplified_1975}
\bibinfo{author}{Ganiel, U.}, \bibinfo{author}{Hardy, A.},
  \bibinfo{author}{Neumann, G.} \& \bibinfo{author}{Treves, D.}
\newblock \bibinfo{title}{Amplified spontaneous emission and signal
  amplification in dye-laser systems}.
\newblock \emph{\bibinfo{journal}{IEEE J. Quantum Electron.}}
  \textbf{\bibinfo{volume}{11}}, \bibinfo{pages}{881--892}
  (\bibinfo{year}{1975}).

\bibitem{efthimiopoulos_amplification_1981}
\bibinfo{author}{Efthimiopoulos, T.} \& \bibinfo{author}{Garside, B.~K.}
\newblock \bibinfo{title}{Amplification of spontaneous emission and gain
  measurement in dye amplifiers}.
\newblock \emph{\bibinfo{journal}{Can. J. Phys.}}
  \textbf{\bibinfo{volume}{59}}, \bibinfo{pages}{820--834}
  (\bibinfo{year}{1981}).

\bibitem{slaymaker_comparison_nodate}
\bibinfo{author}{Slaymaker, P.~A.}
\newblock \emph{\bibinfo{title}{Angular distribution of amplified spontaneous
  emission -- a comparison of theory and laser-pumped dye amplifier
  experiment}}.
\newblock Ph.D. thesis, \bibinfo{school}{University of Rochester}
  (\bibinfo{year}{1978}).

\bibitem{ghani_moghadam_general_2016}
\bibinfo{author}{Ghani~Moghadam, G.} \& \bibinfo{author}{Farahbod, A.~H.}
\newblock \bibinfo{title}{General formula for calculation of amplified
  spontaneous emission intensity}.
\newblock \emph{\bibinfo{journal}{Opt. Quantum Electron.}}
  \textbf{\bibinfo{volume}{48}}, \bibinfo{pages}{227} (\bibinfo{year}{2016}).

\bibitem{Calzado2012}
\bibinfo{author}{Calzado, E.~M.}, \bibinfo{author}{Ram{\'{i}}rez, M.~G.},
  \bibinfo{author}{Boj, P.~G.} \& \bibinfo{author}{Garc{\'{i}}a, M. A.~D.}
\newblock \bibinfo{title}{Thickness dependence of amplified spontaneous
  emission in low-absorbing organic waveguides}.
\newblock \emph{\bibinfo{journal}{Appl. Opt.}} \textbf{\bibinfo{volume}{51}},
  \bibinfo{pages}{3287--3293} (\bibinfo{year}{2012}).

\bibitem{Anni2013}
\bibinfo{author}{Anni, M.}, \bibinfo{author}{Perulli, A.} \&
  \bibinfo{author}{Monti, G.}
\newblock \bibinfo{title}{Thickness dependence of the amplified spontaneous
  emission threshold and operational stability in poly(9,9-dioctylfluorene)
  active waveguides}.
\newblock \emph{\bibinfo{journal}{J. Appl. Phys.}}
  \textbf{\bibinfo{volume}{111}}, \bibinfo{pages}{093109}
  (\bibinfo{year}{2012}).

\bibitem{allen_amplified_1971}
\bibinfo{author}{Allen, L.} \& \bibinfo{author}{Peters, G.~I.}
\newblock \bibinfo{title}{Amplified spontaneous emission {III}. {I}ntensity and
  saturation}.
\newblock \emph{\bibinfo{journal}{J. Phys. A: Gen. Phys.}}
  \textbf{\bibinfo{volume}{4}}, \bibinfo{pages}{564--573}
  (\bibinfo{year}{1971}).

\bibitem{allen_spectral_1972}
\bibinfo{author}{Allen, L.} \& \bibinfo{author}{Peters, G.~I.}
\newblock \bibinfo{title}{Spectral distribution of amplified spontaneous
  emission}.
\newblock \emph{\bibinfo{journal}{J. Phys. A: Gen. Phys.}}
  \textbf{\bibinfo{volume}{5}}, \bibinfo{pages}{695} (\bibinfo{year}{1972}).

\bibitem{allen_amplified_1973}
\bibinfo{author}{Allen, L.} \& \bibinfo{author}{Peters, G.~I.}
\newblock \bibinfo{title}{Amplified spontaneous emission and external signal
  amplification in an inverted medium}.
\newblock \emph{\bibinfo{journal}{Phys. Rev. A}} \textbf{\bibinfo{volume}{8}},
  \bibinfo{pages}{2031--2047} (\bibinfo{year}{1973}).

\bibitem{penzkofer_theoretical_1978}
\bibinfo{author}{Penzkofer, A.} \& \bibinfo{author}{Falkenstein, W.}
\newblock \bibinfo{title}{Theoretical investigation of amplified spontaneous
  emission with picosecond light pulses in dye solutions}.
\newblock \emph{\bibinfo{journal}{Opt. Quantum Electron.}}
  \textbf{\bibinfo{volume}{10}}, \bibinfo{pages}{399--423}
  (\bibinfo{year}{1978}).

\bibitem{nair_amplified_1985}
\bibinfo{author}{Nair, L.} \& \bibinfo{author}{Dasgupta, K.}
\newblock \bibinfo{title}{Amplified spontaneous emission in narrow-band pulsed
  dye laser oscillators - theory and experiment}.
\newblock \emph{\bibinfo{journal}{IEEE J. Quantum Electron.}}
  \textbf{\bibinfo{volume}{21}}, \bibinfo{pages}{1782--1794}
  (\bibinfo{year}{1985}).

\bibitem{gorjan_model_2012}
\bibinfo{author}{Gorjan, M.}, \bibinfo{author}{North, T.} \&
  \bibinfo{author}{Rochette, M.}
\newblock \bibinfo{title}{Model of the amplified spontaneous emission
  generation in thulium-doped silica fibers}.
\newblock \emph{\bibinfo{journal}{J. Opt. Soc. Am. B}}
  \textbf{\bibinfo{volume}{29}}, \bibinfo{pages}{2886} (\bibinfo{year}{2012}).

\bibitem{baveja_self-phase_2010}
\bibinfo{author}{Baveja, P.~P.}, \bibinfo{author}{Maywar, D.~N.},
  \bibinfo{author}{Kaplan, A.~M.} \& \bibinfo{author}{Agrawal, G.~P.}
\newblock \bibinfo{title}{Self-phase modulation in semiconductor optical
  amplifiers: impact of amplified spontaneous emission}.
\newblock \emph{\bibinfo{journal}{IEEE J. Quantum Electron.}}
  \textbf{\bibinfo{volume}{46}}, \bibinfo{pages}{1396--1403}
  (\bibinfo{year}{2010}).

\bibitem{Costela2010}
\bibinfo{author}{Cerdán, L.}, \bibinfo{author}{Costela, A.} \&
  \bibinfo{author}{García-Moreno, I.}
\newblock \bibinfo{title}{On the characteristic lengths in the variable stripe
  length method for optical gain measurements}.
\newblock \emph{\bibinfo{journal}{J. Opt. Soc. Am. B}}
  \textbf{\bibinfo{volume}{27}}, \bibinfo{pages}{1874--1877}
  (\bibinfo{year}{2010}).

\bibitem{Vogelbacher2019}
\bibinfo{author}{Vogelbacher, F.} \emph{et~al.}
\newblock \bibinfo{title}{Material gain concentration quenching in organic
  dye-doped polymer thin films}.
\newblock \emph{\bibinfo{journal}{Opt. Mater. Express}}
  \textbf{\bibinfo{volume}{9}}, \bibinfo{pages}{1208--1222}
  (\bibinfo{year}{2019}).

\bibitem{durhuus_detailed_1992}
\bibinfo{author}{Durhuus, T.}, \bibinfo{author}{Mikkelsen, B.} \&
  \bibinfo{author}{Stubkjaer, K.}
\newblock \bibinfo{title}{Detailed dynamic model for semiconductor optical
  amplifiers and their crosstalk and intermodulation distortion}.
\newblock \emph{\bibinfo{journal}{J. Lightwave Technol.}}
  \textbf{\bibinfo{volume}{10}}, \bibinfo{pages}{1056--1065}
  (\bibinfo{year}{1992}).

\bibitem{toptchiyski_time-domain_1999}
\bibinfo{author}{Toptchiyski, G.} \emph{et~al.}
\newblock \bibinfo{title}{Time-domain modeling of semiconductor optical
  amplifiers for {OTDM} applications}.
\newblock \emph{\bibinfo{journal}{J. Lightwave Technol.}}
  \textbf{\bibinfo{volume}{17}}, \bibinfo{pages}{2577--2583}
  (\bibinfo{year}{1999}).

\bibitem{Brutting2013}
\bibinfo{author}{Brütting, W.}, \bibinfo{author}{Frischeisen, J.},
  \bibinfo{author}{Schmidt, T.~D.}, \bibinfo{author}{Scholz, B.~J.} \&
  \bibinfo{author}{Mayr, C.}
\newblock \bibinfo{title}{Device efficiency of organic light-emitting diodes:
  Progress by improved light outcoupling}.
\newblock \emph{\bibinfo{journal}{Phys. Status Solidi A}}
  \textbf{\bibinfo{volume}{210}}, \bibinfo{pages}{44--65}
  (\bibinfo{year}{2013}).

\bibitem{peters_amplified_1971}
\bibinfo{author}{Peters, G.~I.} \& \bibinfo{author}{Allen, L.}
\newblock \bibinfo{title}{Amplified spontaneous emission {I}. {T}he threshold
  condition}.
\newblock \emph{\bibinfo{journal}{J. Phys. A: Gen. Phys.}}
  \textbf{\bibinfo{volume}{4}}, \bibinfo{pages}{238} (\bibinfo{year}{1971}).

\bibitem{Yokoyama1989}
\bibinfo{author}{Yokoyama, H.} \& \bibinfo{author}{Brorson, S.~D.}
\newblock \bibinfo{title}{Rate equation analysis of microcavity lasers}.
\newblock \emph{\bibinfo{journal}{J. Appl. Phys.}}
  \textbf{\bibinfo{volume}{66}}, \bibinfo{pages}{4801--4805}
  (\bibinfo{year}{1989}).

\bibitem{Valenta2002}
\bibinfo{author}{Valenta, J.}, \bibinfo{author}{Pelant, I.} \&
  \bibinfo{author}{Linnros, J.}
\newblock \bibinfo{title}{Waveguiding effects in the measurement of optical
  gain in a layer of {Si} nanocrystals}.
\newblock \emph{\bibinfo{journal}{Appl. Phys. Lett.}}
  \textbf{\bibinfo{volume}{81}}, \bibinfo{pages}{1396--1398}
  (\bibinfo{year}{2002}).

\bibitem{LATTANTE2017765}
\bibinfo{author}{Lattante, S.}, \bibinfo{author}{{De Giorgi}, M.~L.},
  \bibinfo{author}{Pasini, M.} \& \bibinfo{author}{Anni, M.}
\newblock \bibinfo{title}{Low threshold amplified spontaneous emission
  properties in deep blue of
  poly[(9,9-dioctylfluorene-2,7-dyil)-alt-p-phenylene] thin films}.
\newblock \emph{\bibinfo{journal}{Opt. Mater.}} \textbf{\bibinfo{volume}{72}},
  \bibinfo{pages}{765--768} (\bibinfo{year}{2017}).

\bibitem{tian_electrically_2025}
\bibinfo{author}{Tian, F.}, \bibinfo{author}{Zhou, T.}, \bibinfo{author}{Zhang,
  X.}, \bibinfo{author}{Chen, R.} \& \bibinfo{author}{Chen, S.}
\newblock \bibinfo{title}{Electrically pumped surface-emitting amplified
  spontaneous emission from colloidal quantum dots}.
\newblock \emph{\bibinfo{journal}{Light Sci. Appl.}}
  \textbf{\bibinfo{volume}{14}}, \bibinfo{pages}{279} (\bibinfo{year}{2025}).

\bibitem{ryglowski_differentiation_2022}
\bibinfo{author}{Ryglowski, L.}, \bibinfo{author}{Cyprych, K.} \&
  \bibinfo{author}{Mysliwiec, J.}
\newblock \bibinfo{title}{The differentiation procedure between amplified
  spontaneous emission and lasing phenomena}.
\newblock \emph{\bibinfo{journal}{Opt. Commun.}}
  \textbf{\bibinfo{volume}{510}}, \bibinfo{pages}{127939}
  (\bibinfo{year}{2022}).

\bibitem{Hoinka2020}
\bibinfo{author}{Hoinka, N.~M.}, \bibinfo{author}{Ostwald, C.} \&
  \bibinfo{author}{Fuhrmann-Lieker, T.}
\newblock \bibinfo{title}{Two-dimensional wrinkle resonators for random lasing
  in organic glasses}.
\newblock \emph{\bibinfo{journal}{Sci. Rep.}} \textbf{\bibinfo{volume}{10}},
  \bibinfo{pages}{2434} (\bibinfo{year}{2020}).

\bibitem{Wang2021}
\bibinfo{author}{Wang, B.}, \bibinfo{author}{Ye, H.}, \bibinfo{author}{Riede,
  M.} \& \bibinfo{author}{Bradley, D.~D.}
\newblock \bibinfo{title}{Chain conformation control of
  fluorene-benzothiadiazole copolymer light-emitting diode efficiency and
  lifetime}.
\newblock \emph{\bibinfo{journal}{ACS Appl. Mater. Interfaces}}
  \textbf{\bibinfo{volume}{13}}, \bibinfo{pages}{2919--2931}
  (\bibinfo{year}{2021}).

\bibitem{Rahane2024}
\bibinfo{author}{Rahane, V.~P.} \emph{et~al.}
\newblock \bibinfo{title}{Low amplified spontaneous emission threshold from
  solution processable excited-state intramolecular proton transfer
  chromophores}.
\newblock \emph{\bibinfo{journal}{Adv. Opt. Mater.}}
  \textbf{\bibinfo{volume}{12}}, \bibinfo{pages}{2400840}
  (\bibinfo{year}{2024}).

\bibitem{DeGiorgi2019}
\bibinfo{author}{{De Giorgi}, M.~L.}, \bibinfo{author}{Krieg, F.},
  \bibinfo{author}{Kovalenko, M.~V.} \& \bibinfo{author}{Anni, M.}
\newblock \bibinfo{title}{Amplified spontaneous emission threshold reduction
  and operational stability improvement in {CsPbBr$_3$} nanocrystals films by
  hydrophobic functionalization of the substrate}.
\newblock \emph{\bibinfo{journal}{Sci. Rep.}} \textbf{\bibinfo{volume}{9}},
  \bibinfo{pages}{17964} (\bibinfo{year}{2019}).

\bibitem{strickler_relationship_1962}
\bibinfo{author}{Strickler, S.~J.} \& \bibinfo{author}{Berg, R.~A.}
\newblock \bibinfo{title}{Relationship between absorption intensity and
  fluorescence lifetime of molecules}.
\newblock \emph{\bibinfo{journal}{J. Chem. Phys.}}
  \textbf{\bibinfo{volume}{37}}, \bibinfo{pages}{814--822}
  (\bibinfo{year}{1962}).

\bibitem{waveguide}
\bibinfo{author}{Hammer, M.}
\newblock \bibinfo{title}{{1-D} mode solver for dielectric multilayer slab
  waveguides}.
\newblock \bibinfo{howpublished}{\url{https://www.siio.eu/oms.html}}.

\bibitem{Rabbani-Haghighi2009}
\bibinfo{author}{Rabbani-Haghighi, H.} \emph{et~al.}
\newblock \bibinfo{title}{Laser operation in nondoped thin films made of a
  small-molecule organic red-emitter}.
\newblock \emph{\bibinfo{journal}{Appl. Phys. Lett.}}
  \textbf{\bibinfo{volume}{95}}, \bibinfo{pages}{033305}
  (\bibinfo{year}{2009}).

\end{thebibliography}
\end{document}


\renewcommand{\figurename}{Supplementary Fig.}
\renewcommand{\tablename}{Supplementary Table}

\maketitle
\thispagestyle{plain}

\tableofcontents
\clearpage

\section{The ``basic'' ASE model}

\begin{figure}[ht]
\centering
  \includegraphics[width=0.6\textwidth]{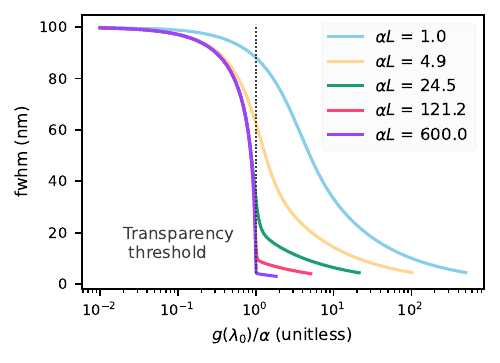}
\caption{Influence of $\alpha L$ on the spectral width (FWHM) in the crude model.}
\label{fig:simple_alpha_L}
\end{figure}

The ``basic'' ASE model (Eq. (2) in the main text) is the most simple and popular 1D model, taking into account neither gain saturation, nor bidirectional light flow in the stripe, nor the position-dependence of the fluorescence source term $F(\lambda)$. Supplementary Fig.~\ref{fig:simple_alpha_L} shows the spectral Full Width at Half Maximum (FWHM) of a model Gaussian fluorescence spectrum $F(\lambda) = \exp\!\left[-4\ln(2)\,\frac{(\lambda-\lambda_0)^2}{\Gamma^2}\right]$ with $\Gamma = \SI{100}{nm}$, $\lambda_0 = \SI{600}{nm}$ and $g(\lambda) \propto F(\lambda)$. Considering a spectrally-flat loss coefficient $\alpha$, the spectral ASE intensity depending on the ratio of gain and loss coefficient $x = g(\lambda_0)/\alpha$ can be written as:
\begin{equation}
I_\mathrm{ASE}(\lambda,\alpha L) \propto F(\lambda)\, \frac{e^{[xF(\lambda)-1] \alpha L}-1}{xF(\lambda)-1}
\label{eq:ase}
\end{equation}

In this model no clear break point appears for low values of $\alpha L$ (typically around 10). A clear kink emerges with increasing value of $\alpha L$. It corresponds to the bottom shoulder of the FWHM curve and not the ``onset of narrowing'', which is much less abrupt and actually starts before reaching the transparency threshold.

\clearpage

\section{ASE simulation - framework}
\label{sec:ASE_simulation_details}

ASE propagation and the underlying gain dynamics are described by Eq. (7) and (10) in the main text and solved according to the procedure outlined in the Methods. In this Supplementary Note we discuss and justify all underlying assumptions and terms of the equations. 

\subsection{Equations}

The propagation equation for the spectral irradiance $I^{\pm}(z, t, \lambda)$ (with units \SI{}{W.m^{-2}.nm^{-1}}) and the rate equation describing the dynamics of the excited state population density $S_1(z,t)$ are
\begin{multline}
    \frac{1}{v_{\mathrm{g}}} \frac{\partial I^{\pm}(z, t, \lambda)}{\partial t} \pm \frac{\partial I^{\pm}(z, t, \lambda)}{\partial z} = \bigg\{ \underbrace{\Gamma \sigma_{\mathrm{em}}(\lambda)S_1(z, t)}_{\text{gain coefficient}}  -  \\ \underbrace{\alpha_{\mathrm{w}}(\lambda)}_{\text{waveguide loss coefficient}} - \underbrace{\Gamma \sigma_{\mathrm{abs}}(\lambda) S_0(z,t)}_{\text{reabsorption $S_0 \rightarrow S_1$}} \\ + \underbrace{\Gamma \sigma_{\mathrm{ESA}}(\lambda) S_1(z,t)}_{\text{ESA $S_1 \rightarrow S_n$}} \bigg\} I^{\pm}(z, t, \lambda)  + \underbrace{p(z, \lambda) S_1(z, t)}_{\text{Spont. Emission}},
    \label{eq:ASE_gain_sat}
\end{multline}
and
\begin{multline}
    \frac{\partial S_1(z,t)}{\partial t} = \underbrace{\sigma_{\mathrm{abs}} (\lambda_{\mathrm{p}}) \lambda_{\mathrm{p}} \frac{I_{\mathrm{p}}(t)}{hc} S_0(z,t)}_{\text{absorption $S_0 \rightarrow S_1$}} - 
    \underbrace{ [ k_{\mathrm{F}} + k_{\mathrm{ISC}} ] S_1(z,t)}_{\substack{\text{spontaneous emission} \\ \text{and} \\ \text{Intersystem Crossing}}} \\ + \bigg[ \underbrace{\int \sigma_{\mathrm{em}}(\lambda) \frac{\lambda \big[I^{+}(z, t, \lambda) + I^{-}(z, t, \lambda)\big]}{hc} d\lambda}_{\text{stimulated emission}} \bigg] S_1(z,t) \\ + \bigg[
    \underbrace{\int \sigma_{\mathrm{abs}}(\lambda) \frac{\lambda \big[I^{+}(z, t, \lambda) + I^{-}(z, t, \lambda)\big]}{hc} d\lambda}_{\text{reabsorption $S_0 \rightarrow S_1$}} \bigg] S_0(z,t),
    \label{eq:rate}
\end{multline}
where Table \ref{tab:symbols} names all the terms. The single-emitter photoluminescence power per unit wavelength $p(z, \lambda)$, emitted at position $z$ within a solid angle $\Omega(z)$ writes:
\begin{equation}
    p(z, \lambda) = \frac{\Omega(z)}{4 \pi} hc \frac{  E(\lambda)}{\overline{\lambda}_{\mathrm{F}}} \frac{\Phi_{\mathrm{PL}}}{\tau},
\end{equation}
with the solid angle (of which the calculation is detailed in section \ref{sec:solid}):
\begin{align}
    \Omega(z) = 4 \sqrt{1 - \frac{n_{\mathrm{s}}^2}{n_{\mathrm{f}}^2}} \arctan \bigg( \frac{w}{2(L-z)} \bigg).
\end{align}

\begin{figure}[ht]
\centering
  \includegraphics[width=0.8\textwidth]{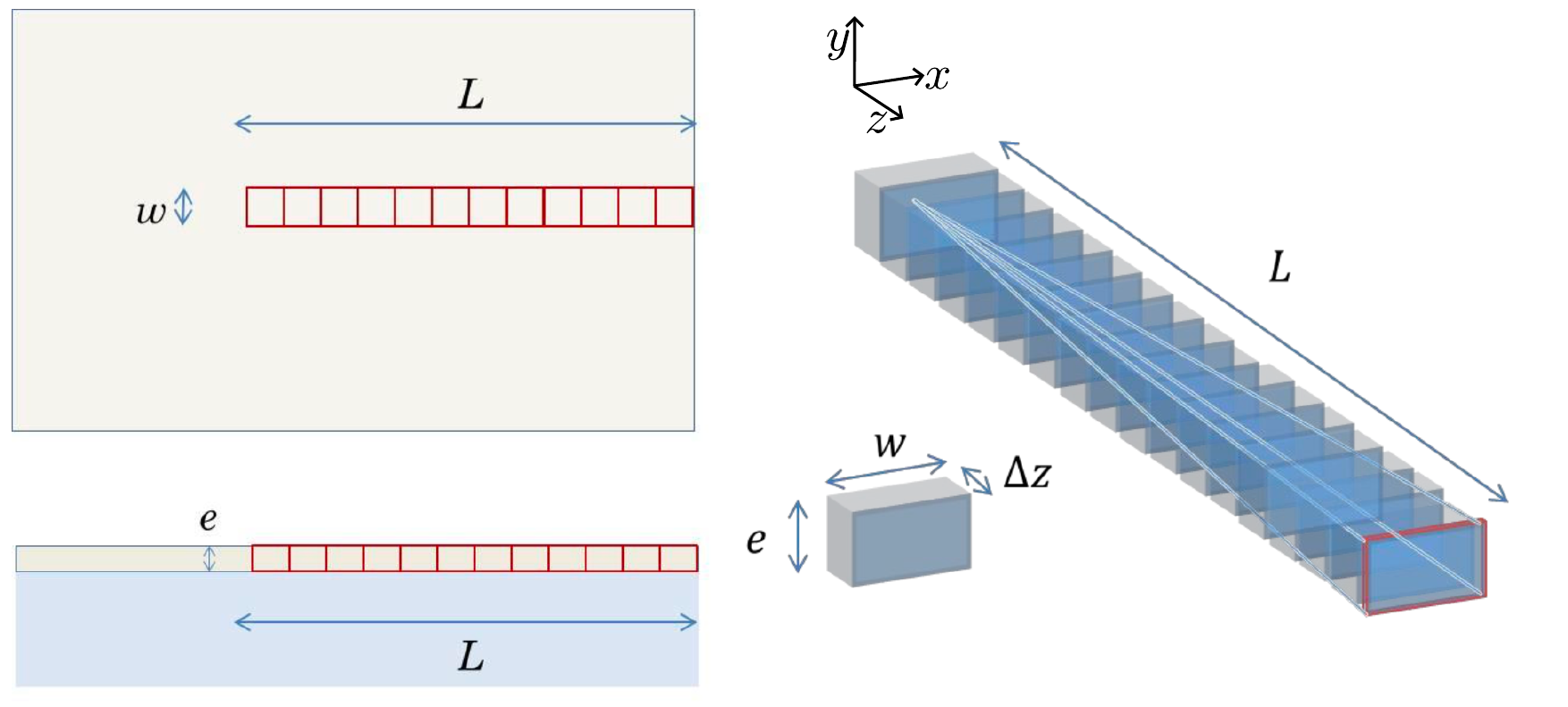}
\caption{Sketch of the discretization of the active thin film along the $z$-direction.}
\label{fig:Stripe_sketch}
\end{figure}

Supplementary Fig. \ref{fig:Stripe_sketch} shows a sketch of our system. We consider a thin film with thickness $e$, and a stripe with length $L$ and width $w$. We choose a cartesian coordinate system with its $z$-axis along the length of the stripe, and the $x$-axis along the width, which leaves the $y$-axis perpendicular to the thin film plane.

\begin{table}[!ht]
\centering
\caption{Symbols used in the model}
\label{tab:symbols}
\begin{tabularx}{\linewidth}{|
    >{\hsize=0.5\hsize\linewidth=\hsize}X |
    >{\hsize=2\hsize\linewidth=\hsize}X |
    >{\hsize=0.5\hsize\linewidth=\hsize}X |
}
\hline
 \textbf{Symbol} & \textbf{Meaning} & \textbf{Unit} \\ [0.5ex]
 \hline\hline
  $z$ & Position along stripe & m \\
  \hline
  $t$ & Time & s \\
  \hline
  $\lambda$ & Wavelength & nm \\
   \hline
   $S_1(z,t)$  & Excited singlet state population density & \SI{}{m^{-3}} \\
   \hline
  $S_0(z,t)$ & Ground state population density (further assumed to be constant) & \SI{}{m^{-3}} \\
  \hline
 $I^{\pm}(z, t, \lambda)$ & Spectral irradiance of guided mode in direction $(+)$ and $(-)$ of the stripe & \SI{}{W.m^{-2}.nm^{-1}} \\
 \hline
 $L$ & Stripe length & m \\
  \hline
  $w$ & Stripe width & m\\
  \hline
  $e$ & Film thickness & m \\
  \hline
 $v_{\mathrm{g}}$ & Group velocity of guided mode & \SI{}{m/s} \\
 \hline
 $\Gamma$ & Confinement factor of guided mode & Unitless \\
  \hline
  $\alpha_\mathrm{w}(\lambda)$ & Modal waveguide loss coefficient due to passive scattering and diffusion losses (not depending on the pump level) & \SI{}{m^{-1}} \\
  \hline
  $\sigma_{\mathrm{em}}(\lambda)$ & Stimulated emission cross section & \SI{}{m^{2}}\\
  \hline
  $\sigma_{\mathrm{abs}}(\lambda)$ & Absorption cross section & \SI{}{m^{2}} \\
  \hline
  $\sigma_{\mathrm{ESA}}(\lambda)$ & Excited (singlet) state absorption cross section & \SI{}{m^{2}} \\
  \hline
  $p(z, \lambda)$ & Spontaneous emission power per unit wavelength emitted within solid angle $\Omega(z)$ by a single emitter & \SI{}{W.nm^{-1}}\\
  \hline
  $\Omega(z)$ & Solid angle at position $z$ given by stripe opening and total internal reflection & sr \\
  \hline
  $E(\lambda)$ & PL spectrum normalized w.r.t. its integral & Unitless \\
  \hline
  $\overline{\lambda}_{\mathrm{F}}$ & Mean wavelength of the PL spectrum & \SI{}{nm} \\
  \hline
  $\Phi_{\mathrm{PL}}$ & Photoluminescence Quantum Yield (PLQY) & Unitless \\
  \hline
  $\tau$ & Lifetime of $S_1$ & \SI{}{s} \\
  \hline
  $k_\mathrm{F}$ & Fluorescence rate $1/\tau$ & \SI{}{s^{-1}} \\
  \hline
  $k_\mathrm{ISC}$ & Intersystem Crossing rate & \SI{}{s^{-1}} \\
  \hline
  $n_{\mathrm{s}}$ & Refractive index of substrate & Unitless \\
  \hline
  $n_{\mathrm{f}}$ &  Refractive index of film & Unitless \\
  \hline
  $h$ & Planck's constant & \SI{}{kg. m^2 / s} \\
  \hline
  $c$ & Speed of light in vacuum & m/s \\
  \hline
  $\lambda_{\mathrm{p}}$ & Wavelength of pump laser & nm \\
  \hline
  $I_{\mathrm{p}}(t)$ & Intensity of (spatially homogeneous) pump laser profile & \SI{}{W/m^2} \\
    \hline
$N_\mathrm{tot}$ & Total density of active emitters & m$^{-3}$ \\
\hline 
\end{tabularx}
\end{table}
\clearpage

\subsection{Photophysical processes contributing to lasing}
For organic semiconductors, processes influencing lasing may be divided in singlet intramolecular terms (absorption of the pump ($S_0 \rightarrow S_1$), radiative and nonradiative decay of $S_1$ towards $S_0$, reabsorption ($S_0 \rightarrow S_1$) at the laser wavelength) which form the basis of a standard $4-level$ laser system, to which can be added triplet-related  intramolecular processes (Intersystem Crossing (ISC), triplet decay, triplet absorption), but also excited (singlet) state absorption (ESA) from $S_1$ to a higher singlet state $S_n$,  as well as bimolecular processes such as exciton-exciton (either singlet or triplet) or exciton-polaron annihilation \cite{forget_organic_2013}. 

To adapt this model to perovskite or quantum dot thin films, the underlying photophysics such as e.g. the required biexciton population for optical gain in quantum dots and Auger recombination in both material classes would have to be taken into account analogously.

\subsection{Assumptions and approximations}
\label{sec:assumptions}

In the following, we present a complete list of the assumptions and approximations underlying our simulation. Our modelling strategy follows the principle of parsimony: the model is deliberately kept at the lowest level of complexity and computational cost that is sufficient to reproduce the experimental observations. Additional physical mechanisms are introduced only when required to explain discrepancies with the data. It yields a simulation tool that is straightforward to implement while retaining the essential physics, as demonstrated by the excellent agreement with the experimental results presented in the main text. In most cases, extending the model to more realistic situations in which some of these assumptions or approximations no longer hold would be straightforward.

\begin{enumerate}
    \item \textbf{ASE propagation is one-dimensional} along the length of the stripe. This assumption is very strong, since as mentioned in the main text, many reported stripe aspect ratios $L/w$ in the literature happen to be lower than 10. However, we quantitatively captured the impact of stripe width on ASE curves by deriving an expression for the solid angle $\Omega(z)$, within which photons emitted into waveguided modes are amplified, that is position dependent. This way, the stripe width affects the relative weight of the spontaneous emission (or source) term $p(z, \lambda)$. This is formally equivalent to the $\beta$-factor in micro- and nanolasers, that are governed by identical equations. The $\beta$-factor describes the fraction of the emitter's total spontaneous emission rate that is emitted into the lasing mode and impacts the contrast of the lasing curves. In Section 5 of the main text we show that the stripe width affects the VPI curves in exactly the same manner. Our simulation and experimentally recorded curves show very good agreement, which validates our approach \textit{a posteriori}, eliminating the requirement for a two-dimensional model.
    \item \textbf{The incident pump intensity $\mathbf{I_\mathrm{p}}$ is independent of $\mathbf{z}$ and $\mathbf{x}$.} Since in our model ASE propagation is one-dimensional, the $x$-dependence (along the stripe width) is not captured by default. Along the length of the stripe in $z$-direction, we consider a homogeneous pump profile, as in our experimental setup this was achieved within less than $\sim 20 \%$ error at the edges of the stripe. Of course, including a $z$-dependence of the pump would be straightforward and would not affect the conclusions.
    \item \textbf{The confinement factor is considered independent of pump absorption.} In reality, the pump beam is absorbed along the $y$ direction and follows a Beer-Lambert law. The $\Gamma$ confinement coefficient of the guided mode takes into account the overlap of the guided mode with the energy deposited by the pump:
   \begin{equation} \label{confinementBeerLambert}
\Gamma =
\frac{\displaystyle\int_{0}^{e} e^{-\alpha_\mathrm{p} y}\left|E(y)\right|^2\,dy}
{\displaystyle\int_{-\infty}^{+\infty}\left|E(y)\right|^2\,dy},
\end{equation}
where $E(y)$ is the electric field of the eigenmode (usually the $TE_0$ mode if the waveguide is thin enough to support a single mode). In our modelling we considered a homogeneous pump deposition over the film thickness $e$, which is consistent with the case of small film absorbance ($\alpha_\mathrm{p} e \ll 1$). This situation is equivalent to using the standard expression of the confinement factor that ignores the exponential term in eq. \ref{confinementBeerLambert}. When the absorbance is high but the film still single mode, this only slightly changes the numerical value of $\Gamma$. In cases of multimode waveguides, a high absorption will favor the modes with the highest overlap. Let's note that this study does not include a systematic investigation of the role of the thickness of the active layer on the ASE characteristics, as this can be found elsewhere \cite{Calzado2012,Anni2013}. The evolution of the confinement factor with thickness $e$ gives a threshold that is naturally lower when $\Gamma$ is larger, with an optimal thickness being just below the cutoff of the second mode. 
    \item \label{ass:absorption} \textbf{Ground-state bleaching is ignored}, that is, the pump intensity is considered not strong enough (compared to the absorption saturation intensity) to deplete significantly the ground state population $S_0$. The latter is therefore assumed to be constant and equal to the total emitter density $N_{tot}$ at all times and at all positions in the stripe: $S_0(z,t) \approx N_{tot}$. This approximation is realistic, since in a system with four or more levels (which is the case for all three material classes), only a small fraction of emitters needs to be driven to the upper laser level to achieve population inversion.

    \item \textbf{The dynamics is fully captured by a single rate equation for the upper-level laser transition $\mathbf{S_1(z,t)}$:} behind this assumption, which is not strictly identical to the 4-level approximation, we indeed suppose that: 
    \begin{itemize}
        \item the slow dynamics of Triplet states (for organic emitters) can be ignored. The typical triplet buildup time scale is \SI{E-7}{s}, and the population inversion is typically lost on that time scale due to Triplet Absorption and Singlet-Triplet Annihilation. This is why lasing and ASE in organic semiconductor gain media is currently limited to nanosecond pulses, which we are interested in here. 
        \item the much faster dynamics of vibrational sublevels of $S_0$ and $S_1$, that decay within ps via internal conversion to their vibrational ground states, can be neglected;
        \item the population of the higher-lying singlet state $S_n$ is considered zero (even though we suppose the existence of singlet-singlet absorption from $S_1$ to $S_n$), because of its very fast nonradiative decay to $S_1$ via internal conversion with time scales in the order of 1-\SI{10}{ps}, as shown for a similar polyfluorene derivative \cite{JESPERSEN2005262}.
    \end{itemize}
     
    \item \label{ass:loss_coefficient} \textbf{Losses due to passive scattering and excited-state absorption are assumed to be spectrally constant.} The total waveguide, or modal, loss coefficient $\alpha_\mathrm{tot}(\lambda)$ can be decomposed as 
    \begin{equation}
        \alpha_\mathrm{tot}(\lambda) =\alpha_{\mathrm{w}}(\lambda) + \alpha_{\mathrm{mat}}(\lambda) + \alpha_{\mathrm{ESA}}(\lambda) = \alpha_{\mathrm{w}}(\lambda) + \Gamma \sigma_{\mathrm{abs}}(\lambda) S_0(z,t) + \Gamma \sigma_{\mathrm{ESA}}(\lambda) S_1(z,t)
    \end{equation} 
       
    where $\alpha_{\mathrm{w}}(\lambda)$ accounts for all sources of passive losses in the waveguide distinct from absorption, $\alpha_{\mathrm{mat}}(\lambda)$ for material absorption from the ground to the excited state, and $\alpha_{\mathrm{ESA}}(\lambda)$ for excited (singlet) state absorption. 

    Experimentally, we can relatively easily assess the passive loss coefficient at the ASE wavelength with the Shifting Excitation Stripe (SES) method (see Supplementary Note \ref{sec:SES_OMI} and \ref{sec:SES_BSBcZ}):

    \begin{equation}
        \alpha_\mathrm{passive}(\lambda_\mathrm{ASE})  = \alpha_{\mathrm{w}}(\lambda_\mathrm{ASE}) + \alpha_{\mathrm{mat}}(\lambda_\mathrm{ASE}) \equiv \alpha.
    \end{equation}
 
    We refer to it as passive, because it is independent of the pump level (as far as the groound state is not bleached). It is distinguished from the active loss coefficient $\alpha_{\mathrm{active}}(\lambda) = \alpha_{\mathrm{ESA}}(\lambda)$, which depends on the excited state population, which is why a pump-probe technique is required for its measurement (which lies outside the scope of this work). The SES method determines passive losses only at the ASE wavelength and yields no information about the spectral dependency of $\alpha_\mathrm{passive}(\lambda)$, nor about the individual contributions of $\alpha_{\mathrm{w}}(\lambda_\mathrm{ASE})$ and $\alpha_{\mathrm{mat}}(\lambda_\mathrm{ASE})$. In the main text, we denote the passive loss coefficient simply by $\alpha$.
    
    The spectral dependency of $\alpha_{\mathrm{w}}(\lambda)$ is difficult to model as it depends on the nature of the scattering (Rayleigh and Mie scattering, diffusion due to surface roughness, scattering at domain walls in the case of polycrystalline films etc.), but is not expected to vary drastically over the wavelength range of the gain, and hence omitting the spectral dependence is reasonable. 
    
    The spectral dependency of $\sigma_{\mathrm{reabs}}(\lambda)$ can in principle be determined directly from an absorption measurement. %
    Reabsorption is typically responsible for the red shift of ASE relative to the fluorescence maximum. In both thin films investigated here, as is typically the case, reabsorption losses are too weak to be distinguished from measurement noise using conventional transmission spectrophotometry on films of experimentally accessible thicknesses. Accurate measurements would require more sensitive techniques, such as probing longer optical path lengths through guided modes or using cavity ring-down spectroscopy. However, such precision is not essential here, as the SES method already directly measures the total passive loss coefficient at the ASE wavelength, albeit without distinguishing between reabsorption and waveguide scattering losses. We therefore treat the combined passive loss coefficient as spectrally flat.
    
    The spectral dependency of $\sigma_{\mathrm{ESA}}(\lambda)$ is also ignored as its knowledge requires an additional transient absorption experiment and is not readily available. We determine its value by adjusting them to match measured and simulated thresholds, as described in Supplementary Note \ref{sec:VSL}. Analogously to the passive loss coefficient, we expect the value to be of more impact than the spectral shape. Consequently, spectral shift due to reabsorption and ESA losses is not captured by our simulation.
    
    \item \textbf{Transition dipole orientation of emitters is random}. A principal novelty of this simulation approach is to consider a source term for ASE that realistically takes into account the fraction of luminescence funneled into the waveguided modes \cite{Mulder2010}, as detailed in section \ref{sec:solid}. However this fraction may change depending on the orientation of emitting dipoles within the active layer . For the sake of simplicity we consider here that emitting dipoles are randomly oriented in 3D. 
    \item \textbf{The collection efficiency is considered independent of the stripe length.} The fraction of the ASE signal that is effectively captured by the detector has an influence on the gain extracted by VSL as discussed in \cite{DalNegro2004}. In a VPI experiment where the length is fixed, it is expected to play no role. However, gain guiding narrows the angular distribution of the ASE beam as the pump intensity increases. The collection efficiency is therefore expected to increase with pump intensity in experimental situations where detection is restricted mainly to light emitted close to the edge normal, rather than covering the full angular distribution. In this study, the discrepancy in contrast between experimental and simulated ASE S-curves is attributed to changes in collection efficiency arising from ASE angular narrowing, which are not accounted for in the model.
    \item \textbf{The Intersystem Crossing rate is neglected}. Intersystem Crossing usually occurs with a rate in the order of \SI{E7}{s^{-1}}, i.e. two orders of magnitude slower than the PL lifetime and typical pump pulse durations. It therefore has no impact on the results of this work and is neglected in the simulations.
    \item \textbf{Fast-Transit approximation:} This approximation is central in this study. The Fast-Transit approximation consists in assuming that the gain dynamics vary on a time scale much slower than the time needed for ASE to propagate along the entire stripe length. Not only the results obtained with this approximation are identical to the results obtained with a "full model" where the approximation is not used, but this yields a computational acceleration of at least two orders of magnitude, depending on the stripe length. This aspect is discussed in full detail in Supplementary Note \ref{sec:simple_model}.
\end{enumerate}

With assumption \ref{ass:absorption}, we can replace $S_0(z,t)$ in Eq. (\ref{eq:rate}) and (\ref{eq:ASE_gain_sat}) by $N_{\mathrm{tot}}$. With $\sigma_{\mathrm{abs}}(\lambda) = \alpha_{\mathrm{abs}}(\lambda) / N_{\mathrm{tot}}$ where $\alpha_{\mathrm{abs}}(\lambda)$ is the transversal absorption coefficient as e.g. measured with a spectrophotometer, Eq. (\ref{eq:rate}) and (\ref{eq:ASE_gain_sat}) become
\begin{multline}
    \frac{\partial S_1(z,t)}{\partial t} = \underbrace{\alpha_{\mathrm{abs}} (\lambda_{\mathrm{p}}) \lambda_{\mathrm{p}} \frac{I_{\mathrm{p}}(t)}{hc}}_{\text{absorption $S_0 \rightarrow S_1$}} \\
    - \bigg[\underbrace{k_{\mathrm{F}}}_{\text{spont. em.}} + \underbrace{\int  \sigma_{\mathrm{em}}(\lambda) \frac{\lambda \big[I^{+}(z, t, \lambda) + I^{-}(z, t, \lambda)\big]}{hc} d\lambda}_{\text{stimulated emission}} \bigg] S_1(z,t)
    \label{eq:rate2}
\end{multline}
and
\begin{multline}
    \frac{1}{v_{\mathrm{g}}} \frac{\partial I^{\pm}(z, t, \lambda)}{\partial t} \pm \frac{\partial I^{\pm}(z, t, \lambda)}{\partial z} = \\ \bigg\{ \underbrace{\Gamma \sigma_{\mathrm{em}}(\lambda)S_1(z, t)}_{\text{Gain coefficient}}  - \underbrace{\alpha}_{\substack{\text{Passive} \\ \text{loss coefficient}}} -   \underbrace{\Gamma \sigma_{\mathrm{ESA}} S_1(z,t)}_{\text{ESA $S_1 \rightarrow S_n$}} \bigg\} I^{\pm}(z, t, \lambda) + \underbrace{p(z, \lambda) S_1(z, t)}_{\text{Fluorescence term}},
    \label{eq:ASE_gain_sat2}
\end{multline}
which are the starting ground for the numerical procedure.

\subsection{The absorption rate}

The absorption rate in the first term on the right hand side of Eq. (\ref{eq:rate}) (for this Supplementary Note called $R_{\mathrm{p}}$) is on one hand determined by the photon flux (in photons$\:$m$^{-2}$) of the pump laser $I_{\mathrm{p}}^{(\mathrm{ph})}$ and on the other hand by the absorption cross section at the pump wavelength $\sigma_{\mathrm{abs}}(\lambda_{\mathrm{p}})$:
\begin{equation}
    R_{\mathrm{p}} = \sigma_{\mathrm{abs}}(\lambda_{\mathrm{p}}) I_{\mathrm{p}}^{(\mathrm{ph})}.
\end{equation}
For a pump intensity $I_{\mathrm{p}}$ in W$\:$m$^{-2}$ (here indicated by omitting the $(\mathrm{ph})$), the absorption rate is then given by
\begin{equation}
    R_{\mathrm{p}} = \sigma_{\mathrm{abs}}(\lambda_{\mathrm{p}}) \frac{I_{\mathrm{p}} \lambda_{\mathrm{p}}}{h c}.
    \label{eq:Rp}
\end{equation}
The absorption cross section is given by
\begin{equation}
    \sigma_{\mathrm{abs}}(\lambda) = \frac{\alpha_{\mathrm{abs}}(\lambda)}{N_{\mathrm{tot}}},
    \label{eq:sigma_abs}
\end{equation}
where $\alpha_{\mathrm{abs}}(\lambda)$ is the absorption coefficient of the pump beam directed perpendicularly onto the thin film (as typically measured with a spectrophotometer), and $N_{\mathrm{tot}}$ the density of active species. With approximation \ref{ass:absorption} we can replace $S_0(z) \approx N_{\mathrm{tot}}$ inside the absorption term on the right hand side of Eq. (\ref{eq:rate}). With Eq. (\ref{eq:sigma_abs}), this yields for the absorption term:
\begin{equation}
    \frac{\partial S_1(z,t)}{\partial t} \Bigg |_{\text{absorption}} \approx \alpha_{\mathrm{abs}} (\lambda_{\mathrm{p}}) \lambda_{\mathrm{p}} \frac{I_{\mathrm{p}}(t)}{hc}
\end{equation}
which is independent of $N_{\mathrm{tot}}$.

\subsection{The stimulated emission rate}
\label{sec:stim_em_rate_proper}

If the emitter was perfectly monochromatic, stimulated emission would deplete $S_1$ exactly at one single wavelength. In that case, the stimulated emission rate would be given by
\begin{equation}
    k_{\mathrm{st}}(z,t) = \sigma_{\mathrm{em}} I^{(\mathrm{ph})}(z,t).
    \label{eq:stim_em_rate}
\end{equation}
$I^{(\mathrm{ph})}(z,t)$ is the photon flux along the stripe.

Since we want to describe broad-band emitters, stimulated emission occurs at many wavelengths, each contributing to the depletion of $S_1$. By introducing a spectral photon flux $I^{(\mathrm{ph})}(z, t, \lambda)$ with the unit photons per m$^{-2}$ per nm, the stimulated emission rate is given by
\begin{equation}
    k_{\mathrm{st}}(z,t) = \int \sigma_{\mathrm{em}}(\lambda) I^{(\mathrm{ph})}(z, t, \lambda) d \lambda.
    \label{eq:stim_em_rate_int_photonic}
\end{equation}
In terms of an ASE intensity $I(z, t, \lambda)$ (again distinguished by omitting the $(\mathrm{ph})$-superscript), Eq. (\ref{eq:stim_em_rate_int_photonic}) writes:
\begin{equation}
    k_{\mathrm{st}}(z,t) = \int \sigma_{\mathrm{em}}(\lambda) \frac{I(z, t, \lambda) \lambda}{hc} d \lambda.
    \label{eq:stim_em_rate_int}
\end{equation}
It is noteworthy that ASE in both directions $(+)$ and $(-)$ leads to stimulated emission, which is why $I(z, t, \lambda)$ in Eq. (\ref{eq:stim_em_rate_int}) is composed of the sum of both: 
\begin{equation}
    k_{\mathrm{st}}(z,t) = \int \sigma_{\mathrm{em}}(\lambda) \frac{\big[ I^+(z, t, \lambda) +  I^-(z, t, \lambda) \big] \lambda}{hc} d \lambda.
    \label{eq:stim_em_rate_int_plus_minus}
\end{equation}

\subsection{Stimulated emission cross section}
\label{sec:stim_em_cross_section}

The stimulated emission cross section is related to the radiative lifetime by the Füchtbauer-Ladenburg relation \cite{Dragic2018}:
\begin{equation}
    \sigma_{\mathrm{em}}(\lambda) = \frac{\lambda^5}{8 \pi c n_{\mathrm{f}}^2 \tau_{\mathrm{rad}}}   \frac{E(\lambda) }{\int \lambda E(\lambda) d \lambda}  \approx \frac{\lambda^4}{8 \pi c n_{\mathrm{f}}^2 \tau_{\mathrm{rad}}} E(\lambda),
    \label{eq:Strickler_Berg0}
\end{equation}
where $\tau_{\mathrm{rad}}$ is the radiative lifetime of $S_1$ and $E(\lambda)$ the PL spectrum normalized to unit area in energetic units. 
We can express $\tau_{\mathrm{rad}}$ in terms of the Photoluminescence Quantum Yield (PLQY) $\Phi_{\mathrm{PL}}$, of which the measurement is a standard procedure, and that is defined as
\begin{equation}
    \Phi_{\mathrm{PL}} = \frac{k_{\mathrm{r}}}{k_{\mathrm{r}} + k_{\mathrm{nr}} + k_{\mathrm{ISC}}},
    \label{eq:PLQY_def}
\end{equation}
where $k_{\mathrm{r}}$ and $k_{\mathrm{nr}}$ are the rate of radiative and nonradiative decay, respectively, and $k_{\mathrm{ISC}}$ the Intersystem Crossing rate. Since $k_{\mathrm{ISC}}$ is neglected, the PLQY can be written as 
\begin{equation}
    \Phi_{\mathrm{PL}} \approx \frac{k_{\mathrm{r}}}{k_{\mathrm{r}} + k_{\mathrm{nr}}} = \frac{\tau}{\tau_{\mathrm{rad}}},
\end{equation}
and we can replace $\tau_{\mathrm{rad}}=\frac{\tau}{\Phi_{\mathrm{PL}}}$ in Eq. (\ref{eq:Strickler_Berg0}), so that the stimulated emission cross section only incorporates easy-to measure photophysical quantities:
\begin{equation}
    \sigma_{\mathrm{em}}(\lambda) =  \frac{\lambda^4 \Phi_{\mathrm{PL}}}{8 \pi c n_{\mathrm{f}}^2 \tau } E(\lambda).
    \label{eq:Strickler_Berg}
\end{equation}

\subsection{Expression for the PL term}

The term $p(z, \lambda)$ in Eq. (\ref{eq:ASE_gain_sat}) describes the fraction of the fluorescence power per unit wavelength and per emitter that is emitted within the solid angle $\Omega(z)$ (out of $4 \pi \;$sr). It has the units W$\:$nm$^{-1}\:$. We start with the single-emitter total power
\begin{equation}
    P(\lambda) = \frac{hc}{\lambda} k_r \approx \frac{hc}{\lambda} \frac{\Phi_{\mathrm{PL}}}{\tau},
    \label{eq:power1}
\end{equation}
where we express $\tau_{\mathrm{rad}}$ in terms of $\tau$ and the PLQY as in Supplementary Note \ref{sec:stim_em_cross_section}.

The spectral dependence is given by the photoluminescence (PL) spectrum $F(\lambda)$. In our simulation model, an arbitrary PL spectrum (such as an analytical function or an experimentally measured one) can be used. A spectrometer yields a spectrum $F(\lambda)$ reflecting the energetic spectral irradiance in \SI{}{W.m^{-2}.nm^{-1}}, rather than the spectral photon flux in \SI{}{s^{-1}.m^{-2}.nm^{-1}}.The latter is given by
\begin{equation}
    f(\lambda) = \frac{F(\lambda)}{h\nu} = \frac{F(\lambda) \lambda}{hc} \propto F(\lambda) \lambda.
    \label{eq:number of photons}
\end{equation}
The spectral photon flux can be normalized with respect to its integral, yielding the multiplicative factor that incorporates the spectral dependence of $p(\lambda)$:
\begin{equation}
    p(\lambda) \propto \frac{f(\lambda)}{\int f(\lambda) d \lambda}  = \frac{F(\lambda) \lambda}{\int F(\lambda) \lambda d \lambda}.\label{eq:spectral_photon_flux}
\end{equation}
We can express Eq. (\ref{eq:spectral_photon_flux}) in terms of a normalized PL spectrum $E(\lambda) = \frac{F(\lambda) }{\int F(\lambda) d\lambda}$ and the mean wavelength of the PL spectrum $\overline{\lambda}_{\mathrm{F}} = \int E(\lambda) \lambda d\lambda$:
\begin{equation}
    p(\lambda) \propto  \frac{E(\lambda) \lambda}{\int E(\lambda) \lambda d \lambda} = \frac{E(\lambda) \lambda}{\overline{\lambda}_{\mathrm{F}}}.
\label{eq:spectral_photon_flux2}
\end{equation}
Multiplication of Eq. (\ref{eq:power1}) with this expression incorporates the spectral dependence:
\begin{equation}
    p(\lambda) = \frac{E(\lambda)}{\overline{\lambda}_{\mathrm{F}}} hc \frac{\Phi_{\mathrm{PL}}}{\tau}
\end{equation}
Including the fraction of the solid angle $\Omega(z)$ and $4 \pi \;$sr yields the final expression:
\begin{equation}
    p(z,\lambda) = \frac{\Omega(z)}{4 \pi}\frac{E(\lambda)}{\overline{\lambda}_{\mathrm{F}}} hc \frac{\Phi_{\mathrm{PL}}}{\tau}.
\end{equation}

\subsection{Solid angle}
\label{sec:solid}

A commonly used expression for the solid angle is the one given by the exit facet of the stripe, as seen from the opposite end at $z = 0$. In the high-aspect-ratio limit $L \gg w$, this solid angle can be approximated as $\Omega = we/L^{2}$. It simply assumes that most of ASE light comes from the section of the stripe that is the furthest away from the collection edge. This expression appears frequently in the literature~\cite{svelto_analysis_1998} ; Dal Negro \textit{et al.}~\cite{DalNegro2004} used a position-dependent solid angle to show that a position-dependent collection efficiency can bias gain values extracted by VSL in low-gain planar waveguides. However, these basic formula based on geometry underestimate the actual solid angle in planar waveguides. In a standard approximation, the critical angle for total internal reflection defines the out-of-plane angular range over which photoluminescence couples into the optical mode and contributes to ASE. 

The geometry is illustrated in Supplementary Fig. \ref{fig:solid_angle_sketch} and \ref{fig:Total_reflection}. We use a spherical coordinate system. The polar angle $\theta$ is defined as the angle between vector $\Vec{r}$ and $y$-axis. We define the azimuthal angle as the angle $\varphi$ between the projection of $\Vec{r}$ onto the plane spanned by $x$ and $z$-axis. A vector $\vec{r}$ in this coordinate system is described by 
\begin{equation}
    \vec{r} = r \begin{pmatrix}
\sin \varphi \sin \theta\\
\cos \theta \\
\cos \phi \sin \theta
\end{pmatrix}.
\end{equation}
The differential of the solid angle is then given by
\begin{equation}
    d\Omega = \frac{dA}{r^2} = \sin \theta d\theta d \varphi.
\end{equation}

Along the direction $y$, the range of angles over which light remains confined to the waveguide is set by total internal reflection at the interface between the thin film and the substrate, as illustrated in Supplementary Fig.~\ref{fig:Total_reflection}. The corresponding critical angle follows from Snell's law : 
\begin{equation}
    \sin \theta_{\mathrm{c}} = \frac{n_{\mathrm{s}}}{n_{\mathrm{f}}}.
    \label{eq:snell}
\end{equation}
As illustrated by Supplementary Fig.  \ref{fig:Total_reflection}, the emission angle $\theta_{\mathrm{R}}$ within which total internal reflection occurs can be expressed in terms of the critical angle $\theta_{\mathrm{c}}$ as
\begin{equation}
    \theta_{\mathrm{R}} = \frac{\pi}{2} - \theta_{\mathrm{c}}.
\end{equation}
With our choice of coordinate system, the integration boundaries are $\theta \in \big[ \frac{\pi}{2} - \theta_{\mathrm{R}}, \frac{\pi}{2} + \theta_{\mathrm{R}} \big]$.
\begin{figure}[!t]
\centering
\centering
  \includegraphics[width=0.8\linewidth]{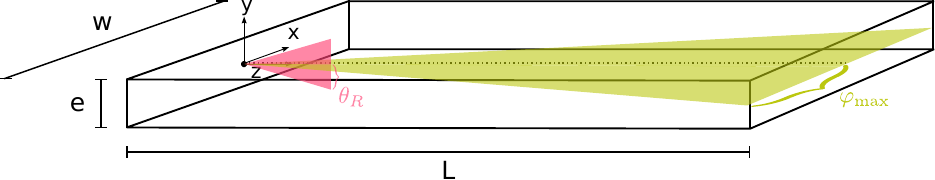}
\caption{Sketch of the angles used in the calculation for the solid angle in Eq. (\ref{eq:solid}).}
\label{fig:solid_angle_sketch}
\end{figure}

For the $\varphi$-integration, the opening of the stripe exit along the $x$-axis as seen from position $z$ inside the stripe is taken into account. As illustrated by Supplementary Fig. \ref{fig:solid_angle_sketch}, the azimuthal angle can be derived by considering
\begin{equation}
    \tan \varphi_{\mathrm{max}} = \frac{w}{2 (L - z)},
\end{equation}
and hence
\begin{equation}
    \varphi_{\mathrm{max}} = \arctan \bigg ( \frac{w}{2 (L - z)} \bigg ),
    \label{eq:phi}
\end{equation}
with the azimuthal integration boundaries $\varphi \in \big[ - \varphi_{\mathrm{max}}, \varphi_{\mathrm{max}} \big]$.
The calculation of the solid angle then goes as follows:
\begin{align}
    \Omega(z) &= \int_{-\varphi_{\mathrm{max}}}^{\varphi_{\mathrm{max}}} \int_{\frac{\pi}{2} - \theta_{\mathrm{R}}}^{\frac{\pi}{2} + \theta_{\mathrm{R}}} \sin \theta d\varphi' d\theta \\
    &= 2 \varphi_{\mathrm{max}} \int_{\frac{\pi}{2} - \frac{\pi}{2} + \theta_{\mathrm{c}}}^{\frac{\pi}{2} + \frac{\pi}{2} - \theta_{\mathrm{c}}} \sin \theta d\theta \\
    &= 2 \varphi_{\mathrm{max}} \bigg [ - \cos \theta \bigg]_{ \theta_{\mathrm{c}}}^{\pi - \theta_{\mathrm{c}}} \\
    &= 2 \varphi_{\mathrm{max}} \bigg [ -\cos\big( \pi - \theta_{\mathrm{c}} \big) + \cos \theta_{\mathrm{c}} \big ] \\
    &= 4 \varphi_{\mathrm{max}} \cos \theta_{\mathrm{c}} \\
    &= 4 \arctan \bigg( \frac{w}{2(L-z)} \bigg) \cos \theta_{\mathrm{c}}
    \label{eq:zwischen} 
\end{align}
The condition for the critical angle in Eq. (\ref{eq:snell}) can be rewritten: $\cos^2(\theta_{\mathrm{c}}) = 1 - \sin^2\theta_{\mathrm{c}}$ or
\begin{equation}
    \cos \theta_{\mathrm{c}} = \sqrt{1 - \frac{n_{\mathrm{s}}^2}{n_{\mathrm{f}}^2}}.
\end{equation}
Equation (\ref{eq:zwischen}) can then be rewritten as
\begin{align}
    \Omega(z) = 4 \sqrt{1 - \frac{n_{\mathrm{s}}^2}{n_{\mathrm{f}}^2}} \arctan \bigg( \frac{w}{2(L-z)} \bigg),
    \label{eq:solid}
\end{align}
which only depends on refractive indices of substrate and film and stripe dimensions. 
This expression clearly yields source terms that are much larger than when the incorrect expression $\Omega_i = we/L^{2}$ is used. For the sake of illustration, with typical values ($z=0$, $n_\mathrm{s} = 1.5$, $n_\mathrm{f} = 1.8$, e = \SI{200}{nm}, w = \SI{100}{\micro m}), the ratio $\dfrac{\Omega(0)}{\Omega_i}$ is $\sim 5.10^3$ larger for L = \SI{1}{mm} and $\sim 5.10^4$ larger for L = \SI{1}{cm}. At the stripe end at $z=L$ their discrepancy is even more drastic, since Eq. \eqref{eq:solid} has its maximum and $\Omega_i$ is an even worse estimate there. There, the ratio $\dfrac{\Omega(L)}{\Omega_i}$ is $\sim 1.10^5$ larger for L = \SI{1}{mm} and $\sim 1.10^7$ larger for L = \SI{1}{cm}. This underestimation explains why ASE curves can exhibit a smooth, S-shaped onset, similar to that observed in nanolasers, rather than a sharp transition with a well-defined threshold, and incidentally why the definition of the ASE threshold remains controversial.

\begin{figure}[!t]
\centering
\centering
  \includegraphics[width=0.37\textwidth]{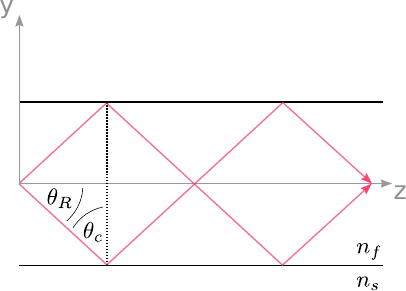}
\caption{Sketch of the relationship between the angle of total internal reflection $\theta_{\mathrm{c}}$ given by Snell's law and the and the emission angle $\theta_{\mathrm{R}}$, within which light is emitted into guided modes.}
\label{fig:Total_reflection}
\end{figure}

\section{ASE simulation - numerical procedure}
\label{sec:numerical_procedure}

In this section we describe the numerical solution procedure and present runtime considerations together with a Fast-Transit approximation that reduces the computational time by at least three orders of magnitude, while yielding results identical to those of the full calculation. For the numerical solution of the differential equations we chose the explicit Euler method and, for each individual calculation, ensure that the local truncation error is negligible. We do this by first choosing spatial, temporal and spectral step sizes for which the calculation converges. We then decrease the step sizes until the final result remains invariant.

\subsection{Discretized equations}
\label{sec:discretized_equations}

Equation (\ref{eq:rate2}) and (\ref{eq:ASE_gain_sat2}) are two nonlinear coupled first-order partial differential equations that do not have a closed-form solution. For our numerical procedure, Eq. (\ref{eq:rate2}) and (\ref{eq:ASE_gain_sat2}) are both discretized. The variables $z$ and $t$ are divided into sets of discrete values $\{ z_n \} \; (n = 0,1,...,N)$ and $\{t_m \} \; (m = 0,1,...,M)$. For both variables a forward finite difference approximation of the first derivative is used:
\begin{equation}
     \frac{\partial I^{\pm}(z_n, t_m, \lambda)}{\partial z} = \frac{I^{\pm}(z_{n+1}, t_m, \lambda) - I^{\pm}(z_n, t_m, \lambda)}{z_{n + 1} - z_n}.
\end{equation}
The discrete versions of Eq. (\ref{eq:rate2}) and (\ref{eq:ASE_gain_sat2}) are
\begin{multline}
    \frac{I^{\pm}(z_{n+1}, t_m, \lambda) - I^{\pm}(z_n, t_m, \lambda)}{z_{n + 1} - z_n}  =  \pm\bigg[ \Gamma \sigma_{\mathrm{em}}(\lambda) S_1(z_n, t_m) -  \alpha  -  \Gamma \sigma_{\mathrm{ESA}} S_1(z_n, t_m) \bigg] I^{\pm}(z_n, t_m, \lambda) \\
    +  \arctan \bigg( \frac{w}{2(L - z_n)} \bigg) \frac{n_{\text{s}}}{n_{\text{f}}} \frac{E(\lambda) \lambda \Phi_{\mathrm{PL}} k_{\mathrm{F}}}{\pi \overline{\lambda}_{\mathrm{F}}}   S_1(z_n,t_m)
\end{multline}
where we used the PL term derived in the previous Supplementary Note. For the rate equation, we get
\begin{multline}
    \frac{S_1(z_n, t_{m+1}) - S_1(z_n, t_m)}{t_{m+1} - t_m} = \frac{\alpha_{\mathrm{abs}}(\lambda_\mathrm{p}) I_{\mathrm{p}}(t_m)}{h \nu_{\mathrm{p}}} \\
    - \bigg[k_{\mathrm{F}} + \int_{\lambda_{\mathrm{min}}}^{\lambda_{\mathrm{max}}} \sigma_{\mathrm{em}}(\lambda) \frac{\lambda \big[I^{+}(z_n, t_m, \lambda) + I^{-}(z_n, t_m, \lambda)\big]}{hc} d\lambda \bigg] S_1(z_n, t_m)
\end{multline}
Therefore, at position $z_{n+1}$ and at time $t_{m+1}$ we get
\begin{multline}
    I^{\pm}(z_{n+1}, t_m, \lambda)  = I^{\pm}(z_n, t_m, \lambda) \\ \pm \big (z_{n + 1} - z_n \big) \times  \bigg\{ \bigg[ \Gamma \sigma_{\mathrm{em}}(\lambda) S_1(z_n, t_m) - \alpha  - \Gamma \sigma_{\mathrm{ESA}} S_1(z_n, t_m) \bigg] I^{\pm}(z_n, t_m, \lambda) \\
    + \arctan \bigg( \frac{w}{2(L - z_n)} \bigg) \frac{n_{\text{s}}}{n_{\text{f}}} \frac{E(\lambda) \lambda \Phi_{\mathrm{PL}} k_{\mathrm{F}}}{\pi \overline{\lambda}_{\mathrm{F}}}   S_1(z_n,t_m) \bigg \}
    \label{eq:ASE_disc}
\end{multline}
and
\begin{multline}
    S_1(z_n, t_{m+1}) = S_1(z_n, t_m) + \big( t_{m+1} - t_m \big)  \bigg \{ \frac{\alpha_{\mathrm{abs}}(\lambda_\mathrm{p}) I_{\mathrm{p}}(t_m)}{h \nu_{\mathrm{p}}} \\
    - \bigg[k_{\mathrm{F}} + \int \sigma_{\mathrm{em}}(\lambda) \frac{\lambda \big[I^{+}(z_n, t_m, \lambda) + I^{-}(z_n, t_m, \lambda)\big]}{hc} d\lambda \bigg] S_1(z_n, t_m).
    \label{eq:S1_disc}
\end{multline}

In addition, we discretize the wavelength $\{ \lambda_q \} \; (q = 0,1,...,Q)$.

\subsection{Bi-directional coupling due to gain saturation}
\label{sec:AES_two_directions}

At high pump intensities, the ASE intensity becomes sufficiently large for stimulated emission to dominate all other radiative and nonradiative processes. The $S_1$ population is then depleted almost entirely by stimulated emission, which in turn reduces the gain coefficient. This regime is known as gain saturation. %

In our one-dimensional model, gain saturation is most pronounced at the two ends of the stripe, where the ASE intensity is highest. Because the counter-propagating waves share the same gain medium, saturation caused by $I^{+}(z)$ at one end reduces the gain available to ASE traveling in the $(-)$ direction, and vice versa. Equation~(\ref{eq:ASE_gain_sat}), however, describes propagation in a single direction only. We account for bidirectional coupling explicitly with a Traveling-Wave approach, as described in the following paragraph.

\begin{figure}[t]
\begin{center}
\includegraphics[width=0.99\textwidth]{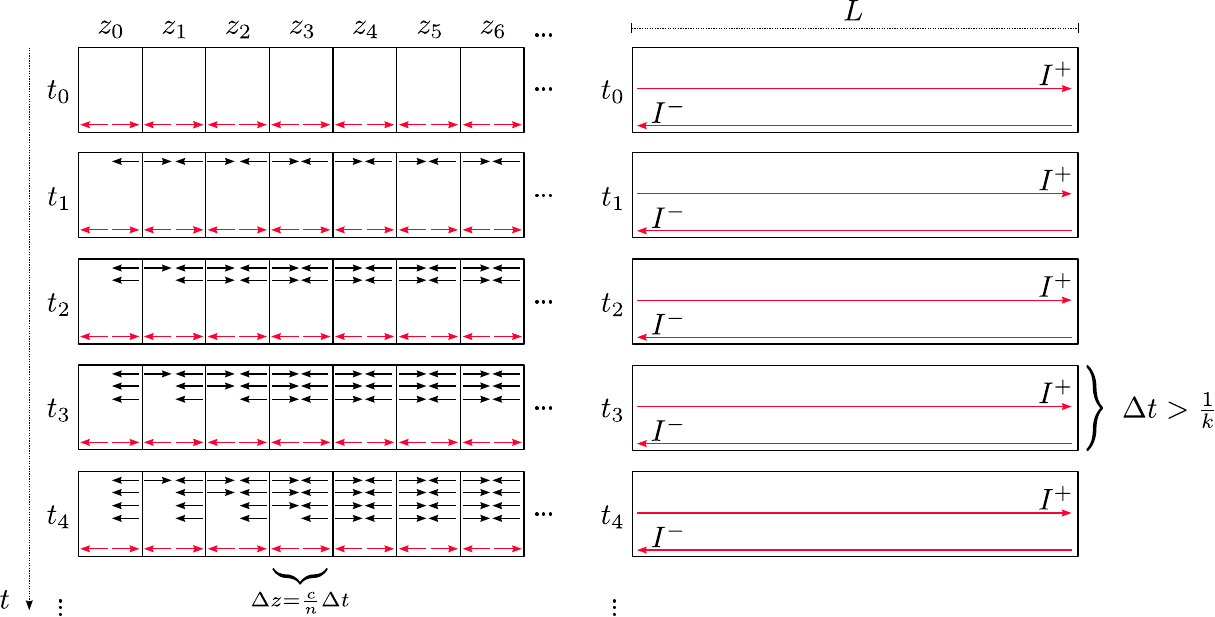} 
    \caption{Schematic sketch to illustrate the complete TW model (left) and the Fast-Transit approximation (right). \textbf{Left)} Time and space increments $t_n$ and $z_n$ are shown in a 2D-matrix, where time advances from top to bottom and space from left to right. At each time interval, PL (red) is emitted in both direction, which is eventually amplified or attenuated according to Eq. (\ref{eq:ASE_disc}) during its propagation to the next cell (black arrows one time step later). \textbf{Right)} The time step $\Delta t$ in the FT approximation can be chosen much larger than in the TW model and is limited by the inverse of the rate of decay.}
    \label{fig:Models_sketch}
\end{center}
\end{figure}

\subsection{Traveling-wave model}

Time and space are discretized as described in Supplementary Note \ref{sec:discretized_equations}. We first choose a discretization interval $\Delta z$ that sufficiently minimizes the discretization error made by the forward finite difference approximation. We then choose the time increment $\Delta t$ such that it equals the propagation time of ASE across one spatial increment $\Delta z$:
\begin{equation}
    \Delta t = \frac{n_\text{eff}}{c} \Delta z,
    \label{eq_Delta_t}
\end{equation}
where $n_{\text{eff}}$ is the effective refractive index of the waveguide.

We start the calculation at time $t_0$. In each cell fluorescence is emitted within the solid angle $\Omega(z)$ in each direction $(+)$ and $(-)$. This is shown in Supplementary Fig. \ref{fig:Models_sketch} on the left side in the first row. At time $t_1$ (one row below), each red arrow from time $t_0$ has propagated to the neighboring cell, which is indicated as black arrows in each cell for each direction. The cell at $z_0$ does not receive any light from the left, since it lacks a neighbor. Analogously, the cell at $z_N$ does not receive any light from the right side. During their passage to the neighboring cell, light undergoes gain and losses according to Eq. (\ref{eq:ASE_disc}), leading to an infinitesimal change in ASE intensity. This happens in both directions $(+)$ and $(-)$ simultaneously. The resulting local change in population density of $S_1$ due to pumping, decay and stimulated emission is calculated with Eq. (\ref{eq:S1_disc}). The bidirectionality in this model is therefore taken into account on a single-cell level, and hence mutually induced gain saturation is taken into account correctly over a time increment $\Delta t$. Since the change in ASE intensity over one cell is infinitesimal, so is the depleting effect of stimulated emission on $S_1$. $S_1$ therefore acts as a reservoir for stimulated emission on the time scale of $\Delta t$. Over a macroscopic time interval, the infinitesimal depletions of $S_1$ at the ends of the stripe add up to macroscopic gain saturation. This way our complete model naturally takes into account mutually induced gain saturation over a macroscopic time interval. 

As discussed in the main text, the transparency threshold is reached when the global maximum of the net gain function $g_\mathrm{net}(z_0,t_0,\lambda_0) = g(z_0,t_0,\lambda_0) - \alpha_\mathrm{tot}(\lambda_0)$ is zero. Mathematically, this translates to 
\begin{align}
    \mathrm{max} \big \{ g_\mathrm{net}(z_0,t_0,\lambda_0) \big \} &= \mathrm{max} \bigg \{ \Gamma \sigma_{\mathrm{em}}(\lambda)S_1(z, t) - \big[ \alpha_\mathrm{passive}  + \Gamma \sigma_{\mathrm{ESA}}S_1(z,t) \big]  \bigg \} \\ &= 0 
\end{align}
This is the condition we evaluate in our simulation to infer the transparency threshold. 

\subsection{Convergence}
\label{sec:convergence}

Here we want to discuss the convergence criteria and illustrate them for the specific case of the calculation of the ASE curves shown in Fig. 4a and 4c of the main text. While for the other simulations in this work, specific convergence limits might differ slightly, the numbers remain in the same order of magnitude.

The convergence criteria for Eq. \eqref{eq:ASE_disc} and \eqref{eq:S1_disc} are fundamental properties of the first-order discretization scheme and therefore relevant for both the full TW model and the FT approximation. In the TW model the increments $\Delta t$ and $\Delta z$
cannot be chosen independently and are linked through Eq. (\ref{eq_Delta_t}). First, $\Delta z$ is chosen sufficiently small that convergence is ensured. $\Delta t$ is then given by Eq. \eqref{eq_Delta_t}, and the convergence of the $t$-integration is verified separately. As discussed later on in this Supplementary Note, the value of $\Delta t$ given by Eq. \eqref{eq_Delta_t} is so small, that in all practical cases its convergence is ensured by default. This is not the case for the FT-approximation, which is why the $\Delta t$ criterion is discussed here anyway.

\paragraph{Spatial increment.} When the intensity is propagated over a cell length $\Delta z$ at a given time step $t_m$, the relative change in ASE intensity over that cell $\Delta I /I$ must be much smaller than unity. The change in ASE intensity has two contributions, which both determine the stability and convergence limit: the PL contribution of the source term and the change in intensity due to gain and losses. Both dictate independent stability criteria, of which the more restrictive-one determines the stability and accuracy of the TW simulation.

The PL term is most relevant below transparency, where it dominates the intensity signal. Its contribution is most important toward the ends of the stripe, where the solid angle, given by Eq. \eqref{eq:solid}, rises steeply within about $w/2$ of the stripe end. Sampling it at the left edge of each cell underestimates the emission captured in that cell. Choosing
\begin{equation}
    \Delta z \ll \frac{w}{2}
    \label{eq:z_convergence2}
\end{equation}
therefore ensures that this sampling error is small.

The contribution of the net-gain to the change in ASE intensity over the passage through a cell is incorporated in the multiplicative factor $1 + g_\mathrm{net}(z_n,t_m,\lambda_q)\Delta z$ with which $I(z_n,t_m,\lambda_q)$ is multiplied, where $g_\mathrm{net}(z_n,t_m,\lambda_q) = \Gamma\sigma_{\mathrm{em}} (\lambda_q) S_1(z_n,t_m) - \alpha_\mathrm{passive} - \Gamma\sigma_{\mathrm{ESA}}S_1(z_n,t_m)$. The step size must therefore stay well below
the inverse of the largest extinction or gain coefficient occurring anywhere in the stripe during the simulation and in the simulated spectral range, i.e.
\begin{equation}
    \max_{n,m,q} \big\{ g_\mathrm{net} (z_n,t_m,\lambda_q) \big \} \Delta z \ll 1.
    \label{eq:z_convergence}
\end{equation}
In the case of Fig. 4a and 4c of the main text, the largest coefficient $|g_\mathrm{net}|$
anywhere in the spectral window occurs in the red wing, where reabsorption is negligible ($\alpha_\mathrm{passive} = \alpha_{\mathrm{w}}$) and ESA-losses dominate and  $g_\mathrm{net}\to-(\Gamma\sigma_{\mathrm{ESA}}S_1+\alpha_w)$. At the
highest pump power density $|g_\mathrm{net}|$ reaches \SI{1.3e5}{m^{-1}}.

With $\Delta z = \SI{1}{\micro\metre}$ ($|g_\mathrm{net}|\,\Delta z \le 0.13$) Eq. \eqref{eq:z_convergence} and \eqref{eq:z_convergence} are fulfilled.
The spectrally and temporally integrated ASE output differs by at most \SI{0.53}{\percent}
from a calculation with $\Delta z = \SI{0.25}{\micro\metre}$, which was checked at ten
pump power densities spanning the whole sweep, for the shortest, an intermediate and
the longest stripe.

\paragraph{Time increment} The time step $\Delta t$ must be chosen much smaller than the fastest dynamics occurring during the simulation. In our model, the contributions to the dynamics are absorption of the pump and spontaneous and stimulated emission. In all of our simulations, the fastest process was stimulated emission at high pump intensities; in the case of the curves in Fig. 4a and 4c of the main text with a highest characteristic time scale of \SI{66}{ps}, which exceeds the radiative rate ($k_F = \SI{3.7e8}{s^{-1}}$, i.e. \SI{2.7}{ns}) by a factor of 41. In order for the temporal integration to converge, the maximum rate of change $\Delta S_1$ must be much smaller than $S_1$, i.e. $\Delta S_1/S_1 \ll 1$.

The contributions of spontaneous and stimulated emission are given by a multiplicative factor during a time step. When the time is advanced by $\Delta t$ from $t_m$ to $t_{m+1}$, at a given position $z_n$, the excited state population is multiplied by $1 - k(z_n, t_m) \Delta t$, where $k(z_n, t_m)= \big [ k_\mathrm{F} + k_\mathrm{st}(z_n, t_m) \big ]$ is the total decay rate. Since stimulated emission is the fastest process, throughout the entire simulation, at each position in the stripe and in the entire spectral window, the time step must be well below the inverse of $k(z_n, t_m)$, i.e. 
\begin{equation}
    \max_{n,m} k(z_n, t_m) \times \Delta t \ll 1.
    \label{eq:t_convergence}
\end{equation}

With $n_{\mathrm{eff}} = 1.67$ and $\Delta z = \SI{1}{\micro\metre}$ the light crosses
one cell in $\Delta t_{\mathrm{TW}} = \SI{5.6}{fs}$. That is almost six orders of magnitude shorter than the fluorescence lifetime and four orders of magnitude
below the \SI{66}{ps} timescale of stimulated emission.
The temporal discretization error of
Eq.~(\ref{eq:S1_disc}) is consequently negligible, but it comes at a very large and
largely wasted computational cost: covering the \SI{15}{ns} window needed for the
\SI{3}{ns} pump pulse and the subsequent relaxation would take $2.7\times10^{6}$ time
steps.

\subsection{Fast-Transit approximation}
\label{sec:simple_model}

In the FT approximation this wasted computational effort is removed by choosing a much larger $\Delta t$. As soon as Eq. \eqref{eq:t_convergence} is satisfied, Eq. \eqref{eq:ASE_gain_sat} can be solved in a quasi-steady state over a single time step. The time increment $\Delta t$ does not enter the propagation equation, and it can be solved over the entire stripe length, instead over a single cell, as illustrated in Supplementary Fig. \ref{fig:Models_sketch}. This makes the feedback from $S_1$ to the field instantaneous. A real travelling wave delays it by the propagation time, and such delayed feedback can produce relaxation-oscillation-like ringing that cannot be resolved under the FT-approximation. For the quantitative simulation of the ASE signal, this does not impose any problem, since the study of ultrafast dynamics is not the goal here.

The binding criterion for the stripe length is that $S_1$ changes little while the light crosses the stripe. This is usually the case, since in the critical regime of high pump intensities, where high stimulated emission rates can occur, the gain is clamped in most parts of the stripe due to gain saturation, which drastically reduces the net-stimulated emission rate and allows for stripe lengths of more them \SI{10}{cm}. When this criterion is fulfilled, the ASE intensities in both directions ($+$) and ($-$) can be decoupled and calculated independently over a time step. 

The numerical procedure begins at $t=t_0$ by pumping for a time interval $\Delta t$. This slightly populates $S_1$ according to the absorption term in Eq. (\ref{eq:S1_disc}). Since $S_1$ is unpopulated at $t_0$, all other terms in (\ref{eq:S1_disc}) are zero. 
At $t_1$ the light intensity $I^+(z, t_1)$ due to emission from the freshly populated state $S_1(z, t_1)$ is calculated with Eq. (\ref{eq:ASE_disc}). Since in the FT-approximation the directions  $(+)$ and $(-)$ are decoupled, $I^-$ can be simply inferred by symmetry: $I^-(z, t_1) = I^+(L - z, t_1)$. The total intensity is given by $I^{\mathrm{tot}}(z,t_1) = I^+(z, t_1) + I^-(z, t_1)$. 

At time $t_2$, the new population density $S_1(z, t_2)$ is calculated with Eq. (\ref{eq:S1_disc}). Next to absorption and spontaneous emission, ESA and stimulated emission are taken into account. From the resulting spatial profile of $S_1(z,t_2)$, the ASE intensity $I^+(z, t_2)$ is calculated from Eq. (\ref{eq:S1_disc}) and the total ASE intensity inferred from $I^{\mathrm{tot}}(z,t_2) = I^+(z, t_2) + I^-(z, t_2)$. The procedure is repeated for all time steps.

\begin{figure}[t]
\begin{center}
\includegraphics[width=0.6\textwidth]{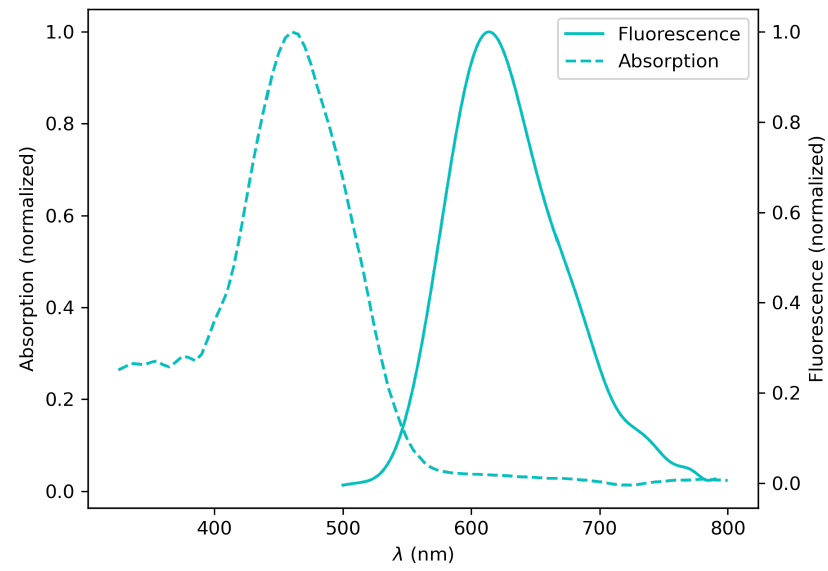} 
    \caption{Normalized absorption and fluorescence spectra of DCM used for the calculation of the gain profiles in Supplementary Fig. 7.}
    \label{fig:DCM_abs_pl}
\end{center}
\end{figure}

To verify that the FT approximation yields correct results, we calculated the gain profile for exactly the same scenarios with the same parameters, one with the full TW model, and one with the FT approximation.  We use a cw pump profile at \SI{10}{kW/cm^2}. It starts with a ramp with a rise time of \SI{800}{ps} to turn on the pump adiabatically, instead of abruptly, which would violate Eq. \eqref{eq:t_convergence}.

We carried out the simulations with the parameters of a dye doped thin film of 4-(dicyanomethylene)-2-methyl-6-(p-dimethylaminostyryl)-4H-pyran (DCM) in Poly(methyl methacrylate) (PMMA). We used the experimentally recorded absorption and PL spectra shown in Supplementary Fig. \ref{fig:DCM_abs_pl}. The simulation parameters are shown in Supplementary Table \ref{tab:Model_comparison}. 

Figure \ref{fig:Model_comparison}a and \ref{fig:Model_comparison}b show two gain profiles calculated with both models for a stripe length of \SI{4}{mm}. In figure \ref{fig:Model_comparison}b we chose a stripe length of \SI{5}{cm}, to ensure that the gain saturates strongly. In both profiles the gain is maximal in the middle and saturated at the ends of the stripe. This is physically reasonable, since gain saturation occurs where the ASE intensity is largest, i.e. at the ends of the stripe. When the stripe length is increased (at constant pump intensity), more saturated region is added. Indeed, the gain profile in figure \ref{fig:Model_comparison}b is saturated in most parts of the stripe, with only one small non-saturated region of a few mm in the middle.

\begin{figure}[t]
\begin{center}
\includegraphics[width=0.99\textwidth]{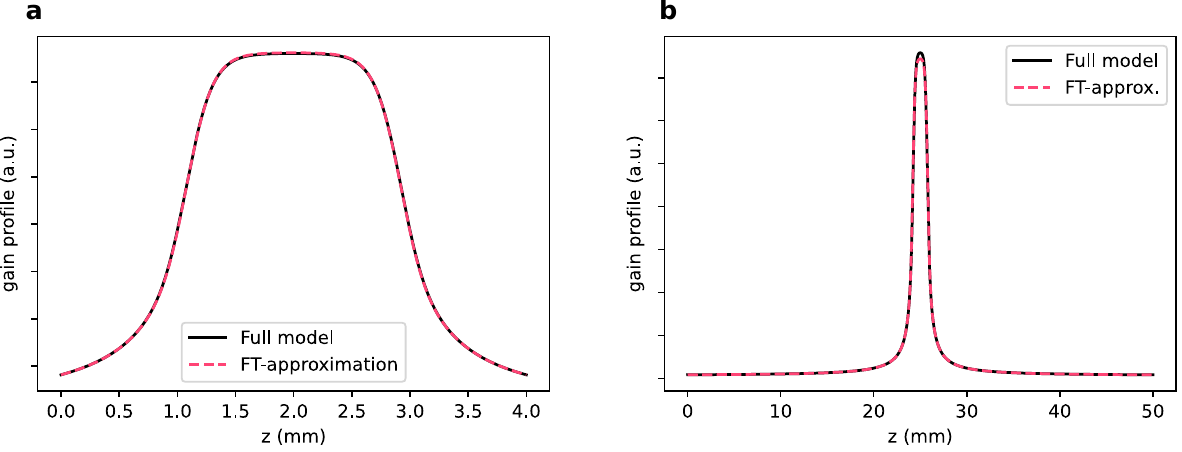} 
    \caption{Calculated spatial profiles of the population density $S_1(z)$ (leading to a gain profile $g(z,t,\lambda) = \Gamma \sigma_{\mathrm{st}}(\lambda) S_1(z,t)$) with the complete model and the FT-approximation. Both figures are calculated at the same pump intensity, but at different stripe lengths. Gain saturation in figure \textbf{a}) is much less drastic than in figure \textbf{b}), due to the much shorter stripe length.}
    \label{fig:Model_comparison}
\end{center}
\end{figure}

In figure \ref{fig:Model_comparison}a gain profiles calculated with the two models deviate at most by 0.2\%. In figure \ref{fig:Model_comparison}b the deviation is slightly larger, with 1.9\% in the middle region. Since with Eq. (\ref{eq:ASE_gain_sat}) the ASE intensity is directly calculated based on the gain profile (\textit{i.e.} the profile $S_1(z,t)$), also the resulting ASE intensity is practically identical for both models. We can therefore pass on to the FT approximation for the simulations presented in the main text. The variations of up to 2\% of the gain profile is more than acceptable, given the huge computational advantage.

\subsection{Convergence under the FT approximation}

For each simulation presented in this work,  convergence was always ensured beforehand, and stability and accuracy verified. We did this by running test simulations with different configurations of decreasing $\Delta z$ and $\Delta t$. We regarded values of $\Delta z$ and $\Delta t$ as sufficiently small only if the final result of the calculation decreases by a few per mille when $\Delta z$ and $\Delta t$ are halved or quartered.

In the case of our exemplary calculation of Fig. 4a and 4c of the main text, we observed that the integration diverged at around $\Delta t=$\SI{60}{ps}, which is coherent with the stability bound given by Eq. \eqref{eq:t_convergence}. Choosing $\Delta t =$\SI{20}{ps} remains below the this bound and proved a good compromise; reducing $\Delta t$ to \SI{5}{ps} changes the integrated ASE output by at most
\SI{0.36}{\percent} over the same set of stripes and pump power densities. Compared to the full TW model, the number of time steps is reduced from $2.7\times10^{6}$ to 750, which corresponds to a speed-up of 3600 times.

\subsection{Speedup through FT approximation}

Our implementation updates the ASE intensity at one $(t,z,\lambda)$ grid point in
\SI{5.5}{ns} on a single performance core of the workstation used here (Apple M1 Max,
eight performance cores at \SI{3.2}{GHz} and two efficiency cores), i.e.\ in about 18
clock cycles. The kernel is compiled just-in-time with \texttt{numba}, which makes it
faster by a factor of 24 than the same code run by the Python interpreter
(\SI{122}{ns} per update). The complete set of curves of
Fig. 4a and 4c of the main text comprises 80 pump power
densities for each of the six stripe lengths (\SIrange{0.93}{8.91}{mm}, i.e.\ 26\,668
cells in total), \SI{15}{ns} of simulated time at $\Delta t = \SI{20}{ps}$ and 501
spectral points. This corresponds to $8.0\times10^{11}$ grid-point updates, or
\num{1.2} core hours. Distributing the 80 pump levels over ten worker processes, the
whole data set took \SI{10.2}{min} of wall-clock time (\num{1.6} CPU hours). The
same data set computed with the full TW model would require $2.9\times10^{15}$ updates,
i.e.\ $4.4\times10^{3}$ core hours, or about 26 days of wall-clock time on the same
machine. Even a single TW calculation, for the longest stripe at one pump power density,
would take \SI{19}{h} instead of \SI{19}{s}.

\section{Numerical implementation of PL spectrum}

The emission spectrum $E(\lambda)$ of F8$_{0.9}$BT$_{0.1}$ was measured experimentally on a
thin film and enters the model in two places: through the source term that seeds ASE and through the stimulated-emission
cross section, derived from it with the Füchtbauer-Ladenburg relation. Since amplification during a passage through the optical amplifier is exponential (until gain saturation occurs), a local
noise spike of a few percent in the measured spectrum is amplified into a much larger
artifact in the computed output. For the simulation, we therefore use an
analytical, noise-free fit of the measurement rather than the measurement
itself. This is shown in Supplementary Fig. \ref{fig:plfit}.

The measured spectrum is described by a sum of two skewed Gaussians,
\begin{equation}
  \tilde{E}(\lambda)
  = \sum_{i=1}^{2} A_i
    \exp\!\left[-\frac{(\lambda - \mu_i)^{2}}{2\sigma_i^{2}}\right]
    \Bigl\{ 1 + \operatorname{erf}\!\bigl[b_i\,(\lambda - \mu_i)\bigr] \Bigr\},
  \label{eq:fit}
\end{equation}
where $\operatorname{erf}$ is the error function and the parameters are those of
Table~\ref{tab:params}. The first component is the $0$--$0$ band, the second the $0$--$1$
vibronic replica near \SI{590}{nm}. A single skewed Gaussian reproduces the peak but not the
shoulder. Interestingly, the skewness parameters of the fit $b_i$ carry
opposite signs: the $0$--$0$ band is skewed towards the red and the vibronic replica
towards the blue, which together results in the asymmetric envelope that is observed.

The spectrum that the model uses is Eq.~\eqref{eq:fit} normalised to unit area over the
simulation window $[\lambda_\mathrm{min}, \lambda_\mathrm{max}] = [475, 750]\;$nm,
\begin{equation}
  E(\lambda) = \frac{\tilde{E}(\lambda)}
                    {\displaystyle\int_{\lambda_\mathrm{min}}^{\lambda_\mathrm{max}}
                     \tilde{E}(\lambda')\,\mathrm{d}\lambda'},
  \qquad\text{so that}\qquad
  \int_{\lambda_\mathrm{min}}^{\lambda_\mathrm{max}} E(\lambda)\,\mathrm{d}\lambda = 1 ,
  \label{eq:norm}
\end{equation}
i.e.\ $E$ is a spectral density per unit wavelength, with the dimension of an inverse
length. Because of this normalization the absolute values of $A_1$ and $A_2$ are
immaterial and only their ratio, $A_2/A_1 = 0.2963$, is a property of the fit. The window
itself is not a truncation of any consequence: it contains $99.7\,\%$ of the area of
Eq.~\eqref{eq:fit}.

In the bottom figure of Supplementary Fig. ~\ref{fig:plfit}, the fit is compared with the measurement. The residual stays within
$\pm 0.013$ of the peak height across the whole recorded range and is visibly dominated by the
noise of the measurement, and structurally reproduces the spectrum well enough for the simulation.

\begin{figure}[htbp]
  \centering
  \includegraphics[width=\linewidth]{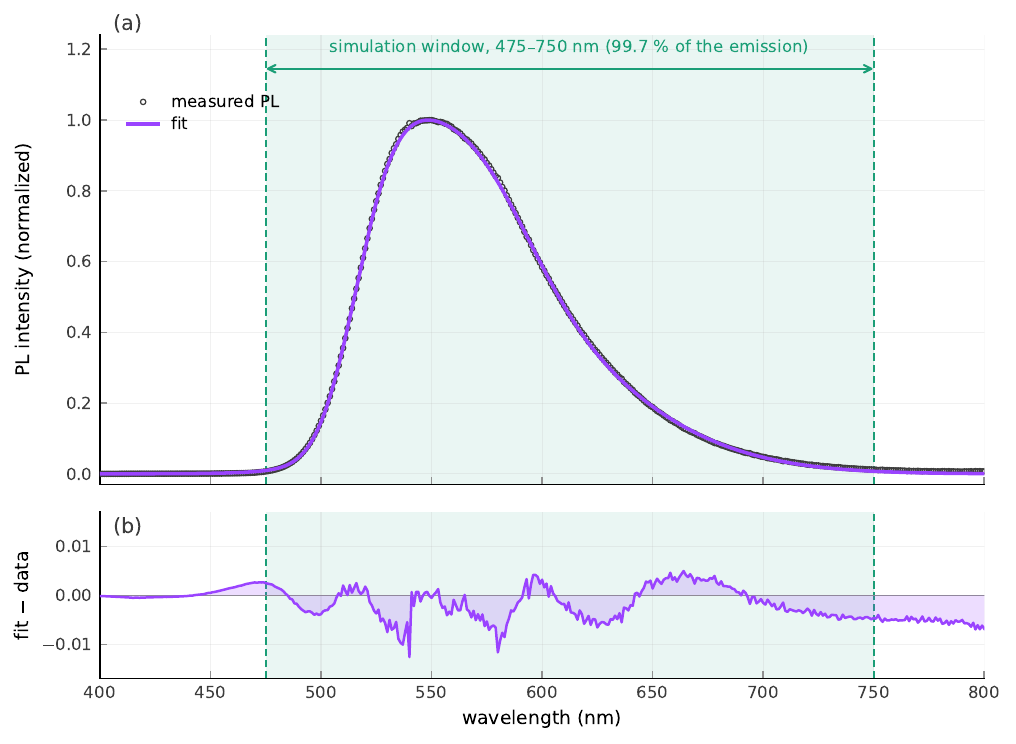}
  \caption{(a) Photoluminescence spectrum of F8$_{0.9}$BT$_{0.1}$, measured (circles) and fitted by Eq.~\eqref{eq:fit} with the parameters of
  Table~\ref{tab:params} (line). Both are normalized to their own maximum. (b) Residual, fit minus data, on the same scale as (a).}
  \label{fig:plfit}
\end{figure}

\begin{table}[htbp]
  \centering
  \caption{Parameters of Eq.~\eqref{eq:fit}, obtained by least-squares fitting to the
  measured spectrum over $460$--$800\;$nm after normalizing it to its own maximum.}
  \label{tab:params}
  \begin{tabular}{clcccc}
    \toprule
    $i$ & band & $A_i$ & $\mu_i$ (nm) & $\sigma_i$ (nm) & $b_i$ (nm$^{-1}$) \\
    \midrule
    1 & $0$--$0$                & $0.46397$ & $515.999$ & $75.285$ & $+0.050449$ \\
    2 & $0$--$1$ vibronic replica & $0.13749$ & $590.627$ & $43.620$ & $-0.030808$ \\
    \bottomrule
  \end{tabular}
\end{table}

\clearpage

\section{Procedure for calculating the overestimation curve in Fig. 4d of the main text}

For the overestimation curve shown in Fig. 4d of the main text, 30 ASE curves were simulated with the parameters shown in Supplementary Table \ref{tab:code_params_main1}. The curves are shown in Supplementary Fig. \ref{fig:3c_raw}. 

The most common and simplest procedure for extracting a threshold from raw intensity data is to fit straight lines to the data below and above threshold and identify their intersection. However, this method is poorly suited to simulated curves because the intersection depends on the fitting ranges. Restricting the fitting range in the ASE regime yields a higher apparent threshold, as the intersection shifts to higher pump energy or power densities. We therefore chose the pseudo-threshold as the maximum of the curvature of the simulated intensity curve. This is shown as black dots in Supplementary Fig. \ref{fig:3c_raw} and corresponds in a good approximation to the intersection of two linear fits. 

Given the simple shape of the overestimation curve, we sought an empirical analytical approximation that could be useful in practice, even without a direct physical interpretation. We fitted several analytical functions to the curve using least squares, with one or more adjustable parameters. Among the one-parameter functions we tried, the function
\begin{equation}
F_\mathrm{L}(\alpha L) = 1 + \frac{A}{\alpha L}
\end{equation}
with $A = 4.1$ fits the curve best, with a maximum deviation of 5.1\% and a value of $R^2=0.99966$ in log-scale.

However, the value of $A$ is not universal  and depends on the value of $\sigma_\mathrm{ESA}$ (more details in Supplementary section \ref{sec:VSL}). The introduction of ESA is not necessary to explain the pseudo-threshold position dependance on L, but it is mandatory to account for the absolute value of this threshold, when the 4-level approximation shows its limitations. Supplementary Fig. \ref{fig:3c_no_ESA} shows the simulated overestimation curve for the same parameters, but with three different values of $\sigma_\mathrm{ESA}$. We obtain $A=3.1$ for $\sigma_\mathrm{ESA}=0$, but $A=4.1$ for $\sigma_\mathrm{ESA}=\SI{1.28E-20}{m^2}$, which corresponds to the value of the ESA cross section that enables recovering the experimental transparency threshold for F8$_{0.9}$BT$_{0.1}$. We get $A=4.9$ for $\sigma_\mathrm{ESA}=\SI{1.37E-20}{m^2}$, the latter corresponding to a threshold that would be three-times higher than the experimentally-obtained one in F8$_{0.9}$BT$_{0.1}$. Increasing ESA losses therefore leads to a greater overestimation of the threshold.

\begin{figure}[!ht]
\centering
  \includegraphics[width=\textwidth]{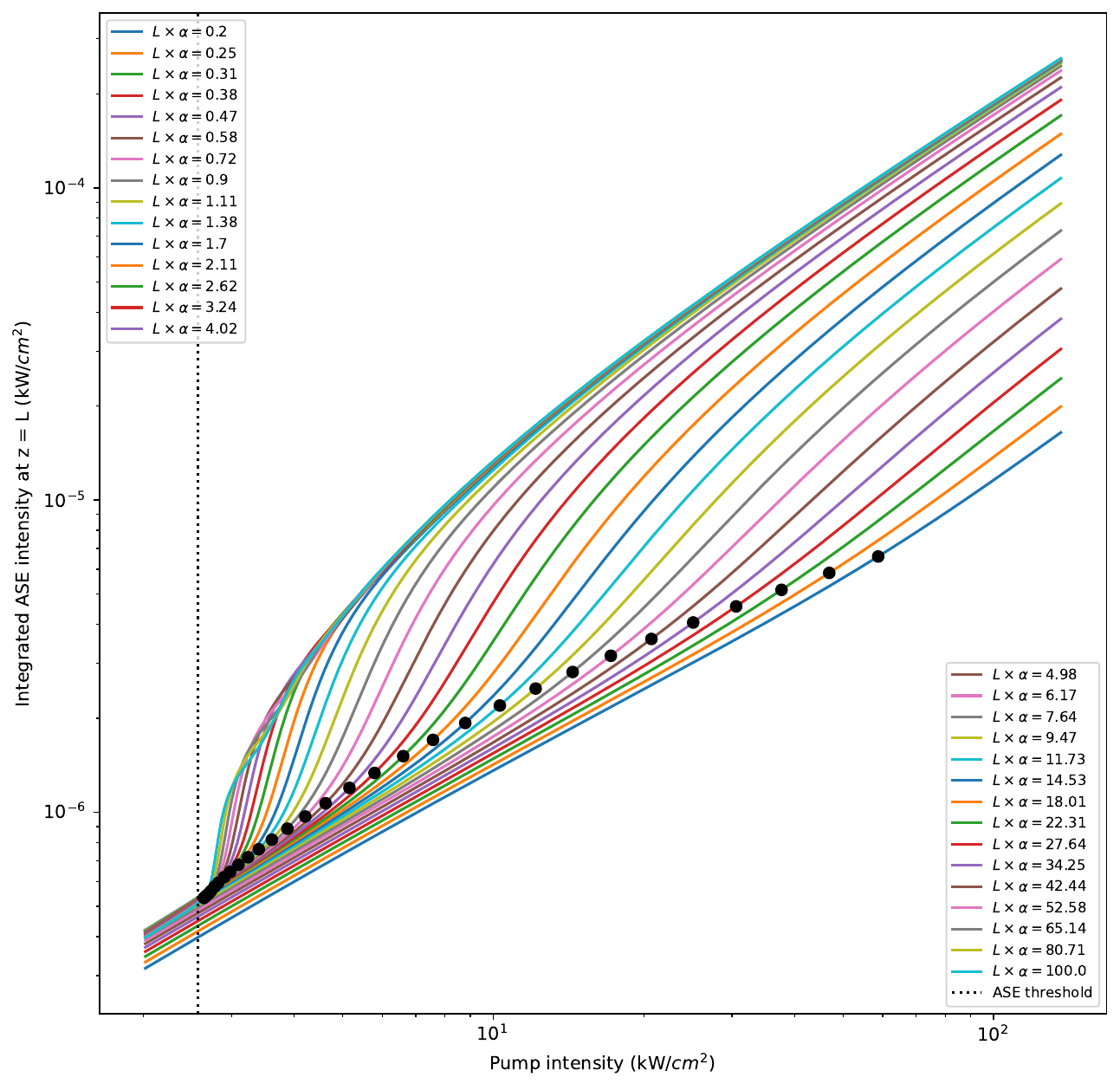}
\caption{Simulated ASE curves with parameters shown in Supplementary Table~\ref{tab:code_params_main1} from which the threshold overestimation shown in Fig.~4d of the main text is extracted. The black dots correspond to the maximum curvature of the intensity curves.}
\label{fig:3c_raw}
\end{figure}

\begin{figure}[!ht]
\centering
\includegraphics[width=0.8\textwidth]{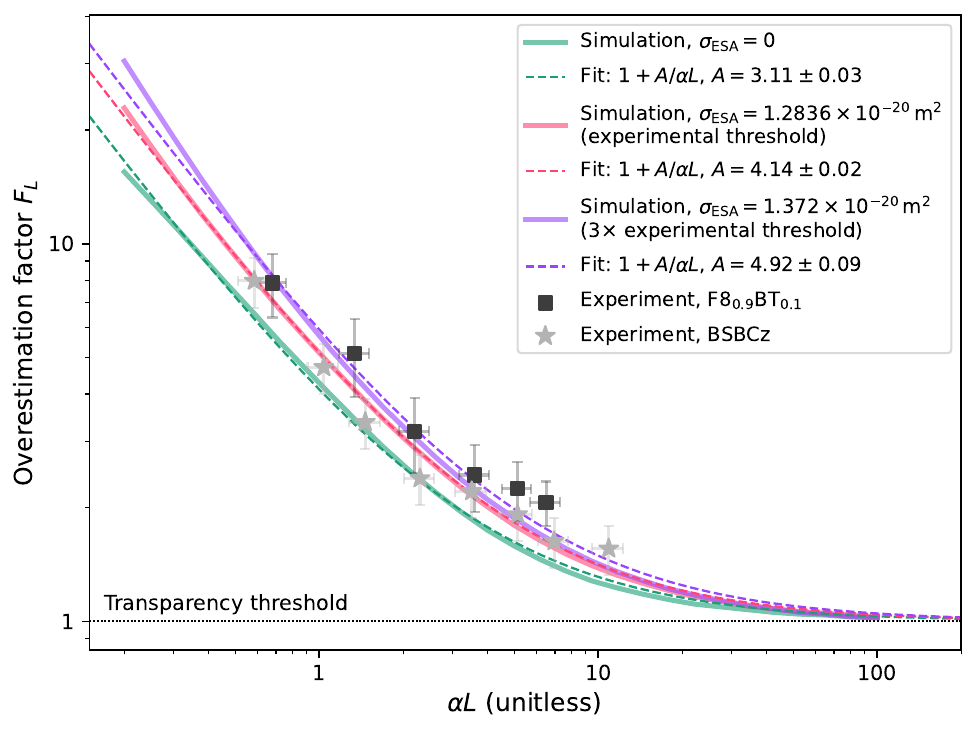}
\caption{Overestimation curve with different values of the ESA cross section, but otherwise parameters identical to the the curve in Fig. 4d of the main text.}
\label{fig:3c_no_ESA}
\end{figure}

\clearpage 
\section{Is the length--loss product really governing the shape of the ASE curves?}
\label{sec:length_loss_product}

To demonstrate that $\alpha L$ really is the suited quantity describing the position of the nonlinear features on the VPI curves, we simulated intensity and FWHM curves for different configurations of $\alpha$ and $L$, with the same value of $\alpha L = 5$. This is shown in Supplementary Fig.~\ref{fig:same_alpha_l}. Parameters taken for the simulation appear in Supplementary Table~\ref{tab:code_params_same_alphaL}. For each curve, the pump intensity is normalized to the transparency threshold. Both intensity and FWHM curves vary only slightly under variation of the individual parameters $\alpha$ and $L$. This slight variation can be attributed to the variation of the aspect ratio when the stripe length is varied. Most importantly, the value of the pseudo-threshold does not vary significantly between the calculated curves. The dimensionless parameter $\alpha L$ therefore is the correct quantity describing the shape of both curves and hence how much the transparency threshold is overestimated.

\begin{figure}[!ht]
\centering
  \includegraphics[width=\textwidth]{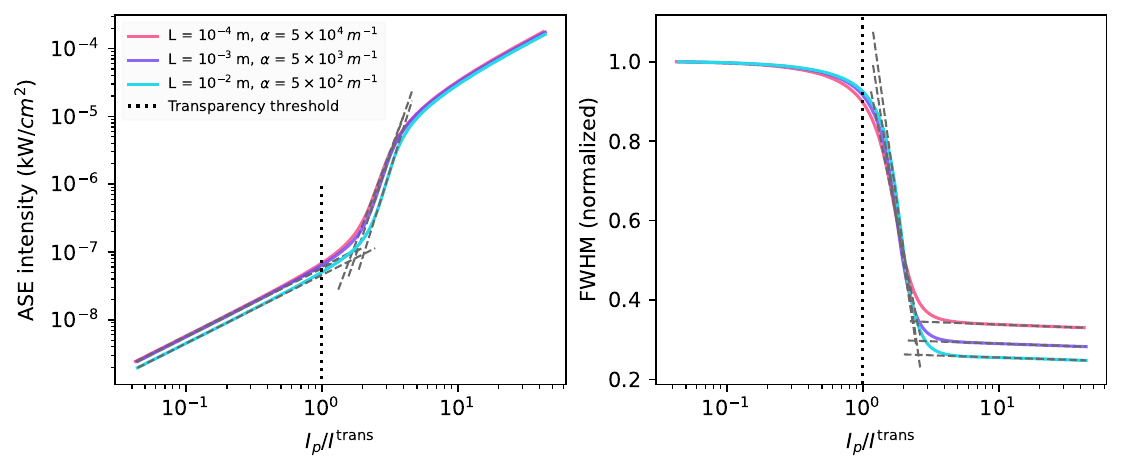}
\caption{Intensity and FWHM curves calculated for identical values of $\alpha L$, but different values of the individual parameters $\alpha$ and $L$. The transparency threshold is indicated as a black dotted line. The $x$-axis is normalized to the transparency threshold (since increasing $\alpha$ increases the transparency threshold).}
\label{fig:same_alpha_l}
\end{figure}

\newpage

\section{Experimental details}

\begin{figure}[!ht]
\centering
  \includegraphics[width=\textwidth]{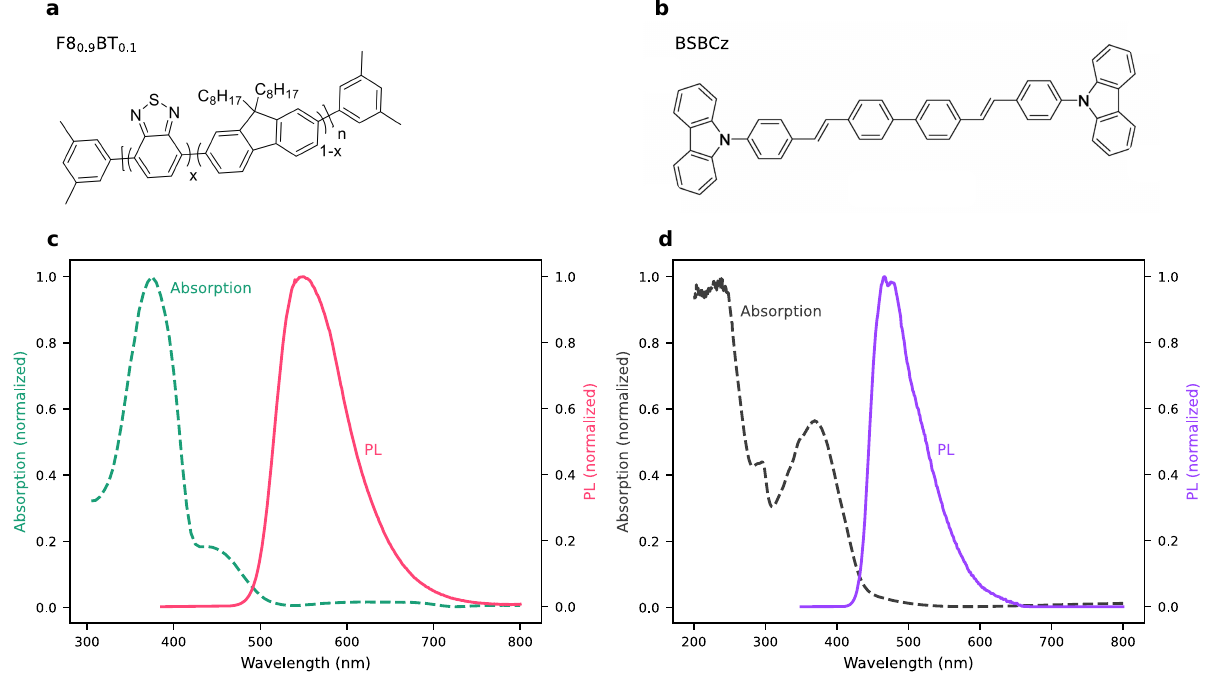}
\caption{\textbf{a)} and \textbf{b)}: Structures of the materials (the conjugated polymer F8$_{0.9}$BT$_{0.1}$ polymer and the small molecule BSBCz) used in this study. \textbf{c)} and \textbf{d)}: Experimentally measured PL and absorbance spectra of the corresponding thin films used for the study.}
\label{fig:PL_ABS}
\end{figure}

\begin{table}[ht]
\centering
\caption{Photophysical properties of the F8$_{0.9}$BT$_{0.1}$ polymer film.}
\label{tab:OMI233_parameters}
\begin{tabularx}{\textwidth}{|X|X|}
\hline
\textbf{Parameter} & \textbf{Value} (\textbf{M}: measured; \textbf{C}: calculated; \textbf{E}: estimated) \\
\hline\hline
Film thickness $e$ & \SI{350(5)}{nm} (M) \\
\hline
Active layer refractive index & 1.67 (M) \\
\hline
Confinement factor $\Gamma$ & 0.9 (C) \cite{waveguide}\\
\hline
$\alpha$ & \SI{730(50)}{m^{-1}} (M) \\
\hline
PLQY $\Phi_\mathrm{PL}$ & 85\% (M) \\
\hline
Excited state lifetime $\tau$ & \SI{2.7}{ns} (M) \\
\hline
\end{tabularx}
\end{table}

\begin{table}[ht]
\centering
\caption{Photophysical properties of the BSBCz neat film.}
\label{tab:BSBCz_parameters}
\begin{tabularx}{\textwidth}{|X|X|}
\hline
\textbf{Parameter} & \textbf{Value} (\textbf{M}: measured; \textbf{C}: calculated; \textbf{E}: estimated, \textbf{L}: literature value) \\
\hline\hline
Film thickness $e$ & \SI{160(7)}{nm} (M) \\
\hline
Active layer refractive index & 2.05 (L) \cite{YOKOYAMA2009127} \\
\hline
Confinement factor $\Gamma$ & 0.85 (C) \cite{waveguide}\\
\hline
$\alpha$ & \SI{1044(53)}{m^{-1}} (M) \\
\hline
PLQY $\Phi_\mathrm{PL}$ & 69\% (L) \cite{Oyama2020Design} \\
\hline
Excited state lifetime $\tau$ & \SI{1.1}{ns} (L) \cite{Karunathilaka2024BSBCz} \\
\hline
Absorbance at \SI{337}{nm} & 1.366 (M) \\
\hline
\end{tabularx}
\end{table}

\begin{figure}[!ht]
\centering
  \includegraphics[width=\textwidth]{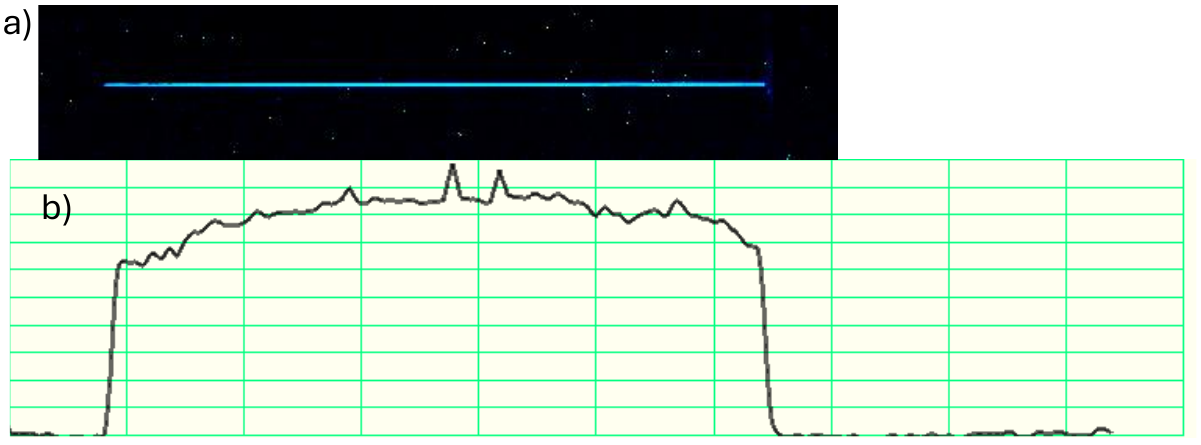}
\caption{\textbf{a)} Image of PL induced in the stripe-shaped excitation spot with the N$_2$ pump laser, taken with a WinCamD beam profile camera. The image was taken for the stripe used for the curve with highest value of $\alpha L = 6.5$ in Fig. 4 of the main text ($L = \SI{8.9}{mm}$; $w = \SI{50}{\micro\metre}$). \textbf{b)} The PL intensity profile along a horizontal line through the stripe, showing a relatively homogeneous pump intensity along the entire stripe.}
\label{fig:Stripe_real_image}
\end{figure}

\clearpage

\subsection{Stripe lengths and pseudo-thresholds}

\begin{table}[!ht]
\centering
\caption{Stripe lengths and experimentally inferred thresholds for the curves shown in Fig.~4a and 4c of the main text.}
\label{tab:VPI_parameters_OMI}
\begin{tabularx}{\linewidth}{|Y | Y | Y |}
\hline
$\alpha L$ & Stripe length $L$ (mm) & Pseudo-threshold (kW/cm$^2$) \\ [0.5ex]
 \hline\hline
0.68 & 0.93 & $20 \pm 3$ \\
\hline
1.34 & 1.84 & $13 \pm 2.5$ \\
\hline
2.2 & 3.02 & $8.1 \pm 1.5$ \\
\hline
3.61 & 4.95 & $6.2 \pm 1.0$\\
\hline
5.13 & 7.03 & $5.7 \pm 0.8$ \\
\hline
6.5 & 8.9 & $5.25 \pm 0.5$ \\
\hline
\end{tabularx}
\end{table}

\section{Measurement of the passive waveguide loss coefficient}
\label{sec:SES_OMI}

The modal passive loss coefficient at the ASE wavelength $\alpha_\mathrm{passive}(\lambda_\mathrm{ASE}) = \alpha_\mathrm{w}(\lambda_\mathrm{ASE}) + \alpha_\mathrm{reabs}(\lambda_\mathrm{ASE}) \equiv \alpha$ can be determined accurately with the Shifting Excitation Stripe (SES) method \cite{Valenta2002}, adapted from the more common Shifting Excitation Spot method \cite{mogensen_measurement_1997}. In the SES method, the stripe is successively moved away from the sample edge, so that the disctance between stripe and edge increases. In that unpumped region of the film, waveguided ASE is attenuated due to absorption and all types of scattering losses. $\alpha$ is determined from the signal decay of the waveguided ASE beam. Using a stripe instead of a circular spot is more straightforward due to the low in-plane spatial divergence of the ASE beam, which makes the decay of intensity with the distance $d$ between the edge of the stripe and the edge of the film directly adjustable with a Beer--Lambert's law $\propto \exp(-\alpha d)$ without an additional geometrical correction factor.

\begin{figure}[!ht]
\centering
  \includegraphics[width=\linewidth]{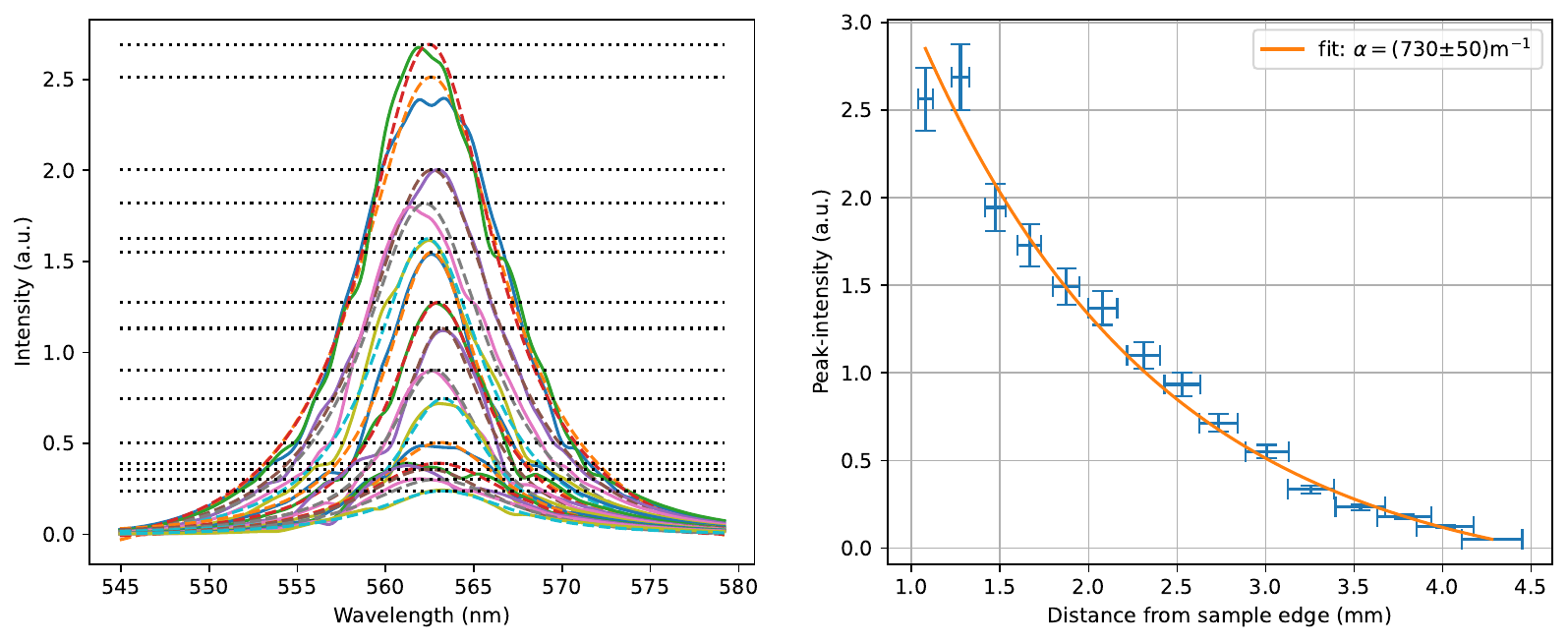}
\caption{Measurement of the waveguide loss coefficient with the SES method. \textbf{Left:} Smoothed spectra for increasing distance between stripe and sample edge. \textbf{Right:} The resulting attenuation of ASE exiting the stripe and traveling through the unpumped part of the thin film corresponds to Beer--Lambert's law, which is fitted to the data (in addition to a constant background). From the fit, the waveguide loss coefficient is inferred.}
\label{fig:SES}
\end{figure}

We performed the SES method on the F8$_{0.9}$BT$_{0.1}$ film with a stripe of the dimensions of \SI{4}{mm} $\times$ \SI{50}{\micro m}. The measured spectra at different stripe-edge distances as well as the fit of Beer-Lambert's law are shown in Supplementary Fig. \ref{fig:SES}.

For each position of the stripe, we fitted the ASE spectrum by a Lorentzian, which proved to be a good fit function. Depending on the shape of the spectrum, a Gaussian, Voigt or another more sophisticated spectral profile (e.g.\ in the case of multiple vibrational peaks) might result in a better fit. 

We then fitted Beer-Lambert's law to the peak intensities vs. attenuation length. The spectral maxima are indicated as black dotted lines in the plot of the spectra in Supplementary Fig. \ref{fig:SES}. The fit yielded a value of the passive loss coefficient of \SI{730(50)}{m^{-1}}. We refrained from using the spectral integral, in order to measure the loss coefficient at the wavelength of maximal gain, which is consistent with the definition of the transparency threshold.

\section{Inferring the transparency threshold and excited state absorption cross section with the Variable Stripe Length method}
\label{sec:VSL}

The Variable Stripe Length (VSL) method is primarily used to measure a gain coefficient, which alone does not yield any information about the transparency threshold. To measure the transparency threshold, we adapted this technique in order to measure gain coefficients at multiple pump intensities in the linear (unsaturated) regime, from which we extract the transparency threshold. We do so by once fitting the "crude" model described by Eq. (2) of the main text, and once curves simulated with our TW model to the experimentally obtained data. 

The VSL method yields a physically reasonable threshold value only under considerable effort, which is why it is not at all suited as a standard benchmarking tool. In the literature, the crude model is typically assumed to be an adequate description of VSL data. We demonstrate that, despite carefully avoiding the well-known pitfalls with this approach, the crude model slightly overestimates the transparency threshold, in our case roughly by a factor of 1.6. Instead, we use our dynamic model to analyze data, which yields a much more physically grounded estimate of the transparency threshold.

\subsection{VSL method with the crude model}

In the VSL method, the ASE signal is measured at a fixed pump intensity but for varying stripe lengths. This can be done with the same setup used for the VPI method and does not require additional adjustments. We varied the stripe length by horizontally shifting one of the slit jaws, while keeping the other one at a fixed position. For each stripe length, we recorded the spectral ASE intensity. Each spectrum was slightly smoothed and the maximum was determined. Plotting the maximum versus the stripe length yields what we refer to as a VSL curve. 

We measured VSL curves for stripe lengths varying from \SI{500}{\micro\metre} to around \SI{1}{cm}, at a stripe width of \SI{50}{\micro\metre}. This corresponds to aspect ratios ranging from 10 to around 200. The recorded VSL curves are shown in Supplementary Fig.~\ref{fig:VSL1} and \ref{fig:VSL2}, where Supplementary Fig.~\ref{fig:VSL2} is a zoomed-in version of Supplementary Fig.~\ref{fig:VSL1}. 

\begin{figure}[t]
\centering
  \includegraphics[width=0.7\linewidth]{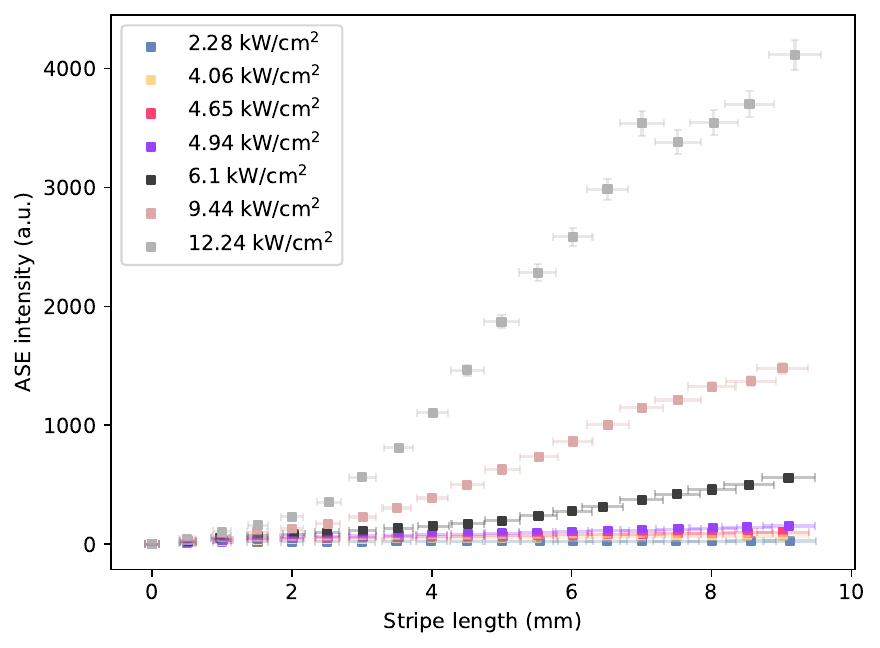}
\caption{VSL curves: ASE intensity signal at the spectral maximum at a given pump intensity level \textit{vs.}\ stripe length.}
\label{fig:VSL1}
\end{figure}

\begin{figure}[t]
\centering
  \includegraphics[width=\textwidth]{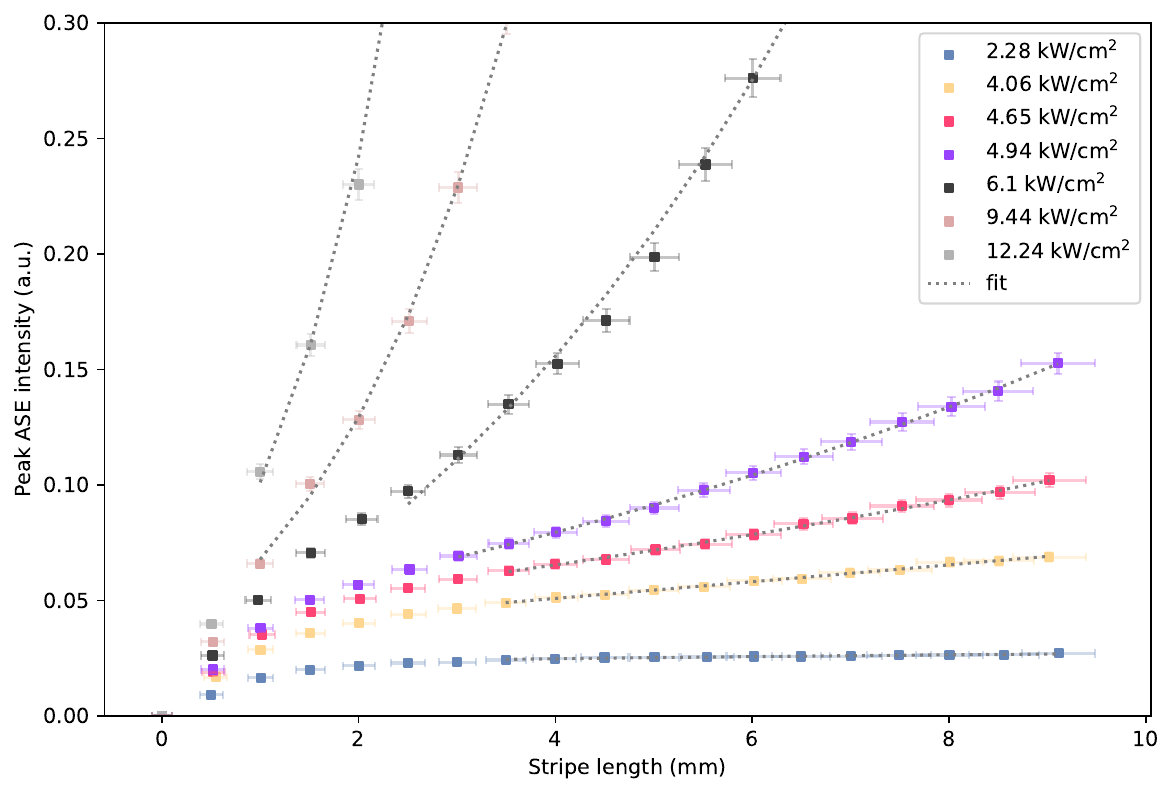}
\caption{Zoomed-in VSL curves from Supplementary Fig.~\ref{fig:VSL1}. The gain coefficient was inferred for each curve by fitting Eq. (2) of the main text to the data in the range where it is valid (gray dotted lines).}
\label{fig:VSL2}
\end{figure}

\begin{figure}[!ht]
\centering
  \includegraphics[width=0.7\linewidth]{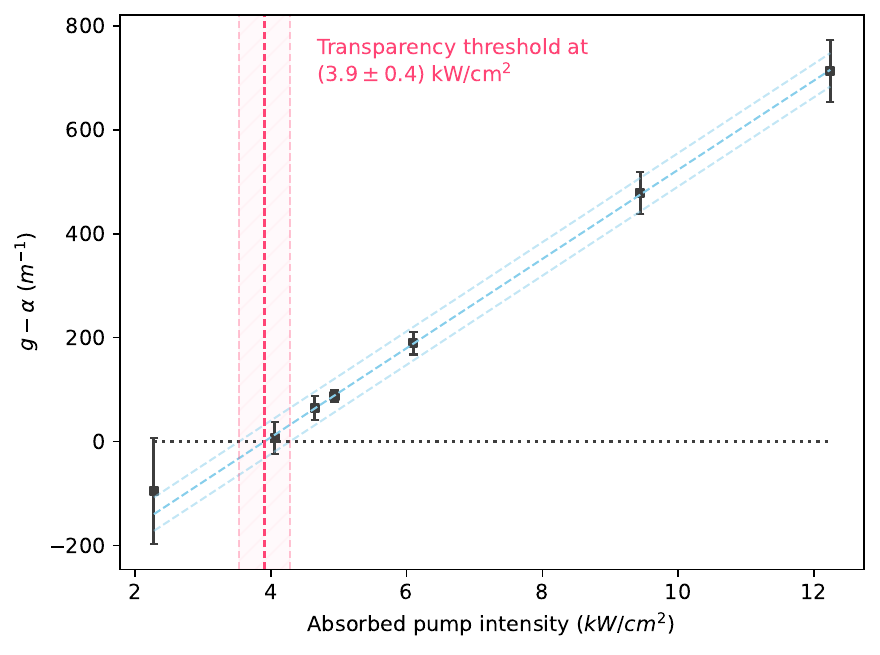}
\caption{The net gain coefficients inferred from the fits to the VSL curves, plotted against the pump intensity. The crossing with the zero-line corresponds to the transparency threshold predicted by the crude model.}
\label{fig:VSL3}
\end{figure}

Typically, for a given VSL curve a gain coefficient is obtained by fitting the crude model to the curve. However, as discussed in the main text, this model has multiple shortcomings that limit its applicability to experimental data. The crude model is a steady-state limit of our rate-equation model, neglects gain saturation and hence the coupling of counter-propagating signals, assumes single-wavelength emission and neglects the two-dimensional nature of the excitation stripe. Of these drawbacks, two have been discussed in the literature: the influence of gain saturation and the two-dimensional nature of the excitation stripe \cite{DalNegro2004,alvaradoleanos_optical_2021}. The authors also discuss how a correct data analysis can be carried out nonetheless, by carefully avoiding pitfalls arising from the inadequacies of the crude model.

Here, we attempt to avoid the pitfalls discussed in the literature by fitting the crude model to VSL data only in the appropriate range, as shown in Supplementary Fig. \ref{fig:VSL2}. First, the crude model fails for short stripe lengths (and hence low aspect ratios), where the shape of the VSL curve can be heavily influenced by the solid angle in the source term. This is relevant below and around transparency, where the relative weight of the PL term compared to the stimulated emission term is high, and the shape of the VSL curve is characterized by the $\arctan()$-dependence in Eq. \eqref{eq:solid}. This dependence can be seen on the VSL curves at the lowest four pump intensities in Supplementary Fig. \ref{fig:VSL2}. For small stripe lengths of up to 3-\SI{3.5}{mm} (corresponding to an aspect ratio of 60-70), the curvature is negative, which is characteristic for the $\arctan()$. Although the crude model would falsely identify this behavior as negative net gain, curves 2-4 clearly display a positive curvature at higher stripe lengths, which conclusively proves a positive net gain, despite the negative curvature at low stripe lengths. Consequently, the negative curvature is attributed to the $\arctan()$-dependency. 

At high gains, the PL term is negligible compared to stimulated emission. This can be seen for the curves at the three highest pump intensities, where the $\arctan()$-dependency is less pronounced. In those cases, we expanded the fit range to stripe lengths down to \SI{1}{mm}.

Second, the crude model fails to predict gain saturation, which is why the saturated regime has to be excluded from the fit. This is much more straightforward and only relevant for the curves at the two highest pump intensities, where the onset of gain saturation becomes visible.

In the selected ranges, the crude model fits the data very well (see Supplementary Fig. \ref{fig:VSL2}). For each pump intensity, the fit yields the net gain $g_\mathrm{net} = g - \alpha$ at approximately the ASE wavelength. The inferred net gains are plotted against the absorbed pump power density in Supplementary Fig. \ref{fig:VSL3}. As expected below gain saturation, they increase linearly. From the zero-crossing, a transparency threshold of \SI{3.9(0.4)}{kW/cm^2} is inferred. 

\subsection{VSL method with dynamic model -- inferring the ESA cross section}

However, in the following we demonstrate that, even though the crude model fits the VSL curves remarkably well, the resulting threshold still overestimates the transparency threshold. This is because the transparency threshold is defined as the pump fluence/intensity for which the spectral maximum of the gain coefficient is zero at one single moment during a pump pulse, at the gain maximum and at one single position in the stripe (which is less important, since gain saturation occurs only above threshold). Only at this global maximum the stripe is transparent and at all other moments and wavelengths, the signal is still dominated by losses.

This means that during a pump pulse, the net gain is below transparency at all moments except for one single moment, when it is at transparency. Since the detector of the spectrometer performs a temporal integration, the average gain is below transparency. Equation (2) in the main text has three distinct regimes: when $g<\alpha$, light originates mostly from PL due to the fluorescence term and the medium is dominated by losses. When $g>\alpha$ the ASE intensity increases exponentially along the stripe, as given by the exponential term in Eq. (2) in the main text. In the limit $g=\alpha$, the intensity increases linearly with $z$, as $F(\lambda)z$.
While the crude model predicts a linear VSL curve at transparency, a VSL curve under pulsed excitation will always be sub-linear at transparency.

Also, the broad-band nature of the emitter contributes to the curve being sub-linear. Since all wavelengths compete for gain, the gain is shared among all wavelengths. Due to this competition, the maximum gain of a broad-band emitter is always lower than that of a single-wavelength emitter, which further contributes to the VSL curve being sub-linear.

Our dynamic TW model does not have the drawbacks of the crude model, and fitting simulated and measured VSL curves should provide a much more physically grounded threshold value. It captures the photophysical processes and is based on either measured or reasonably estimated photophysical and geometrical parameters.

However, a simplified photophysical approach, where the the medium is modeled as a 4-level system, is too simple to quantitatively predict the correct transparency threshold and yield a good fit of simulated and measured VPI or VSL curves. The accurate photophysical modeling of the F8$_{0.9}$BT$_{0.1}$ film however is not our goal here, even though the photophysics of polyfluorene conjugated polymers is rather well understood \cite{Barker2015, Wang2021}.

Instead of including all known phenomena (exciton-exciton and exciton-polaron annihilation, excited state absorption etc.) in a set of rate equations, we instead chose to adopt the minimal number of adjustable parameters that are necessary to keep a good insight into the physics. Here we needed only one single adjustable parameter to obtain a good agreement of all experimental curves, namely the singlet-singlet excited-state absorption (ESA) cross section $\sigma_\mathrm{ESA}$ accounting for absorption from $S_1$ to higher-lying $S_n$ states. ESA has been established as a significant process in polyfluorene derivatives \cite{Barker2015}; furthermore it was highlighted earlier by Efthimiopoulos and Garside \cite{efthimiopoulos_amplification_1981} as a key parameter to obtain a good match between experimental and theoretical ASE curves in organic Rhodamine 6G/ethanol dye amplifiers.

\begin{figure}[t]
\centering
\includegraphics[width=0.6\textwidth]{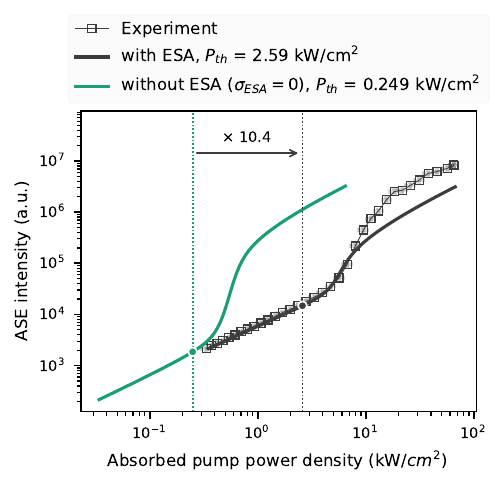}
\caption{Simulated ASE intensity vs. pump intensity with and without ESA losses at optimal $\sigma_\mathrm{ESA}$ compared to experimentally recorded data at a stripe length of \SI{8.9}{mm}.}
\label{fig:no_ESA}
\end{figure}

We matched simulated and measured VSL curves by adjusting $\sigma_\mathrm{ESA}$, the
only free parameter of the model. The complete set of parameters is shown in Supplementary Table \ref{tab:code_params_VSL_sim}. We chose 15 values ranging from
\SI{1.202E-20}{m^2} to \SI{1.335E-20}{m^2}, which produce transparency thresholds
from \SI{1.6}{kW/cm^2} to \SI{4.1}{kW/cm^2} in terms of absorbed power density. Because the measured
intensities are in arbitrary units, only the shapes of the curves and their ratios
to one another carry information. We therefore multiplied all simulated curves by a
single scaling factor $s$, refitted for each value of $\sigma_\mathrm{ESA}$. A single
factor, rather than one per curve, preserves the relative brightness of curves at different pump levels between each other, which is precisely what we want to test with the fit.

We determined $s$ by minimizing
$\Delta(s) =\sum_k [\ln(s I_{\mathrm{sim},k}) - \ln I_{\mathrm{exp},k}]^2$ (where $I_{\mathrm{sim},k}$ is the simulated and  $I_{\mathrm{exp},k}$ the measured signal and $k$ goes over the eight curves at different pump intensities). The minimum $\Delta(s_\mathrm{min})$ is given by the closed-form solution $\ln s_\mathrm{min} = \langle \ln I_\mathrm{exp} - \ln I_\mathrm{sim}\rangle$,
the geometric mean of the pointwise ratios. The logarithm is essential because the
measured signals span more than two decades. Through the logarithm, every point enters the fit with its \emph{relative}
deviation. A linear least squares would instead weight each point by its absolute
residual, so the same relative error on the brightest curve would
count more than on the weakest, and the fit would be determined by
the highest-intensity curves alone.

\begin{figure}[!ht]
\centering
\includegraphics[width=0.9\textwidth]{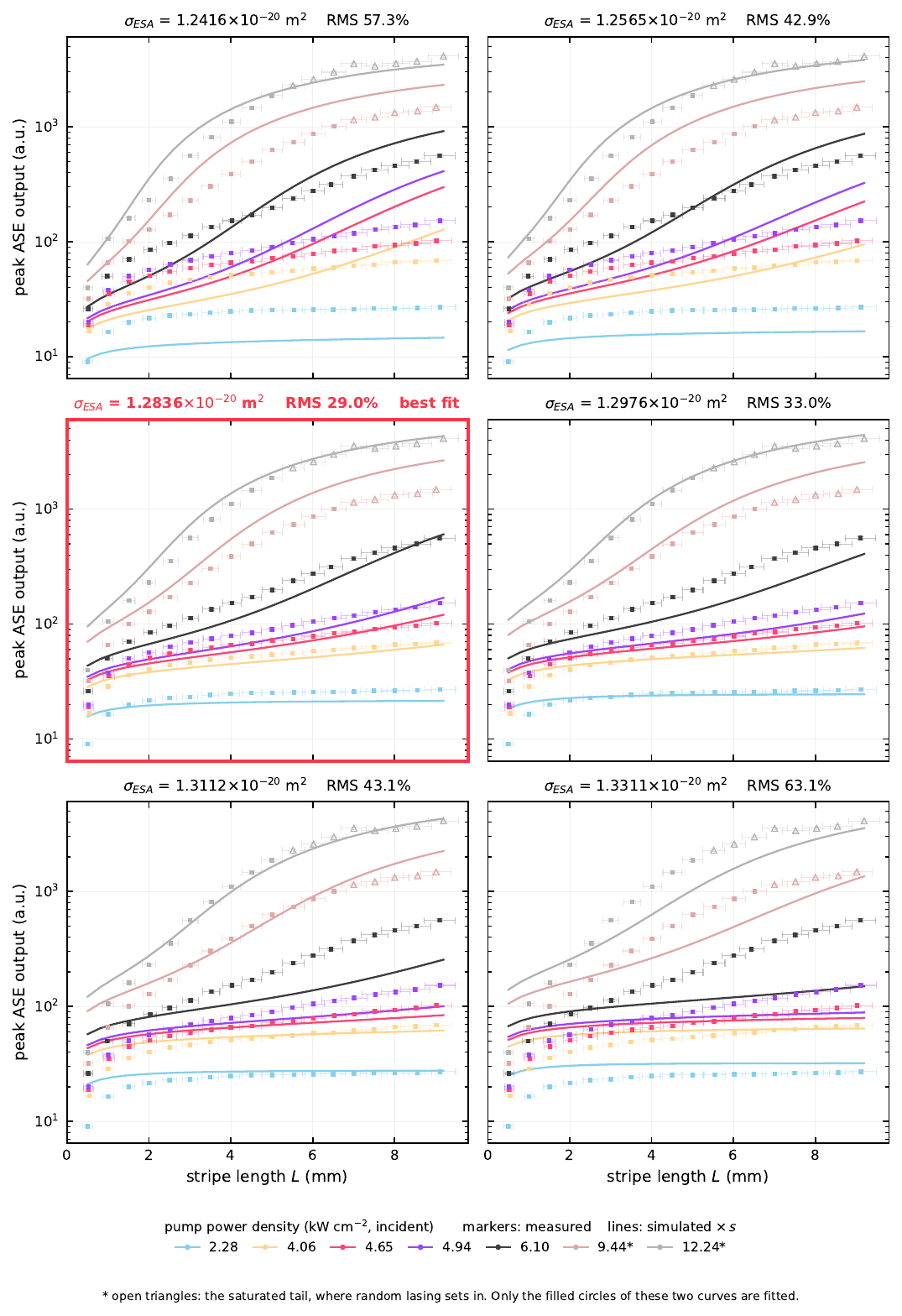}
\caption{Experimentally recorded VSL curves (ASE intensity at spectral maximum vs. stripe length, each curve corresponding to a different pump intensity) compared to simulated VSL curves at different values of $\sigma_\mathrm{ESA}$. The best-fitting curves are highlighted in red.}
\label{fig:VSL4}
\end{figure}

Supplementary Fig. \ref{fig:VSL4} shows six exemplary simulated curves compared to the measured ones in log-scale. The signal variations at long stripe lengths of the curves at the two highest pump intensities (shown as triangles in Supplementary Fig. \ref{fig:VSL4}) are due to the onset of random lasing. Although their influence on the fit turned out to be negligible, we excluded them from the fit. 

For $\sigma_\mathrm{ESA}=$\SI{1.2836E-20}{m^2} the fit was best with an average $\Delta(s_\mathrm{min})$ of 29.0\%. Supplementary Fig. \ref{fig:VSL4} shows $\Delta(s_\mathrm{min})$ as a function of $\sigma_\mathrm{ESA}$. We fitted a parabola to the minimum of the curve, of which the vertex yields the optimal fit for the ESA cross section of \SI{1.2836E-20}{m^2}. This yields a transparency threshold of \SI{2.5(0.4)}{kW/cm^2} or \SI{7.6(1.3)}{\micro J/cm^2} in terms of an absorbed power/energy density. The transparency threshold obtained with the crude model exceeds this value by a factor of 1.56, which is coherent with our expectations. Without ESA losses, our model predicts a transparency threshold that is 10.4-times lower than at the optimal $\sigma_\mathrm{ESA}$ (Supplementary Fig. \ref{fig:no_ESA}). This highlights the critical role of active losses for the lasing capability of non-epitaxial semiconductor thin films.

A value of $\Delta(s_\mathrm{min})=0.29$ at the best-fitting $\sigma_\mathrm{ESA}$ is not a quantitative reproduction of the data, but the level
of agreement is nonetheless notable, for three reasons.

First, it is reached with a single adjustable physical parameter. Only
$\sigma_\mathrm{ESA}$ is varied; the global factor $s$ converts the arbitrary units of
the measurement and carries no physical content, and every other quantity entering the
model (the waveguide loss, the confinement factor, the stripe geometry, the emission
and absorption spectra) is fixed by independent measurement or reasonable estimation.

Second, the deviation is a relative one and is distributed over the whole data set. The
113 fitted points span a factor of \num{18} in stripe length, a factor of \num{5.4} in
pump power density, and more than two orders of magnitude in ASE signal; the simulation
follows the measurement to within roughly \SI{30}{\percent} across all of them, rather
than reproducing the high-intensity curves at the expense of the weak ones. Part of the
residual can be attributed to experimental scatter.

Third, the model is deliberately minimal: one-dimensional, with a single excited state, a
wavelength-independent excited-state absorption cross section, and no description of
random lasing. That such a model reproduces an entire family of variable-stripe-length
curves to within \SI{30}{\percent} supports the physical picture underlying it, rather
than merely demonstrating that a curve can be fitted.

\begin{figure}[!ht]
\centering
\includegraphics[width=0.8\textwidth]{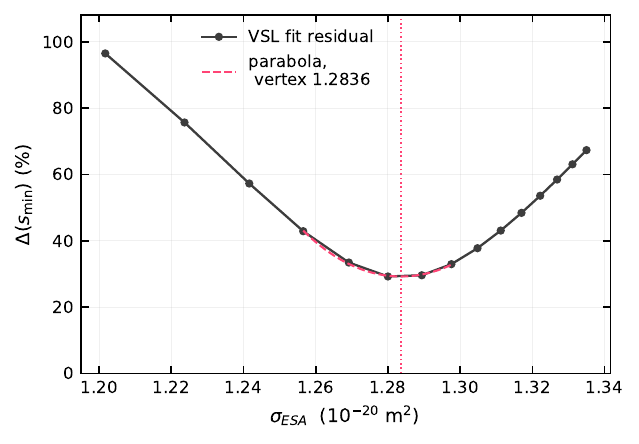}
\caption{RMS deviation between logarithms of simulated and measured VSL curves, after rescaling with optimal scale factor $s_\mathrm{min}$.}
\label{fig:VSL5}
\end{figure}

\clearpage

\section{Dependence of the ASE spectral width curve on the stripe width}

At constant pump intensity in the PL regime, the experimentally recorded plots in Fig. 6b of the main text show spectral narrowing with increasing stripe aspect ratio. The reasons are spontaneous emission and reabsorption.

First, the blue wing of the edge-emitted PL spectrum is reabsorbed, which reduces the FWHM. This is less pronounced in wide stripes where PL can reach the detector using shorter oblique paths with less reabsorption. This is shown on experimentally recorded spectra in Supplementary Fig. \ref{fig:widths_spectra}, and not captured by the simulation. 

Second, stimulated emission narrows the spectrum already below threshold. At high aspect ratios, the relative contribution of long paths to the signal is higher than at low aspect ratios, yielding a higher fraction of the signal that has already been narrowed by stimulated emission. 

\begin{figure}[!ht]
\centering
\includegraphics[width=0.85\textwidth]{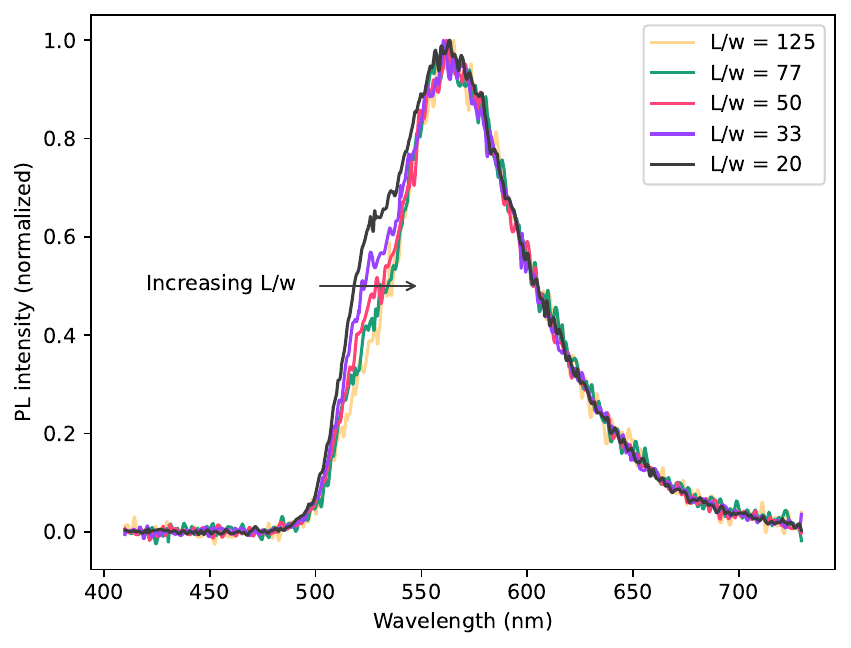}
\caption{Experimental spectra of the ASE signal in our F8$_{0.9}$BT$_{0.1}$ film corresponding to a pump irradiance of \SI{0.4}{kW/cm^2} on each FWHM curve shown in Fig. 7, showing spectral narrowing upon increasing the aspect ratio $L/w$.}
\label{fig:widths_spectra}
\end{figure}

\clearpage

\section{Measurement of the dielectric constant of F8\texorpdfstring{$_{0.9}$}{0.9}BT\texorpdfstring{$_{0.1}$}{0.1} by ellipsometry}

Variable Angle Spectroscopic Ellipsometry (VASE) has been performed in order to determine the optical indices ($n(\lambda)$ and $k(\lambda)$) of a F8$_{0.9}$BT$_{0.1}$ conjugated-polymer film. To ensure high reflection coefficients at the substrate/organic layer interface, the VASE measurement was performed on F8$_{0.9}$BT$_{0.1}$ layers coated onto a Si substrate. We used a Semilab rotating compensator ellipsometer (RCE) with a micro-spot which focuses the beam on the sample. The beam diameter is around 100~\textmu m. Data were measured for wavelengths ranging between 300~nm to 965~nm at three different incident angles ($65^\circ$, $70^\circ$ and $75^\circ$).

The dielectric functions of F8$_{0.9}$BT$_{0.1}$ films have been fitted with a sum of a Cauchy law and four Lorentzian oscillators which are suitable to describe strong electron--phonon coupling in $\pi$-conjugated molecules. The monocrystalline Si substrate was supposed to be covered by a native silicon oxide. The Ellipsometry Analysis (SEA) software from the Semilab company was used to fit the VASE measurements and to extract the dielectric functions ($\varepsilon(\lambda) = \left[n(\lambda) + i\,k(\lambda)\right]^2$) of the material. This software allows minimizing the mean squared error (MSE) between the measured and the calculated ellipsometric spectra of $\tan(\Psi)$ and $\cos(\Delta)$ thanks to a Levenberg--Marquardt algorithm. Good agreement between the measurements and the calculations was obtained for all incident angles, which indicates that the dispersion models are robust and appropriately fit the data (see Supplementary Figure~\ref{fig:ellipsometry1}). The obtained RMSE from the fits over the whole spectral range and for all incident angles of 4.96 has been obtained. A native oxide thickness of 4~nm and a F8$_{0.9}$BT$_{0.1}$ film thickness of 329~nm have been obtained. The optical indices of the F8$_{0.9}$BT$_{0.1}$ films extracted from the ellipsometric data are given in Supplementary Figure~\ref{fig:ellipsometry2}.

\begin{figure}[ht]
\centering
\includegraphics[width=\linewidth]{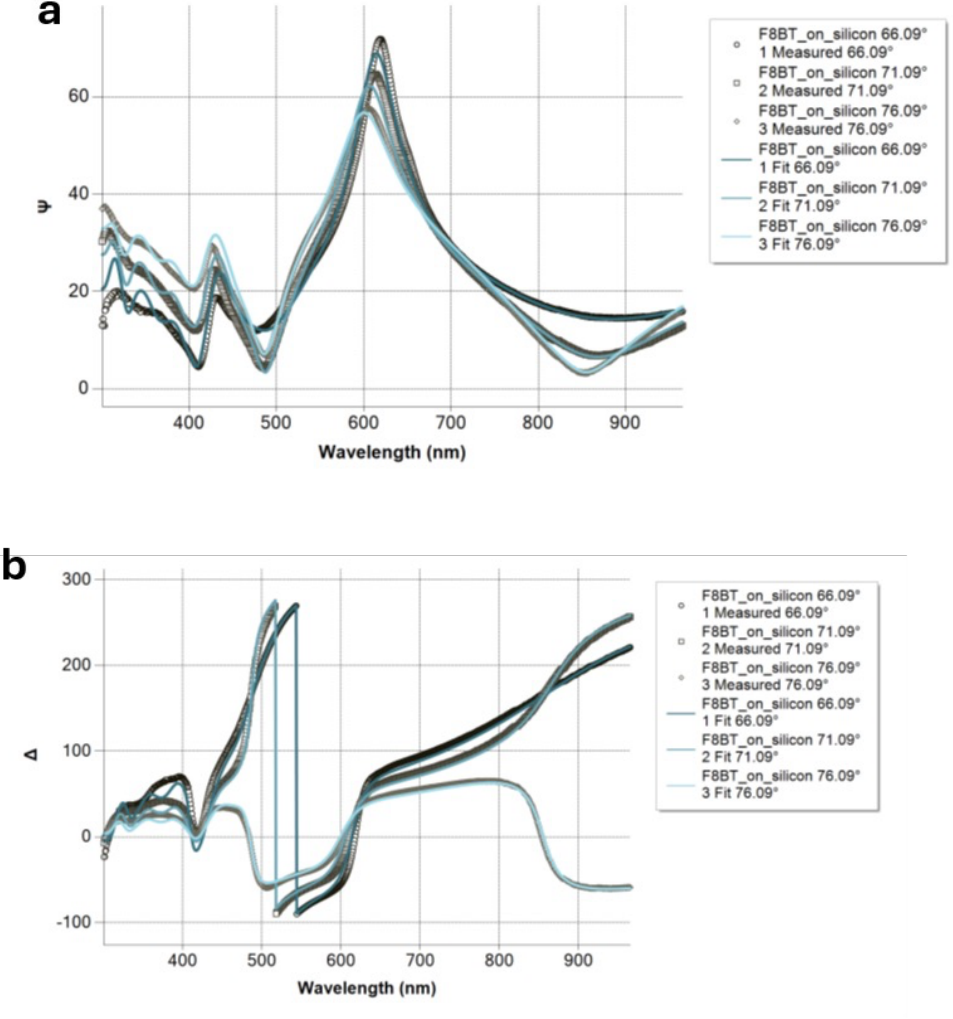}
\caption{Comparison between the measured and the calculated ellipsometric spectra of $\tan(\Psi)$ and $\cos (\Delta)$ for the a F8$_{0.9}$BT$_{0.1}$ film.}
\label{fig:ellipsometry1}
\end{figure}

\begin{figure}[t]
\centering
\includegraphics[width=0.65\linewidth]{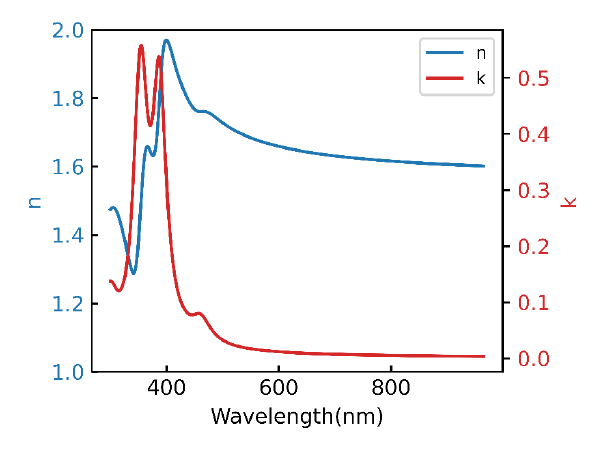}
\caption{Optical indices ($n(\lambda)$ and $k(\lambda)$) of the F8$_{0.9}$BT$_{0.1}$ film extracted from the ellipsometric measurements.}
\label{fig:ellipsometry2}
\end{figure}

\clearpage

\section{ASE on a BSBCz neat film}

\subsection{Random lasing}

High-resolution ASE spectra of the F8$_{0.9}$BT$_{0.1}$ film at a high-aspect-ratio stripe ($L = \SI{9.1}{mm}$ and $w = \SI{80}{\micro\metre}$) and at a pump fluence of \SI{90}{kW/cm^2}, that is for relatively high pump intensities, reveal significant random lasing peaks (see left side of Supplementary Fig.~\ref{fig:OMI_vs_BSBCz_rl}).

Random lasing occurring in conjugated polymers even in the absence of intentionally-added scatterers had already been reported in the earliest studies of conjugated polymer lasing \cite{Frolov2000}. Random lasing peaks emerge in virtue of scattering by defects or index fluctuations occurring within the film that can form coherent feedback in presence of the very high gain provided by a neat film of the conjugated polymer. Random lasing adds some spectral filtering and redistribution within the ASE spectrum, and becomes visible only with high-enough spectral resolution (not standard for ASE measurements where usually spectral narrowing due to ASE occurs in very broadband gain materials) and if the number of random resonators is sufficiently small, otherwise the averaging of multiple RL modes yields the usual smooth ASE spectrum. 

In order to rule out any possible contribution of random lasing to conclusions of our study on ASE, as well as to show that the numerical model is not only restricted to reproduce the experimental results of a unique conjugated polymer, we repeated the experiments and modeling for a thin-film of the small-molecular organic semiconductor BSBCz. We excited the film with a long and narrow stripe ($L = \SI{1}{cm}$ and $w = \SI{80}{\micro\metre}$) at the maximum available pump power density of \SI{170}{kW/cm^2} (see right side of Supplementary Fig.~\ref{fig:OMI_vs_BSBCz_rl}). 

\begin{figure}[!ht]
\centering
\includegraphics[width=\linewidth]{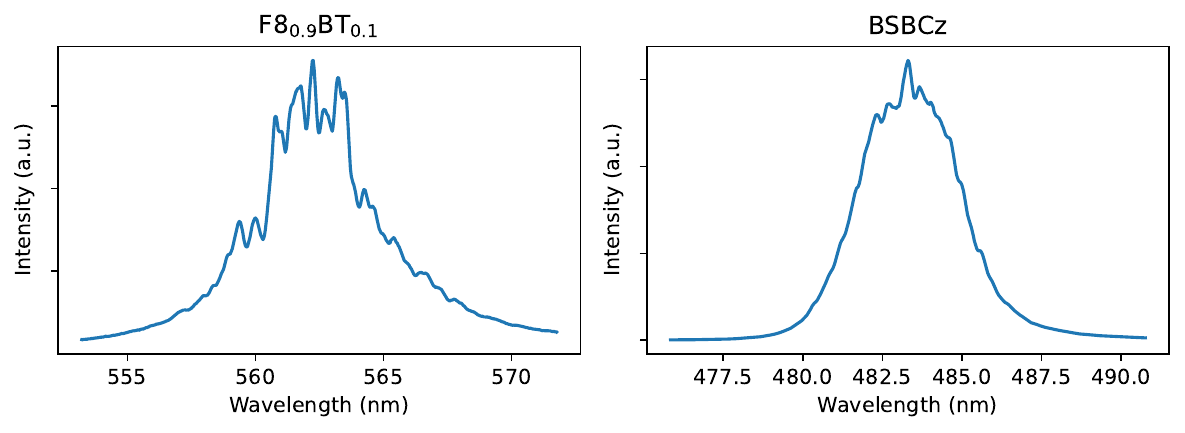}
\caption{Random lasing spectra of the F8$_{0.9}$BT$_{0.1}$ and BSBCz neat films, recorded with a high resolution spectrometer (Hamamatsu PMA-50, wavelength resolution: $<\SI{0.1}{nm}$) at 2400 lines/mm, at a pump power density of \SI{90}{kW/cm^2} ($\SI{80}{\micro J/cm^2}$) and $\SI{170}{kW/cm^2}$ ($\SI{150}{\micro J/cm^2}$), respectively.}
\label{fig:OMI_vs_BSBCz_rl}
\end{figure}

No significant random lasing peaks were observed. Only weak signatures of random lasing can be discerned near the spectral maximum, and these are considerably less pronounced than in F8$_{0.9}$BT$_{0.1}$ despite the higher pump intensity used to acquire the spectrum. This means that, while both films have very similar transparency thresholds (as discussed in Supplementary Fig.~\ref{fig:GF_final_BSBCz} and in the main text), random lasing in our BSBCz film appears at much higher pump intensities. Therefore, the random-lasing threshold (reached when the material gain equals the effective losses of the random resonators formed by multiple scattering) is higher than the ASE transparency condition, where the gain just balances the local waveguide propagation losses. Around the transparency threshold and for a significant pump intensity/fluence range above, the signal therefore corresponds to true ASE, \textit{i.e.}\ amplified PL in the absence of a resonator. Therefore, the non-linear amplification in VPI curves from which pseudo-thresholds are typically inferred is truly related to ASE and not random lasing.

\subsection{Measurement of the waveguide loss coefficient \texorpdfstring{$\alpha$}{α}}
\label{sec:SES_BSBcZ}

We measured the modal waveguide loss coefficient in BSBCz with the SES method analogously to the measurement on the F8$_{0.9}$BT$_{0.1}$ film. The resulting attenuation of the spectra and the fit of Beer--Lambert's law are shown in Supplementary Fig.~\ref{fig:BSBCz_SES}. We determined a loss coefficient of \SI{1044(53)}{m^{-1}}.

\begin{figure}[H]
\centering
\includegraphics[width=\linewidth]{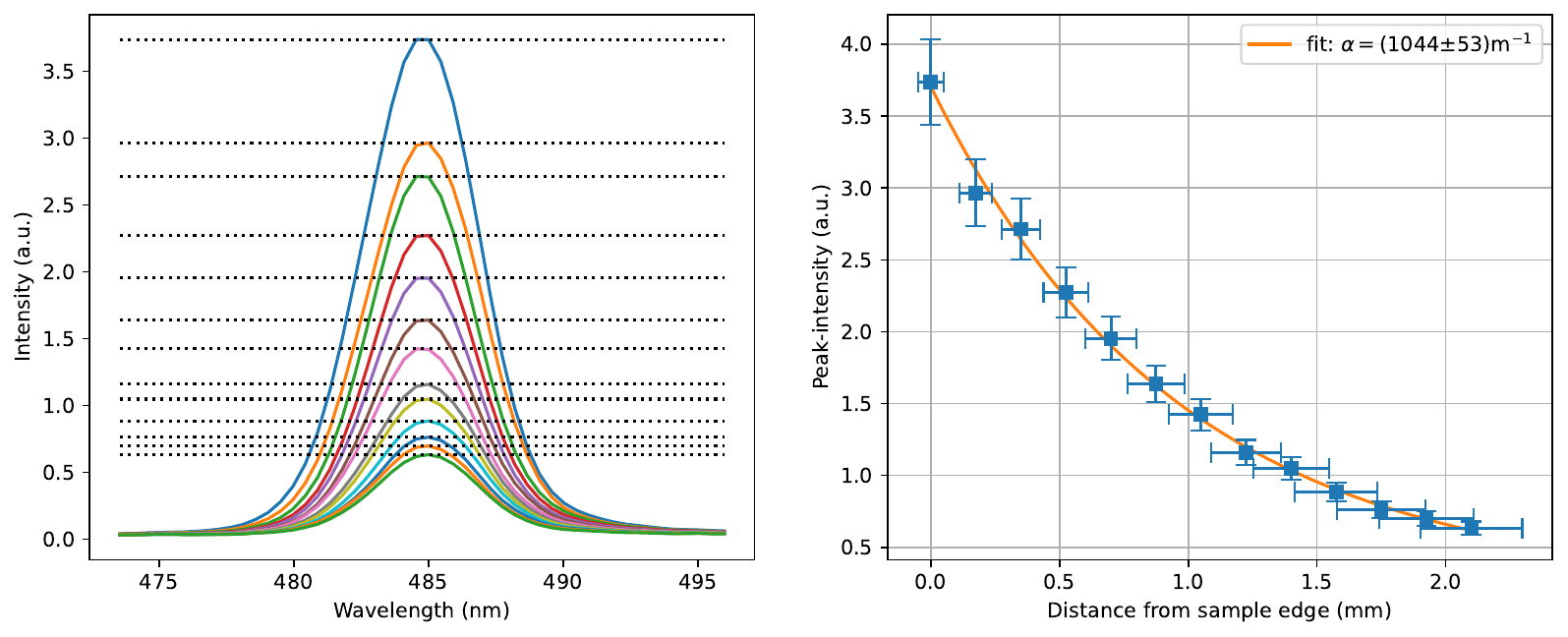}
\caption{Measurement of the waveguide loss coefficient of the BSBCz neat film with the SES method. \textbf{Left:} Raw spectra for increasing distance between stripe and sample edge. \textbf{Right:} The resulting attenuation of the maximum of the ASE spectrum exiting the stripe and traveling through the unpumped part of the thin film corresponds to Beer--Lambert's law which is fitted to the data (in addition to a constant background). From the fit, the waveguide loss coefficient is inferred.}
\label{fig:BSBCz_SES}
\end{figure}

\clearpage

\subsection{Dependence of the VPI curves on \texorpdfstring{$\alpha L$}{αL}}

We varied the stripe length from 0.56 to \SI{10.4}{mm} (full set of stripe lengths and resulting values of $\alpha L$ shown in Supplementary Table~\ref{tab:VPI_parameters_BSBCz}). Resulting curves of the integrated ASE intensity plotted against the absorbed pump fluence are shown in Fig.~5a of the main text. We extracted thresholds by extrapolation of two linear fits to the PL and ASE regimes, as done previously for the F8$_{0.9}$BT$_{0.1}$ film.

Figure 5c of the main text shows FWHM curves for the values of $\alpha L$ specified in Supplementary Table~\ref{tab:VPI_parameters_BSBCz}. The FWHM decrease in FWHM follows the same trend as on the F8$_{0.9}$BT$_{0.1}$ film. The fluctuations in FWHM at low pump intensities is due to experimental detector noise, since a much more compact and therefore less sensitive spectrometer was used for this part of the study.

\begin{table}[!ht]
\centering
\caption{Values of $\alpha L$ and corresponding stripe lengths of the VPI curves shown in Figs.~5a and 5c of the main text.}
\label{tab:VPI_parameters_BSBCz}
\begin{tabularx}{\linewidth}{|Y | Y|}
\hline
$\alpha L$ & Stripe length $L$ (mm) \\ [0.5ex]
 \hline\hline
0.58 & 0.56 \\
\hline
1.04 & 0.99 \\
\hline
1.46 & 1.40 \\
\hline
2.3 & 2.20 \\
\hline
3.52 & 3.37 \\
\hline
5.14 & 4.92 \\
\hline
6.94 & 6.65 \\
\hline
10.9 & 10.4  \\
\hline
\end{tabularx}
\end{table}

\clearpage

\subsection{Fitting the PL spectrum of BSBCz}
\label{sec:PL_fit_BSBCz}

The ASE simulations do not use the measured photoluminescence (PL) spectrum of the BSBCz
neat film directly, since noise in the measured spectrum would be amplified by the gain term.
Instead, the spectrum is represented by an analytical fit. The measured spectrum (recorded
from 350 to 800\,nm in 1\,nm steps) was normalised to its maximum and fitted in the range
400--680\,nm with a sum of two skew-normal (skewed Gaussian) functions,
\begin{equation}
  E(\lambda) = \sum_{i=1}^{2} A_i
  \exp\!\left[-\frac{(\lambda-\mu_i)^2}{2\sigma_i^2}\right]
  \left\{1+\operatorname{erf}\!\left[b_i\,(\lambda-\mu_i)\right]\right\},
  \label{eq:PL_fit}
\end{equation}
where $A_i$ is the amplitude, $\mu_i$ the centre, $\sigma_i$ the width and $b_i$ the skewness
parameter of component $i$. Since $1+\operatorname{erf}(x)\geq 0$ and both fitted amplitudes are
positive, $E(\lambda)$ is non-negative at all wavelengths. The two components are a
phenomenological description of the line shape and are not assigned to individual vibronic
transitions.

The measured spectrum shows a small dip of about 3\,\% near 472\,nm, at the top of the
emission band, which we attribute to the measurement setup. The data points between 468 and
479\,nm were therefore excluded from the fit, so that the fit describes a smooth emission
maximum. The parameters were obtained by non-linear least-squares minimisation over the remaining 269
data points. They are listed in Table~\ref{tab:PL_fit}.

The fit reproduces the measured spectrum with a root-mean-square deviation of 0.0053 and a
maximum deviation of 0.015 (relative to the normalised maximum) over the fitted points
($R^2 = 0.9997$). The fitted spectrum peaks at 471.9\,nm and has a full width at half maximum
of 77.2\,nm (445.2--522.4\,nm). For the simulations, $E(\lambda)$ is normalised to unit area,
$\int E(\lambda)\,\mathrm{d}\lambda = 1$, before the stimulated-emission cross section is
calculated from it.

\begin{figure}[t]
  \centering
  \includegraphics[width=0.7\linewidth]{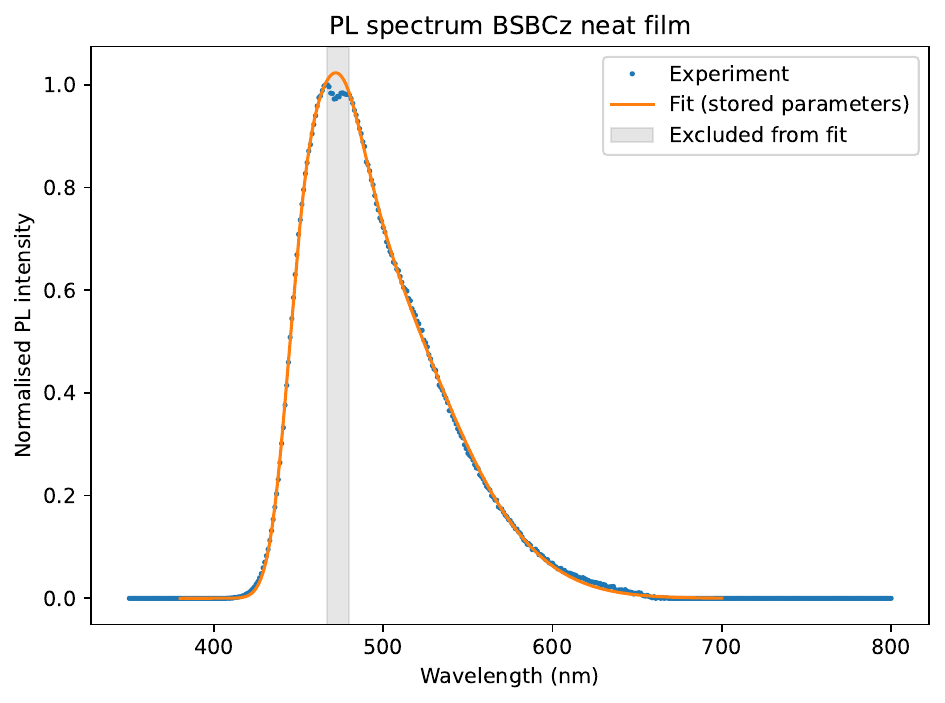}
  \caption{Measured PL spectrum of the BSBCz neat film (dots) and analytical fit,
  Eq.~\eqref{eq:PL_fit} (line). The shaded region (468--479\,nm) was excluded from the fit.}
  \label{fig:PL_fit_BSBCz}
\end{figure}

\begin{table}[h]
  \centering
  \caption{Optimal parameters of the PL fit, Eq.~\eqref{eq:PL_fit}, to the BSBCz neat-film
  spectrum normalised to its maximum. Uncertainties are one standard error from the
  covariance matrix of the fit.}
  \label{tab:PL_fit}
  \begin{tabular}{lcc}
    \toprule
    Parameter & Component 1 & Component 2 \\
    \midrule
    $A_i$                        & $0.498 \pm 0.017$   & $0.3952 \pm 0.0031$ \\
    $\mu_i$ (nm)                 & $445.30 \pm 0.36$   & $466.86 \pm 0.70$ \\
    $\sigma_i$ (nm)              & $22.43 \pm 0.33$    & $59.20 \pm 0.30$ \\
    $b_i$ (nm$^{-1}$)            & $0.0655 \pm 0.0015$ & $0.0646 \pm 0.0017$ \\
    \bottomrule
  \end{tabular}
\end{table}

\subsection{Estimation of the transparency threshold by matching simulated and measured ASE curves}

To estimate the transparency threshold of our BSBCz film, we attempted a quantitative reproduction of the experimentally recorded VPI curves shown in Fig. 5a of the main text. The procedure is analogous to the analysis of the data obtained with the VSL method on the F8$_{0.9}$BT$_{0.1}$ film (Supplementary Note \ref{sec:VSL}), where the ESA cross section serves as a single adjustable parameter of our model. 

We adapted our model (described in Supplementary Note \ref{sec:ASE_simulation_details} and \ref{sec:numerical_procedure}) to the BSBCz thin film by including all relevant photophysical parameters, shown in Supplementary Table \ref{tab:BSBCz_parameters}, and we used the same stripe geometries and excitation laser as in the experiment. We used an analytical fit of the PL spectrum to avoid experimental noise that can lead to amplification artifacts. The fit is described in Supplementary Note \ref{sec:PL_fit_BSBCz}. We kept the same assumptions discussed in Supplementary Note \ref{sec:assumptions}. The full set of parameters used for the simulation is shown in Supplementary Table \ref{tab:code_params_BSBCz}. We simulated all eight VPI curves for 13 values of $\sigma_\mathrm{ESA}$ ranging from \SI{0.7578E-20}{m^2} to \SI{1.0484E-20}{m^2}, yielding transparency thresholds in the range of \SI{1.5}{kW/cm^2} to \SI{4.5}{kW/cm^2}.

To fit each simulated curve to its measured counterpiece (which has arbitrary units), we applied a scale factor $s$ to each simulated curve, analogously to the fit procedure in Supplementary Note \ref{sec:VSL}. In contrast to the VSL data however, each of the eight curves in Fig. 5a of the main text was recorded at a different position on the thin film to avoid photodegradation, which is a known issue in BSBCz neat films \cite{Oyama2020Design}. Since the optical collection efficiency is very sensitive to the micro-structure of the stripe facet where ASE is coupled out into free space, ASE signals at different stripe positions are not comparable with each other. Therefore, the optimal value of $s$ is different for each curve.

The optimal value of $s$ was determined by minimizing the rms deviation between the logarithms of experimental and simulated points $\Delta(s) =\sum_k [\ln(s I_{\mathrm{sim},k}) - \ln I_{\mathrm{exp},k}]^2$ (where $I_{\mathrm{sim},k}$ is the simulated and  $I_{\mathrm{exp},k}$ the measured signal and $k$ goes over the eight curves at different pump intensities). The minimum $\Delta(s_\mathrm{min})$ is given by the closed-form solution $\ln s_\mathrm{min} = \langle \ln I_\mathrm{exp} - \ln I_\mathrm{sim}\rangle$. Using a log scale avoids that the rms deviation is disproportionally weighted by points at high intensity.

\begin{figure}[h]
\centering
\includegraphics[width=\linewidth]{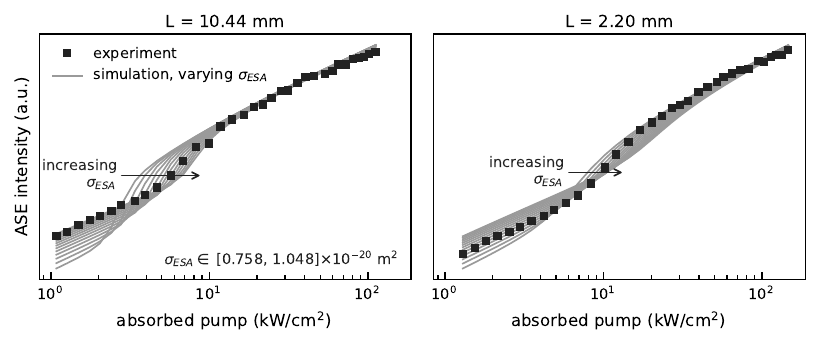}
\caption{\textbf{Simulated and experimentally recorded ASE intensity vs. pump intensity at two different stripe lengths.} The simulation was carried out for varying values of $\sigma_\mathrm{ESA}$, indicated by the arrows.}
\label{fig:BSBCz_fits}
\end{figure}

Supplementary Fig. \ref{fig:BSBCz_fits} shows two exemplary sets of simulated VPI curves with varying $\sigma_\mathrm{ESA}$ compared to measured ones. Curves for all thirteen values of $\sigma_\mathrm{ESA}$ at optimal $s$ are shown. $\Delta(s_\mathrm{min})$ is plotted against $\sigma_\mathrm{ESA}$ and the corresponding value of the transparency threshold in Supplementary Fig. \ref{fig:BSBCz_misfit}. The curve is convex and has a clear minimum. We fitted a parabola to this minimum, of which the vertex at $\sigma_\mathrm{ESA}=$ \SI{0.9566E-20}{m^2} has the lowest $\Delta(s_\mathrm{min})$, yielding the optimal value of $\sigma_\mathrm{ESA}$. 

VPI curves simulated with the optimal value of $\sigma_\mathrm{ESA}$ are shown in figure 5a of the main text. In contrast to the intensity curves of the F8$_{0.9}$BT$_{0.1}$ film (Fig. 4a of the main text), we did not normalize each simulated curve to match the value of its first point with that of the experimental counterpiece, but instead kept the relative position along the y-axis given by the optimal value of $s$. At optimal $\sigma_\mathrm{ESA}$, the transparency threshold is \SI{2.76(50)}{kW/cm^2}, or \SI{2.48(50)}{\micro J/cm^2}, in terms of an absorbed power/energy density.

The simulated compared to the measured FWHM for different values of $\alpha L$ is shown in Fig. 5c of the main text. While the simulated curves do not reproduce the experimental FWHM in the ASE regime of around \SI{5}{nm}, the simulation otherwise reproduces the experimental points fairly well. 

With a total rms deviation of 21\% of the intensity curves shown in Fig. 5a of the main text, this is not a quantitative reproduction of the experimental data. However, the level of agreement is nonetheless notable for exactly the same arguments discussed in Supplementary Note \ref{sec:VSL}, to which we refer.

\begin{figure}[h]
\centering
\includegraphics[width=0.75\linewidth]{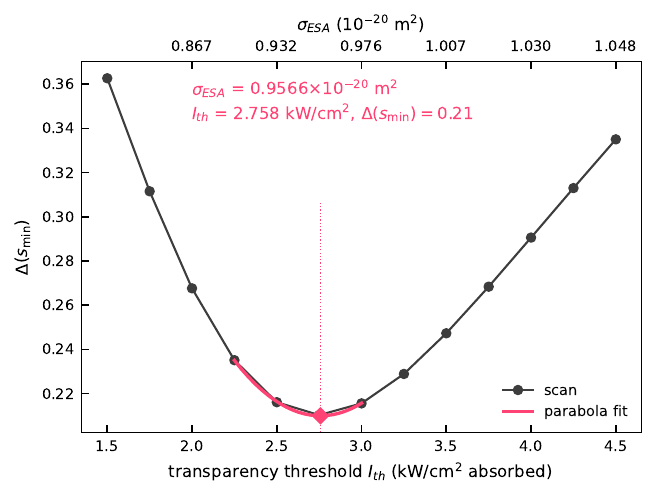}
\caption{The root-mean-square deviation of the logarithms of the simulated curves at different values of $\sigma_\mathrm{ESA}$ vs. the experimentally recorded intensity curves from Fig. 5a of the main text.}
\label{fig:BSBCz_misfit}
\end{figure}

\clearpage

\subsection{BSBCz threshold correction due to overestimations}

\begin{figure}[H]
\centering
\includegraphics[width=\linewidth]{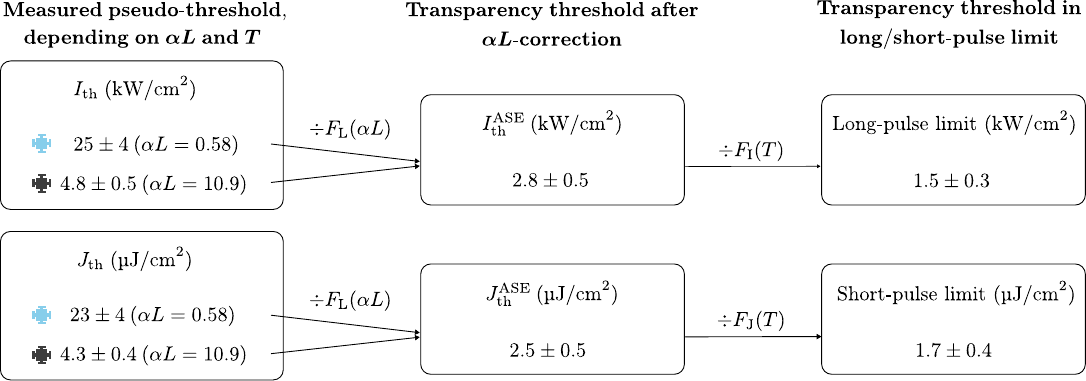}
\caption{\textbf{Corrections of ASE thresholds measured in BSBCz.} Exemplary uncorrected pseudo-thresholds extracted from Fig. 5a of the main text are corrected for the $\alpha L$ overestimation via the factor $\eta_{\mathrm{L}} = 1/F_{\mathrm{L}}$ discussed in the main text and for the overestimation due to finite pulse duration $\eta_{\mathrm{I(J)}} = 1/F_{\mathrm{I(J)}}$. The Long-Pulse intensity and Short-Pulse fluence are the intrinsic ASE (transparency) thresholds of the neat film, as they are independent of both stripe geometry and pump pulse duration.}
\label{fig:GF_final_BSBCz}
\end{figure}

Supplementary Fig.~\ref{fig:GF_final_BSBCz} displays the calculated ASE thresholds of the BSBCz neat film before and after correction by the $\alpha L$-dependent $F_{\mathrm{L}}$ overestimation factor and by the pulse duration correction factors $F_{\mathrm{I}}$ or $F_{\mathrm{J}}$, for the lowest and highest values of $\alpha L = 0.58$ and 10.9 respectively.

We fitted the experimentally measured $\alpha L$-dependent thresholds to the theoretically predicted overestimation factor shown in Fig. 5d of the main text, where the theoretically predicted pseudo-thresholds of our F8$_{0.9}$BT$_{0.1}$ film appeared normalized to the transparency threshold. Because of a fast photodegradation, the transparency threshold of the neat BSBCz film could not be measured with the technique described in Supplementary Note \ref{sec:VSL} that requires a large set of data. The transparency threshold was then determined from the normalization factor, which acts as the unique adjustable fit parameter. The correction due to the pulse-duration overestimation was done according to Eq. (4) and (5) in the main text, with the PL lifetime of BSBCz of \SI{1.1}{ns} \cite{Karunathilaka2024BSBCz}, set in relation to the pulse duration of \SI{0.9}{ns}.

\clearpage

\section{Simple analytical model for the pump pulse duration}

We detail here the simple analytical model used to predict the dependence of ASE threshold on the pump pulse duration. In the rate equation, the stimulated emission term as well as reabsorption and excited state absorption are neglected, which is a reasonable approximation around the transparency threshold. The equation for the excited state hence takes the form
\begin{equation}
    \frac{dS_1(t)}{dt} = \sigma_{\mathrm{abs}} \frac{I}{h\nu} S_0(t) - \frac{S_1(t)}{\tau}
\end{equation}
where $I$ is the pump intensity in energetic units (for clarity we differ from our previous notation $I_{\mathrm{p}}$ here), $\sigma_{\mathrm{abs}}$ is the absorption cross section at the pump wavelength, $h\nu$ the photon energy and $\tau$ the lifetime of $S_1$. Around the ASE threshold, the excited state density $S_1(t)$ is much smaller than the ground state density $S_0(t)$ and it can be assumed that $S_0(t) \approx N$, where $N$ is the total emitter density. Thus, we replace $S_0(t)$ with $N$:
\begin{equation}
    \frac{dS_1(t)}{dt} = \sigma_{\mathrm{abs}} \frac{I}{h\nu} N - \frac{S_1(t)}{\tau},
    \label{eq:rate_pulse}
\end{equation}
This first-order linear inhomogeneous ordinary differential equation formally describes a first-order linear system under a constant driving force, such as the charging of a capacitor. For the pump profile described above, Eq.~(\ref{eq:rate_pulse}) is solved by
\begin{equation}
    S_1(t) = \sigma_{\mathrm{abs}} \frac{I}{h\nu} N \tau \Big( 1- e^{-t/\tau} \Big).
    \label{eq:temp_pop}
\end{equation}
Upon switching on the pump, the population $S_1$ is therefore described by logistic growth, reaching the steady-state value
\begin{equation}
    S_1^{\infty} = \sigma_{\mathrm{abs}} \frac{I}{h\nu} N \tau.
\end{equation}
If the pump power density $I$ corresponds exactly to the transparency threshold in the Long-Pulse limit $I_{\mathrm{th}}^{\mathrm{LP}}$ then in the limit $t \rightarrow \infty$ the population density reaches the threshold value
\begin{equation}
    S_{\mathrm{th}} = \sigma_{\mathrm{abs}} \frac{I_{\mathrm{th}}^{\mathrm{LP}}}{h\nu} N \tau.
    \label{eq:threshold_pop}
\end{equation}
Upon pumping at a higher intensity, $S_{\mathrm{th}}$ is reached at a finite time $T$, which decreases with $I$. Inversely, when only pumping for a short time, an accordingly higher pump intensity has to be ensured to reach the threshold population density $S_{\mathrm{th}}$. By combining Eq.~(\ref{eq:temp_pop}) and (\ref{eq:threshold_pop}), the threshold population density $S_{\mathrm{th}}$ after pumping for time $T$ can be written as
\begin{align}
    S_1(T) &= S_{\mathrm{th}} \\
    \sigma_{\mathrm{abs}} \frac{I_{\mathrm{th}}(T)}{h\nu} N \tau \Big( 1- e^{-T/\tau} \Big) &= \sigma_{\mathrm{abs}} \frac{I_{\mathrm{th}}^{\mathrm{LP}}}{h\nu} N \tau \\
    I_{\mathrm{th}}(T) \Big( 1- e^{-T/\tau} \Big) &= I_{\mathrm{th}}^{\mathrm{LP}},
    \label{eq:puse_over}
\end{align}
from which the pump power density $I_{\mathrm{th}}(T)$ required, for a square pulse of duration $T$, to reach $S_{\mathrm{th}}$, relative to the Long-Pulse threshold power density $I_{\mathrm{th}}^{\mathrm{LP}}$, can be found as:
\begin{equation}
    \frac{I_{\mathrm{th}}(T)}{I_{\mathrm{th}}^{\mathrm{LP}}} = \frac{1}{1 - e^{-T/\tau}}.
\label{eq:overestimate_kW}
\end{equation}
When the ASE threshold is given as a power density and under pulsed excitation by square pulses, Eq.~(\ref{eq:overestimate_kW}) describes the overestimation of the ASE threshold due to the finite pump pulse duration.

For pulses much shorter than $\tau$, the pump energy density (in J\,m$^{-2}$) in the Short-Pulse limit $J_{\mathrm{th}}^{\mathrm{SP}}$ gives the correct ASE threshold. It is connected to the Long-Pulse Threshold intensity by:
\begin{equation}
    I_{\mathrm{th}}^{\mathrm{LP}} = \frac{J_{\mathrm{th}}^{\mathrm{SP}}}{\tau}.
    \label{eq:short-pulse}
\end{equation}
To derive Eq.~(\ref{eq:short-pulse}) as well as the overestimation factor for the energy density $J_{\mathrm{th}}(T)$ for square pump pulses of finite duration $T$, the pump energy density can be expressed by solving Eq.~(\ref{eq:overestimate_kW}) for $I_{\mathrm{th}}(T)$ and multiplying with the pump pulse duration $T$:
\begin{equation}
    J_{\mathrm{th}}(T) = I_{\mathrm{th}}(T)\times T = \frac{I_{\mathrm{th}}^{\mathrm{LP}}\times T}{1 - e^{-T/\tau}}.
    \label{eq:energy_threshold}
\end{equation}
In the short-pulse limit $T \rightarrow 0$, with l'H\^opital's rule, this converges to the short-pulse threshold
\begin{equation}
    J_{\mathrm{th}}^{\mathrm{SP}} = \lim_{T \to 0} \frac{I_{\mathrm{th}}^{\mathrm{LP}}\, T}{1 - e^{-T/\tau}} = \lim_{T \to 0}  \frac{I_{\mathrm{th}}^{\mathrm{LP}}}{\frac{1}{\tau} e^{-T/\tau}} = \tau\, I_{\mathrm{th}}^{\mathrm{LP}}.
    \label{eq:energy_threshold_limit}
\end{equation}
Hence, in the short-pulse regime, the pump fluence is the correct quantity for the ASE threshold. With Eq.~(\ref{eq:energy_threshold}) and (\ref{eq:energy_threshold_limit}) the overestimation of the threshold energy density is given by
\begin{equation}
    \frac{J_{\mathrm{th}}(T)}{J_{\mathrm{th}}^{\mathrm{SP}}} = \frac{T}{\tau} \frac{1}{1 - e^{-T/\tau}}.
\end{equation}

\section{Simulation parameters}
\label{sec:simulation_parameters}

The following tables show the parameters used for the simulations of VPI curves shown in the main text and in the Supplementary Information. Parameters labeled by (M) are measured experimentally, (C) are calculated from other data and by (E) are not known but the order of magnitude is estimated based on typical values in the literature. Simulation-specific parameters such as the discretization intervals are unlabeled. They are chosen to ensure that the discretization error is negligible and the results are independent of their specific value, while keeping a feasible runtime.

\begin{table}[H]
\centering
\caption{Code parameters for the calculation of the gain profiles in Supplementary Fig. \ref{fig:Model_comparison}.}
\label{tab:Model_comparison}
\begin{tabularx}{\linewidth}{|Y | Y |}
 \hline
 Parameter & Value (\textbf{M}: measured; \textbf{C}: calculated; \textbf{E}: estimated) \\ [0.5ex] 
 \hline\hline
  PL spectrum & Experimentally recorded (see Supplementary Fig. \ref{fig:DCM_abs_pl}) \\
 \hline
  Absorption coefficient for beam perpendicular to thin film @ \SI{532}{nm} $\alpha_\mathrm{abs}(\lambda_\mathrm{p})$ & \SI{1.1e6}{m^{-1}} (M) \\
 \hline
 Pump wavelength $\lambda_{\text{pump}}$ & \SI{532}{nm} \\
 \hline
  Modal confinement factor of TE$_0$ mode $\Gamma$ & 0.75 (E) \cite{waveguide} \\
 \hline
 PLQY $\Phi_\mathrm{PL}$ & 0.6 (E)\\
 \hline
 Excited state lifetime $\tau$ & \SI{2.4}{ns} (M)\\
 \hline
 Waveguide loss coefficient $\alpha$ & \SI{100}{m^{-1}} (E) \\
 \hline
 Thin film refractive index $n_\mathrm{f}$ & 1.5 (E) \\
 \hline 
 Substrate refractive index $n_\mathrm{s}$ (quartz glass) & 1.46 (E)  \\
 \hline
 Stripe width $w$ & \SI{200}{\micro\metre} \\ 
 \hline
 Film thickness $e$ & \SI{600}{nm} \\ 
 \hline
 Stripe length $L$ in Supplementary Fig. \ref{fig:Model_comparison}a, & \SI{4}{mm} \\
 \hline
 Stripe length $L$ in Supplementary Fig. \ref{fig:Model_comparison}b, & \SI{5}{cm} \\
 \hline
 Pump pulse profile & \SI{800}{ps} ramp, followed by cw \\
 \hline
 Simulated time & \SI{7}{ns} \\
 \hline
 Number of discrete points $z_n$ in Supplementary Fig. \ref{fig:Model_comparison}a & 1200 \\
 \hline
 Number of discrete points $z_n$ in Supplementary Fig. \ref{fig:Model_comparison}b & 5000 \\
 \hline
 Time discretization increment $\Delta t$ (full calculation, Fig. \ref{fig:Model_comparison}a) & \SI{16.2}{fs} \\
 \hline
Time discretization increment $\Delta t$ (full calculation, Fig. \ref{fig:Model_comparison}b) & \SI{203}{fs} \\
 \hline
 Time discretization increment $\Delta t$ (FT approximation, \ref{fig:Model_comparison}a and b) & \SI{10}{ps} \\
 \hline
 Spectral range & 500--\SI{790}{nm}  \\
 \hline
 Number of discrete spectral points $\lambda_q$ & 700 \\
 \hline
 Pump intensity in cw-regime after ramp & \SI{10}{\kilo \watt \centi \metre^{-2}} \\
 \hline
 Excited state absorption cross section $\sigma_\mathrm{ESA}$ & \SI{0}{m^2} (not taken into account) \\
 \hline
\end{tabularx}
\end{table}

\begin{table}[!ht]
\centering
\caption{Code parameters for the calculation of the 4-level system plots in Fig. 3b and 3c of the main text.}
\label{tab:code_params_main1}
\begin{tabularx}{\linewidth}{|Y | Y |}
\hline
 Parameter & Value (\textbf{M}: measured; \textbf{C}: calculated; \textbf{E}: estimated) \\ [0.5ex]
 \hline\hline
 PL spectrum & Fit (see Supplementary Fig.~\ref{fig:PL_ABS}) \\
 \hline
 Absorbance for beam perpendicular to thin film @ \SI{337}{nm} & 1.38 (M) \\
 \hline
 Pump wavelength $\lambda_{\text{pump}}$ & \SI{337}{nm} (M) \\
 \hline
 Modal confinement factor of TE$_0$ mode $\Gamma$& 0.84 (C) \cite{waveguide}\\
 \hline
 PLQY $\Phi_\mathrm{PL}$ & 0.85 (M) \\
 \hline
 Excited state lifetime $\tau$ & \SI{2.7}{ns} (M) \\
 \hline
 Waveguide loss coefficient $\alpha$ & \SI{10000}{m^{-1}} \\
 \hline
 Thin film refractive index $n_\mathrm{f}$ & 1.67 (E) \cite{campoy-quiles_ellipsometric_2005} \\
 \hline
 Substrate refractive index $n_\mathrm{s}$ (microscope glass plate) & 1.5 (E) \\
 \hline
 Stripe width $w$ & \SI{5}{\micro\metre} \\
 \hline
 Film thickness $e$ & \SI{350}{nm} (M) \\
 \hline
 Stripe length $L$ & \SI{0.1}{mm}--\SI{1}{cm} \\
 \hline
 Pump pulse profile & Square pulse \\
 \hline
 Pulse duration & \SI{15}{ns} \\
 \hline
 Simulated time & \SI{15}{ns} \\
 \hline
 Spatial discretization increment $\Delta z$ (Fig. 3a and b) & variable: min. 8192 points, max. \SI{4}{\micro \metre} \\
 \hline
 Time discretization increment $\Delta t$ & \SI{2}{ps} \\
 \hline
 Spectral range & 475--\SI{750}{nm} \\
 \hline
 Number of discrete spectral points $\lambda_q$ & 200 \\
 \hline
Excited state absorption cross section $\sigma_\mathrm{ESA}$ & \SI{0}{m^2} (not taken into account) \\
 \hline
\end{tabularx}
\end{table}

\begin{table}[!ht]
\centering
\caption{Code parameters for the calculation of the intensity and spectral width curves of the F8$_{0.9}$BT$_{0.1}$ film shown in Fig. 4a and 4c of the main text.}
\label{tab:code_params_fit_th_exp}
\begin{tabularx}{\linewidth}{|Y | Y |}
\hline
 Parameter & Value (\textbf{M}: measured; \textbf{C}: calculated; \textbf{E}: estimated) \\ [0.5ex]
 \hline\hline
 PL spectrum & Experimentally recorded (see Supplementary Fig.~\ref{fig:plfit}) \\
 \hline
 Absorbance for beam perpendicular to thin film @ \SI{337}{nm} & 1.38 (M) \\
 \hline
 Pump wavelength $\lambda_{\text{pump}}$ & \SI{337}{nm} (M) \\
 \hline
 Modal confinement factor of TE$_0$ mode & 0.84 (C) \cite{waveguide}\\
 \hline
 PLQY $\Phi_\mathrm{PL}$ & 0.85 (M) \\
 \hline
 Excited state lifetime $\tau$ & \SI{2.7}{ns} (M) \\
 \hline
 Waveguide loss coefficient $\alpha$ & \SI{730}{m^{-1}} (M)\\
 \hline
 Thin film refractive index $n_\mathrm{f}$ & 1.67 (E) \\
 \hline
 Substrate refractive index $n_\mathrm{s}$ (microscope glass plate) & 1.5 (E) \\
 \hline
 Stripe width $w$ & \SI{50}{\micro\metre} (M) \\
 \hline
 Film thickness $e$ & \SI{350}{nm} (M) \\
 \hline
 Stripe length $L$ & 932, 1836, 3015, 4950, 7029 and \SI{8906}{\micro\metre} (M) \\
 \hline
 Pump pulse profile & Gaussian with FWHM = \SI{3}{ns} (M) \\
 \hline
 Simulated time & \SI{15}{ns} \\
 \hline
 Spatial discretization increment $\Delta z$ & \SI{1}{\micro \metre} \\
 \hline
 Time discretization increment $\Delta t$ & \SI{2}{ps} \\
 \hline
 Spectral range & 475--\SI{750}{nm} \\
 \hline
 Number of discrete spectral points $\lambda_q$ & 500 \\
 \hline
 Excited state absorption cross section $\sigma_\mathrm{ESA}$ & \SI{1.2836E-20}{m^2} (best fit)\\
 \hline
\end{tabularx}
\end{table}

\clearpage

\begin{table}[!ht]
\centering
\caption{Code parameters for the calculation of the overestimation curve of the F8$_{0.9}$BT$_{0.1}$ film in Fig. 4d of the main text.}
\label{tab:code_params_3c}
\begin{tabularx}{\linewidth}{|Y | Y |}
\hline
 Parameter & Value (\textbf{M}: measured; \textbf{C}: calculated; \textbf{E}: estimated) \\ [0.5ex]
 \hline\hline
 PL spectrum & Fit (see Supplementary Fig.~\ref{fig:plfit}) \\
 \hline
 Absorbance for beam perpendicular to thin film @ \SI{337}{nm} & 1.38 (M) \\
 \hline
 Pump wavelength $\lambda_{\text{pump}}$ & \SI{337}{nm} (M) \\
 \hline
 Modal confinement factor of TE$_0$ mode $\Gamma$& 0.84 (C) \cite{waveguide}\\
 \hline
 PLQY $\Phi_\mathrm{PL}$ & 0.85 (M) \\
 \hline
 Excited state lifetime $\tau$ & \SI{2.7}{ns} (M) \\
 \hline
 Waveguide loss coefficient $\alpha$ & \SI{730}{m^{-1}} \\
 \hline
 Thin film refractive index $n_\mathrm{f}$ & 1.67 (M) 
\\
 \hline
 Substrate refractive index $n_\mathrm{s}$ (microscope glass plate) & 1.5 (E) \\
 \hline
 Stripe width $w$ & \SI{50}{\micro\metre} \\
 \hline
 Film thickness $e$ & \SI{350}{nm} (M) \\
 \hline
 Stripe length $L$ & \SI{274}{\micro \metre}--\SI{13.7}{cm} \\
 \hline
 Pump pulse profile & Gaussian \\
 \hline
 Pulse duration (FWHM) & \SI{3}{ns} \\
 \hline
 Simulated time & \SI{15}{ns} \\
 \hline
 Spatial discretization increment $\Delta z$ (Fig. 3a and b) & variable: min. 8192 points, max. \SI{10}{\micro \metre} \\
 \hline
 Time discretization increment $\Delta t$ & \SI{1}{ps} \\
 \hline
 Spectral range & 475--\SI{750}{nm} \\
 \hline
 Number of discrete spectral points $\lambda_q$ & 500 \\
 \hline
Excited state absorption cross section $\sigma_\mathrm{ESA}$ & \SI{1.2836E-20}{m^2}\\
 \hline
\end{tabularx}
\end{table}

\begin{table}[!ht]
\centering
\caption{Code parameters for the calculation of the plots of the VPI curves at varying stripe length of the BSBCz film shown in Fig. 5a and 5c of the main text.}
\label{tab:code_params_BSBCz}
\begin{tabularx}{\linewidth}{|Y | Y |}
\hline
 Parameter & Value (\textbf{M}: measured; \textbf{C}: calculated; \textbf{E}: estimated, \textbf{L}: literature value) \\ [0.5ex]
 \hline\hline
 PL spectrum & Fit (see Supplementary Fig.~\ref{fig:PL_fit_BSBCz}) \\
 \hline
 Absorbance for beam perpendicular to thin film @ \SI{337}{nm} & \SI{1.366} (M)\\
 \hline
 Pump wavelength $\lambda_{\text{pump}}$ & \SI{337}{nm} (M)\\
 \hline
 Modal confinement factor of TE$_0$ mode & 0.85 (C) \cite{waveguide} \\
 \hline
 PLQY $\Phi_\mathrm{PL}$ & 0.69 (L) \cite{Oyama2020Design} \\
 \hline
 Excited state lifetime $\tau$ & \SI{1.1}{ns} (L) \cite{Karunathilaka2024BSBCz}\\
 \hline
 Waveguide loss coefficient $\alpha$ & \SI{1044}{m^{-1}} \\
 \hline
 Thin film refractive index $n_\mathrm{f}$ & 2.05 (L) \cite{YOKOYAMA2009127} \\
 \hline
 Substrate refractive index $n_\mathrm{s}$ (microscope glass plate) & 1.5 (E) \\
 \hline
 Stripe length $L$ & variable \\
 \hline
 Stripe width $w$ & \SI{80}{\micro\metre} \\
 \hline
 Film thickness $e$ & \SI{160}{nm} \\
 \hline
 Pump pulse profile & Gaussian with FWHM = \SI{0.9}{ns} \\
 \hline
 Simulated time & \SI{10}{ns} \\
 \hline
 Spatial discretization step size $\Delta z$ & \SI{1}{\micro \metre}  \\
 \hline
 Time step $\Delta t$ & \SI{5}{ps} \\
 \hline
 Spectral range & 400--\SI{700}{nm} \\
 \hline
 Number of discrete spectral points $\lambda_q$ & 500 \\
 \hline
 Excited state absorption cross section $\sigma_\mathrm{ESA}$ & variable, \SI{0.8668E-20}-\SI{1.0630E-20}{m^2}, optimal: \SI{9.6908E-21}{m^2} \\
 \hline
\end{tabularx}
\end{table}

\clearpage

\begin{table}[!ht]
\centering
\caption{Code parameters for the calculation of the intensity and spectral width curves of the F8$_{0.9}$BT$_{0.1}$ film at varying stripe width in Fig. 6a and 6b of the main text.}
\label{tab:code_params_widths}
\begin{tabularx}{\linewidth}{|Y | Y |}
\hline
 Parameter & Value (\textbf{M}: measured; \textbf{C}: calculated; \textbf{E}: estimated) \\ [0.5ex]
 \hline\hline
 PL spectrum & Fit (see Supplementary Fig.~\ref{fig:plfit}) \\
 \hline
 Absorption coefficient for beam perpendicular to thin film @ \SI{337}{nm} & \SI{1.1e6}{m^{-1}} (M) \\
 \hline
 Pump wavelength $\lambda_{\text{pump}}$ & \SI{337}{nm} (M) \\
 \hline
 Modal confinement factor of TE$_0$ mode & 0.84 (C) \cite{waveguide}\\
 \hline
 PLQY $\Phi_\mathrm{PL}$ & 0.85 (M)\\
 \hline
 Excited state lifetime $\tau$ & \SI{2.7}{ns} (M)\\
 \hline
 Intersystem Crossing rate $k_\mathrm{ISC}$ & \SI{e7}{s^{-1}} (E) \cite{forget_organic_2013}\\
 \hline
 Waveguide loss coefficient $\alpha$ & \SI{730}{m^{-1}} (M) \\
 \hline
 Thin film refractive index $n_\mathrm{f}$ & 1.67 (E)\\
 \hline
 Substrate refractive index $n_\mathrm{s}$ (microscope glass plate) & 1.5 (E) \\
 \hline
 Stripe width $w$ & 80, 130, 200, 300 and \SI{500}{\micro\metre} (M) \\
 \hline
 Film thickness $e$ & \SI{350}{nm} (M) \\
 \hline
 Stripe length $L$ & \SI{1}{cm} (M) \\
 \hline
 Pulse width Gaussian (FWHM) & \SI{3}{ns} (M) \\
 \hline
 Spatial discretization increment $\Delta z$ & \SI{1}{\micro \metre} \\
 \hline
 Time discretization increment $\Delta t$ & \SI{2}{ps} \\
 \hline
 Spectral range & 475--\SI{750}{nm} \\
 \hline
 Number of discrete spectral points $\lambda_q$ & 500 \\
 \hline
 Excited state absorption cross section $\sigma_\mathrm{ESA}$ & \SI{1.2836E-20}{m^2} (best fit) \\
 \hline
\end{tabularx}
\end{table}

\clearpage

\begin{table}[!ht]
\centering
\caption{Code parameters for the calculation of the plots shown in Fig. 7 of the main text, showing the dependence of the transparency threshold on the pulse duration.}
\label{tab:code_params_fit_pulse}
\begin{tabularx}{\linewidth}{|Y | Y |}
\hline
 Parameter & Value (\textbf{M}: measured; \textbf{C}: calculated; \textbf{E}: estimated) \\ [0.5ex]
 \hline\hline
 PL spectrum & Fit (see Supplementary Fig.~\ref{fig:PL_ABS}) \\
 \hline
 Absorbance for beam perpendicular to thin film @ \SI{337}{nm} & 1.38 (M) \\
 \hline
 Pump wavelength $\lambda_{\text{pump}}$ & \SI{337}{nm} (M) \\
 \hline
 Modal confinement factor of TE$_0$ mode & 0.9 (C) \cite{waveguide} \\
 \hline
 PLQY $\Phi_\mathrm{PL}$ & 0.85 (M) \\
 \hline
 Excited state lifetime $\tau$ & \SI{2.7}{ns} (M) \\
 \hline
 Intersystem Crossing rate $k_\mathrm{ISC}$ & \SI{e7}{s^{-1}} (E) \cite{forget_organic_2013} \\
 \hline
 Waveguide loss coefficient $\alpha$ & \SI{50000}{m^{-1}} \\
 \hline
 Thin film refractive index $n_\mathrm{f}$ & 1.8 (E) \cite{campoy-quiles_ellipsometric_2005} \\
 \hline
 Substrate refractive index $n_\mathrm{s}$ (microscope glass plate) & 1.5 (E) \\
 \hline
 Stripe width $w$ & \SI{1}{\micro\metre} \\
 \hline
 Film thickness $e$ & \SI{350}{nm} (M)\\
 \hline
 Stripe length $L$ & \SI{0.1}{mm} \\
 \hline
 Pump pulse profile & Square with variable width and Gaussian with variable FWHM \\
 \hline
 Pulse width square & \SI{100}{ps}--\SI{10}{ns} \\
 \hline
 Pulse width Gaussian (FWHM) & \SI{27}{ps}--\SI{270}{ns} \\
 \hline
 Simulated time & \SI{15}{ns} \\
 \hline
 Spatial discretization increment $\Delta z$ & \SI{100}{nm} \\
 \hline
 Time discretization increment $\Delta t$ & 0.2--\SI{2}{ps} \\
 \hline
 Spectral range & 475--\SI{750}{nm} \\
 \hline
 Number of discrete spectral points $\lambda_q$ & 300 \\
 \hline
 Excited state absorption cross section $\sigma_\mathrm{ESA}$ & \SI{0}{m^2} (not taken into account) \\
 \hline
\end{tabularx}
\end{table}

Because we examined a large range of pump pulse widths of up to \SI{270}{ns}, we needed to ensure that the runtime for the calculation of the curves in Fig. 7 of the main text remained feasible. We therefore had to choose a stripe length of $L=\SI{0.1}{mm}$, since the runtime increases linearly with $L$, which is shorter than what can typically be realized experimentally. However, in Supplementary Fig. \ref{fig:same_alpha_l} we showed that the behavior of the ASE curves is governed by $\alpha L$ and not $L$ alone, which is why by choosing $\alpha = \SI{50000}{m^{-1}}$ we impose $\alpha L = 5$, which corresponds to the same order of magnitude in which we carried out our experiments presented in the main text. By choosing a stripe width of \SI{1}{\micro\metre} (also not realistic in experimental conditions), we ensured a high aspect ratio of 100, ensuring a sufficiently high contrast on the curves.

\clearpage

\begin{table}[!ht]
\centering
\caption{Code parameters for the calculation of Supplementary Fig.~\ref{fig:same_alpha_l}, which shows that $\alpha L$ is the quantity governing the overestimation of the pseudo- compared to the transparency threshold.}
\label{tab:code_params_same_alphaL}
\begin{tabularx}{\linewidth}{|Y | Y |}
\hline
 Parameter & Value (\textbf{M}: measured; \textbf{C}: calculated; \textbf{E}: estimated) \\ [0.5ex]
 \hline\hline
 PL spectrum & Fit (see Supplementary Fig.~\ref{fig:plfit}) \\
 \hline
 Absorbance for beam perpendicular to thin film @ \SI{337}{nm} & 1.38 (M) \\
 \hline
 Pump wavelength $\lambda_{\text{pump}}$ & \SI{337}{nm} (M)\\
 \hline
 Modal confinement factor of TE$_0$ mode & 0.65 (C) \cite{waveguide} \\
 \hline
 PLQY $\Phi_\mathrm{PL}$ & 0.85 (M) \\
 \hline
 Excited state lifetime $\tau$ & \SI{2.7}{ns} (M)\\
 \hline
 Intersystem Crossing rate $k_\mathrm{ISC}$ & \SI{e7}{s^{-1}} (E) \cite{forget_organic_2013}\\
 \hline
 Waveguide loss coefficient $\alpha$ & 50--\SI{50000}{m^{-1}} \\
 \hline
 Thin film refractive index $n_\mathrm{f}$ & 1.8 (E) \cite{campoy-quiles_ellipsometric_2005} \\
 \hline
 Substrate refractive index $n_\mathrm{s}$ (microscope glass plate) & 1.5 (E) \\
 \hline
 Stripe width $w$ & \SI{0.5}{\micro\metre} \\
 \hline
 Film thickness $e$ & \SI{300}{nm} \\
 \hline
 Stripe length $L$ & $10^{-4}$--$10^{-2}$\,m \\
 \hline
 Pump pulse profile & Gaussian with FWHM = \SI{3}{ns} \\
 \hline
 Simulated time & \SI{15}{ns} \\
 \hline
 Number of spatial discretization points & 1000 \\
 \hline
 Time discretization increment $\Delta t$ & \SI{10}{ps} \\
 \hline
 Spectral range & 475--\SI{750}{nm} \\
 \hline
 Number of discrete spectral points $\lambda_q$ & 300 \\
 \hline
 Excited state absorption cross section $\sigma_\mathrm{ESA}$ & \SI{0}{m^2} (not taken into account) \\
 \hline
\end{tabularx}
\end{table}

\begin{table}[!ht]
\centering
\caption{Code parameters for the fit of numerical to experimentally recorded VSL curves in Supplementary Fig. \ref{fig:VSL4}.}
\label{tab:code_params_VSL_sim}
\begin{tabularx}{\linewidth}{|Y | Y |}
\hline
 Parameter & Value (\textbf{M}: measured; \textbf{C}: calculated; \textbf{E}: estimated) \\ [0.5ex]
 \hline\hline
 PL spectrum & Fit (see Supplementary Fig.~\ref{fig:plfit}) \\
 \hline
 Absorbance for beam perpendicular to thin film @ \SI{337}{nm} & 1.38 (M) \\
 \hline
 Pump wavelength $\lambda_{\text{pump}}$ & \SI{337}{nm} (M)\\
 \hline
 Modal confinement factor of TE$_0$ mode & 0.84 (C) \cite{waveguide} \\
 \hline
 PLQY $\Phi_\mathrm{PL}$ & 0.85 (M) \\
 \hline
 Excited state lifetime $\tau$ & \SI{2.7}{ns} (M)\\
 \hline
 Waveguide loss coefficient $\alpha$ & \SI{730}{m^{-1}} \\
 \hline
 Thin film refractive index $n_\mathrm{f}$ & 1.67 (M) \\
 \hline
 Substrate refractive index $n_\mathrm{s}$ (microscope glass plate) & 1.5 (E) \\
 \hline
 Stripe length $L$ & variable \\
 \hline
 Stripe width $w$ & \SI{53}{\micro\metre} \\
 \hline
 Film thickness $e$ & \SI{350}{nm} \\
 \hline
 Pump pulse profile & Gaussian with FWHM = \SI{3}{ns} \\
 \hline
 Simulated time & \SI{15}{ns} \\
 \hline
 Spatial discretization step size $\Delta z$ & \SI{1}{\micro \metre}  \\
 \hline
 Time step $\Delta t$ & \SI{20}{ps} \\
 \hline
 Spectral range & 475--\SI{750}{nm} \\
 \hline
 Number of discrete spectral points $\lambda_q$ & 500 \\
 \hline
 Excited state absorption cross section $\sigma_\mathrm{ESA}$ & variable \\
 \hline
\end{tabularx}
\end{table}

\clearpage

\bibliography{sample}

\typeout{get arXiv to do 4 passes: Label(s) may have changed. Rerun}